\def\buildfullversion{1}

\documentclass[sigconf, nonacm]{acmart}

\usepackage{pvldb}

\usepackage{xcolor}
\usepackage[normalem]{ulem}

\renewcommand\footnotetextcopyrightpermission[1]{}   

\usepackage{lipsum}
\usepackage{setspace}
\usepackage{verbatim}
\usepackage{comment}
\usepackage{blindtext}
\usepackage{xspace}         

\usepackage{amsfonts}       
\usepackage{amsthm}         
\usepackage{amsmath, amssymb}
\usepackage{mathtools}      
\usepackage{nicefrac}       
\usepackage{stmaryrd}       
\usepackage{mathrsfs}       
\usepackage{etoolbox}       
\usepackage{bbm}
\usepackage{cancel}
\usepackage[scr=boondoxo]{mathalpha}

\usepackage{xcolor}
\definecolor{darkgreen}{rgb}{0.0, 0.5, 0.0}

\usepackage{array}
\usepackage{booktabs}       
\usepackage{multirow}       
\usepackage{multicol}       
\usepackage{longtable}      
\usepackage{makecell}
\usepackage{tabularx}
\usepackage{threeparttable} 
\usepackage{colortbl}       
\renewcommand{\arraystretch}{0.8} 

\usepackage{microtype}

\usepackage{enumerate}
\usepackage{enumitem}       
\usepackage{adjustbox}
\usepackage{graphicx}
\usepackage{subcaption}     
\usepackage{float}          
\usepackage{stfloats}
\usepackage{placeins}

\usepackage{url}

\usepackage{algorithm}
\usepackage{algpseudocodex}

\usepackage{siunitx}

\usepackage{tikz}
\usetikzlibrary{decorations.text,calc,arrows.meta,backgrounds,shapes,arrows,patterns,shadows,positioning,fit}
\usepackage{pgfplots}
\pgfplotsset{compat=1.18}

\usepackage{pifont}         
\usepackage{csquotes}       
\usepackage{eurosym}        
\usepackage{balance}        
\usepackage{qtree}          
\usepackage{chngcntr}

\theoremstyle{acmplain}
\newtheorem{theorem}{Theorem}[section]
\newtheorem{lemma}[theorem]{Lemma}

\theoremstyle{acmdefinition}
\newtheorem{definition}{Definition}[section]
\newtheorem{example}[definition]{Example}

\newtheorem{assumption}{Assumption}

\theoremstyle{plain}
\newtheorem*{theorem*}{Theorem}

\counterwithin*{weakness}{section}

\counterwithin*{detail}{section}

\counterwithin*{revision}{section}

\theoremstyle{definition}

\newcommand{\infdelfull}{\emph{Semantic Erasure Against Leakage}\xspace}
\newcommand{\infdel}{\textsc{Seal}\xspace}
\newcommand{\diffinfdel}{\textsc{$\alpha$-Seal}\xspace}
\newcommand{\diffinfdelfull}{\emph{Differential Seal}\xspace}

\newcommand{\revcolor}{black}
\DeclareRobustCommand{\rev}[1]{{\color{\revcolor}#1}}

\newcommand{\expalg}{\rev{\textsc{EMask}}}
\newcommand{\gumalg}{\rev{\textsc{GMask}}}
\usepackage[most]{tcolorbox}   
\tcolorboxenvironment{example}{enhanced, breakable, colback=black!6, boxrule=0pt, frame hidden, sharp corners,
  left=1pt, right=1pt, top=1pt, bottom=1pt, before skip=3pt, after skip=3pt}
\newcommand{\Lb}{\rev{\widehat{\mathcal{L}}}}             
\newcommand{\Lt}{\rev{\mathcal{L}_{\mathrm{tight}}}}      
\newcommand{\allalg}{\textsc{All}}
\newcommand{\onealg}{\textsc{One}}
\newcommand{\minalg}{\textsc{Min}}

\newcommand{\schele}[1]{\textsf{#1}}   
\newcommand{\data}[1]{\texttt{#1}}     

\renewcommand{\Pr}{\operatorname{Pr}}

\newcommand{\Mdet}{M_{\mathsf{det}}}

\newcommand{\poss}[1]{\mathsf{Poss}(#1)}
\newcommand{\Deriv}{\mathsf{Deriv}}

\newcommand{\dom}{\mathrm{dom}}

\newcommand{\allmasks}{\mathrm{allmasks}(c^*)}
\newcommand{\certmasks}{\mathrm{certmasks}(c^*)}
\newcommand{\candmasks}{\mathrm{candmasks}(c^*)}
\newcommand{\mult}{\mathrm{mult}}
\newcommand{\priority}{\mathrm{priority}}

\newcommand{\wcomp}{\hyperref[as:coverage]{Weighted Completeness}}

\tikzset{
  myshadow/.style={drop shadow={shadow xshift=0.3pt, shadow yshift=-0.3pt, opacity=0.3}},
  myshadowlight/.style={drop shadow={shadow xshift=0.5pt, shadow yshift=-0.5pt, opacity=0.15}},
  cell/.style={circle, draw, minimum size=5.2mm, font=\footnotesize, inner sep=0.4pt, line width=0.5pt},
  target/.style={cell, fill=orange!22, draw=orange!75!black, line width=0.9pt, text=black,
    font=\footnotesize\bfseries, myshadow},
  masked/.style={cell, fill=red!6, draw=red!60!black, line width=0.1pt,
    pattern=crosshatch, pattern color=red!12},
  normal/.style={cell, fill=white, draw=gray!65, line width=0.1pt},
  inferred/.style={cell, fill=green!10, draw=green!60!black, line width=0.1pt},
  strike/.style={red!75!black, line width=1.1pt, line cap=round},
  labActive/.style={font=\scriptsize\bfseries},
  labBlocked/.style={font=\scriptsize, text=gray!55},
  subfigpanel/.style={draw=none, rounded corners=2pt, fill=white, myshadowlight},
  subfigborder/.style={draw=gray!35, line width=0.4pt, rounded corners=2pt},
  hedge/.style={rounded corners=2.5pt, line width=0.7pt, fill opacity=0.22, draw opacity=1},
  e1active/.style={hedge, fill=blue!32, draw=blue!65!black, line width=0.9pt},
  e2active/.style={hedge, fill=teal!28, draw=teal!65!black, line width=0.9pt},
  e3active/.style={hedge, fill=violet!23, draw=violet!65!black, line width=0.9pt},
  eblocked/.style={hedge, fill=gray!6, draw=gray!40, line width=0.6pt, dashed, dash pattern=on 2pt off 1pt}
}

\newcommand{\stepno}[1]{\tikz[baseline=(s.base)]\node[circle, fill=black!72, text=white,
  font=\footnotesize\bfseries, inner sep=0pt, minimum size=3.3mm](s){#1};}  

\newcommand{\evAttAlphaN}{10}
\newcommand{\evAttDepExpFacHiA}{1.08}
\newcommand{\evAttDepExpFacHiB}{1.22}
\newcommand{\evAttDepExpFacHiC}{1.56}
\newcommand{\evAttDepExpFacLoA}{1.00}
\newcommand{\evAttDepExpFacLoB}{1.14}
\newcommand{\evAttDepExpFacLoC}{1.29}

\newcommand{\evAttDepMinFacMax}{0.99}
\newcommand{\evAttDepOneFacMax}{6.39}

\newcommand{\evAttMlExpExcHiB}{6.5}
\newcommand{\evAttMlExpExcHiC}{4.4}

\newcommand{\evAttMlExpExcLoB}{0.7}
\newcommand{\evAttMlExpExcLoC}{0.1}

\newcommand{\evAttMlExpExcMeanB}{3.9}

\newcommand{\evAttMlExpQBelowNA}{2}
\newcommand{\evAttMlExpQBelowNB}{5}
\newcommand{\evAttMlExpQBelowNC}{7}
\newcommand{\evAttMlExpQHiA}{1.26}
\newcommand{\evAttMlExpQHiB}{1.29}
\newcommand{\evAttMlExpQHiC}{1.54}
\newcommand{\evAttMlExpQLoA}{1.02}
\newcommand{\evAttMlExpQLoB}{1.09}
\newcommand{\evAttMlExpQLoC}{1.11}

\newcommand{\evAttMlGumExcHiB}{6.5}
\newcommand{\evAttMlGumExcHiC}{1.2}

\newcommand{\evAttMlGumExcLoB}{0.3}
\newcommand{\evAttMlGumExcLoC}{0.1}

\newcommand{\evAttMlMinAboveN}{6}

\newcommand{\evAttMlMinExcHiB}{4.8}
\newcommand{\evAttMlMinExcHiC}{0.4}

\newcommand{\evAttMlMinExcLoB}{0}
\newcommand{\evAttMlMinExcLoC}{0}

\newcommand{\evAttMlMinQHi}{1.19}
\newcommand{\evAttMlMinQLo}{0.98}

\newcommand{\evAttMlOneExcHiB}{45.5}
\newcommand{\evAttMlOneExcHiC}{42.9}

\newcommand{\evAttMlOneExcLoB}{9.1}
\newcommand{\evAttMlOneExcLoC}{1.5}

\newcommand{\evAttMlOneQHi}{6.18}
\newcommand{\evAttMlOneQLo}{1.38}
\newcommand{\evAttMlSmallExpMax}{10.1}
\newcommand{\evAttMlSmallMinMax}{10.9}

\newcommand{\evAttReq}{1{,}000}
\newcommand{\evAttReqSix}{7{,}000}
\newcommand{\evAttSixDepOneAHi}{51}
\newcommand{\evAttSixDepOneALo}{18}
\newcommand{\evAttSixDepOneBHi}{50}
\newcommand{\evAttSixDepOneBLo}{12}
\newcommand{\evAttSixDepOneCHi}{44}
\newcommand{\evAttSixDepOneCLo}{5}

\newcommand{\evBinBigSixAboveHi}{73}
\newcommand{\evBinBigSixAboveLo}{4}
\newcommand{\evBinBigSixMRHi}{84}
\newcommand{\evBinBigSixMRLo}{61}

\newcommand{\evBinBigTheta}{0.2}

\newcommand{\evBinSafeSixAboveHi}{25}

\newcommand{\evBinSafeSixMRHi}{48}
\newcommand{\evBinSafeSixMRLo}{0}

\newcommand{\evBinSafeTheta}{0.05}
\newcommand{\evBndCostAHi}{67}
\newcommand{\evBndCostALo}{38}
\newcommand{\evBndCostBHi}{54}
\newcommand{\evBndCostBLo}{18}
\newcommand{\evBndCostCHi}{38}
\newcommand{\evBndCostCLo}{6}
\newcommand{\evBndCostZeroHi}{98}
\newcommand{\evBndCostZeroLo}{59}
\newcommand{\evBndEarlyHi}{60}
\newcommand{\evBndEarlyLo}{20}
\newcommand{\evBndLzeroAHi}{0.14}
\newcommand{\evBndLzeroALo}{0.01}
\newcommand{\evBndLzeroBHi}{0.35}
\newcommand{\evBndLzeroBLo}{0.02}
\newcommand{\evBndLzeroCHi}{0.85}
\newcommand{\evBndLzeroCLo}{0.04}

\newcommand{\evBndVaZeroHi}{41}
\newcommand{\evBndVaZeroLo}{2}
\newcommand{\evBoundBPct}{25}

\newcommand{\evBudCases}{18}
\newcommand{\evBudFullMax}{3.1}
\newcommand{\evBudMaxGain}{0.1}
\newcommand{\evBudQuarterMean}{5.2}
\newcommand{\evBudSixCases}{42}
\newcommand{\evBudSixMaxGain}{0.1}
\newcommand{\evBudSixWorstMax}{52.0}
\newcommand{\evBudSixWorstMean}{25.7}

\newcommand{\evBudWorstMean}{25.2}

\newcommand{\evCalMlEceMax}{3.0}
\newcommand{\evCalMlGapMax}{2.5}
\newcommand{\evCeilMax}{8}
\newcommand{\evChkDist}{6{,}300}
\newcommand{\evChkNb}{210}
\newcommand{\evChkWorlds}{5{,}600}
\newcommand{\evCiMax}{9.6}
\newcommand{\evCiMaxName}{HealthIns}
\newcommand{\evCiRestMax}{7.9}

\newcommand{\evDelGainZeroSixExp}{3.3}
\newcommand{\evDelGainZeroSixGum}{3.7}
\newcommand{\evDeltaGainMax}{1.8}
\newcommand{\evDeltaGainMaxGum}{2.2}
\newcommand{\evDeltaPairHi}{1.9}
\newcommand{\evDeltaPairLo}{0.4}

\newcommand{\evDextExpBHi}{66}
\newcommand{\evDextExpBLo}{34}
\newcommand{\evDextExpCHi}{77}
\newcommand{\evDextExpCLo}{45}
\newcommand{\evEpsMax}{0.47}

\newcommand{\evExpDTimeSixMax}{10.5}
\newcommand{\evExpDTimeSixMin}{3.5}

\newcommand{\evExpTimeSixMax}{9.7}
\newcommand{\evExpTimeSixMin}{3.4}

\newcommand{\evFbNone}{HealthIns{,} PoliceShootings{,} GSS7402 and Ohlsson}
\newcommand{\evFbShareMax}{1.0}

\newcommand{\evFbTables}{GSSvocab{,} Comics and VietNamH}

\newcommand{\evGumDTimeSixMax}{42.5}
\newcommand{\evGumDTimeSixMin}{5.5}
\newcommand{\evGumEvalsMax}{25}
\newcommand{\evGumEvalsMin}{16}

\newcommand{\evGumLossMax}{23.0}
\newcommand{\evGumLossMaxName}{Ohlsson}
\newcommand{\evGumLossMean}{11.8}
\newcommand{\evGumLossMin}{1.4}
\newcommand{\evGumLossMinName}{Comics}

\newcommand{\evGumTimeSixMax}{33.7}
\newcommand{\evGumTimeSixMin}{4.4}
\newcommand{\evHitBoundMean}{39}

\newcommand{\evHitDepExpMean}{32}

\newcommand{\evHitDepGumMean}{32}

\newcommand{\evHitDepMinMean}{31}

\newcommand{\evHitDepOneMean}{45}

\newcommand{\evHitMlExpMean}{33}

\newcommand{\evHitMlGumMean}{33}

\newcommand{\evHitMlMinMean}{32}

\newcommand{\evHitMlOneMean}{43}

\newcommand{\evLoExpBHi}{65}
\newcommand{\evLoExpBLo}{30}

\newcommand{\evLoLossMax}{2.3}

\newcommand{\evLoPts}{16}
\newcommand{\evLoPtsAll}{84}

\newcommand{\evMinTimeSixMax}{8.4}
\newcommand{\evMinTimeSixMin}{4.4}

\newcommand{\evOffSixMax}{10.6}
\newcommand{\evOffSixMin}{0.1}

\newcommand{\evOffTabSixMax}{4.0}
\newcommand{\evOffTabSixMin}{1.0}

\newcommand{\evOpenRestHi}{18.9}
\newcommand{\evOpenRestLo}{3.6}
\newcommand{\evOpenSixMax}{22.6}
\newcommand{\evOpenSixMaxName}{HealthIns}

\newcommand{\evOptReq}{700}

\newcommand{\evOptShareA}{63}
\newcommand{\evOptShareB}{71}
\newcommand{\evOptShareC}{53}
\newcommand{\evOptWorlds}{8}
\newcommand{\evOrdAdvMin}{6.6}
\newcommand{\evOrdAdvSixMin}{6.6}

\newcommand{\evOrdPtsN}{84}

\newcommand{\evOrdWorseAlpha}{1.1}
\newcommand{\evOrdWorseMax}{2.0}
\newcommand{\evOrdWorseN}{5}
\newcommand{\evParExpAHi}{55}
\newcommand{\evParExpALo}{19}
\newcommand{\evParExpBHi}{65}
\newcommand{\evParExpBLo}{33}
\newcommand{\evParExpCHi}{76}
\newcommand{\evParExpCLo}{44}
\newcommand{\evParGumAHi}{55}
\newcommand{\evParGumALo}{0}
\newcommand{\evParGumBHi}{65}
\newcommand{\evParGumBLo}{27}
\newcommand{\evParGumCHi}{76}
\newcommand{\evParGumCLo}{38}

\newcommand{\evPriceCiHiHi}{38.2}
\newcommand{\evPriceCiHiLo}{26.8}
\newcommand{\evPriceCiPsHi}{26.9}
\newcommand{\evPriceCiPsLo}{23.5}

\newcommand{\evPriceHi}{32.6}

\newcommand{\evPricePs}{25.2}
\newcommand{\evPriceRestHi}{25.8}
\newcommand{\evPriceRestLo}{7.6}
\newcommand{\evPriceSixMax}{32.6}
\newcommand{\evPriceSixMean}{18.6}
\newcommand{\evPriceSixMin}{7.6}
\newcommand{\evRdrBelowA}{55}

\newcommand{\evSpaceAllSixMax}{1{{,}}465}

\newcommand{\evSpaceExpDSixMax}{1{{,}}067}
\newcommand{\evSpaceExpDSixMin}{264}

\newcommand{\evSpaceExpSixMax}{151}
\newcommand{\evSpaceExpSixMin}{28.8}

\newcommand{\evSpaceGumDSixMax}{1{{,}}465}
\newcommand{\evSpaceGumDSixMin}{551}

\newcommand{\evSpaceGumSixMax}{788}
\newcommand{\evSpaceGumSixMin}{409}

\newcommand{\evSpaceMinSixMax}{516}
\newcommand{\evSpaceMinSixMin}{394}

\newcommand{\evTgtLowPN}{16}
\newcommand{\evTgtN}{27}
\newcommand{\evTgtNoneN}{5}
\newcommand{\evTgtSaveHighP}{54}
\newcommand{\evTgtSaveLowP}{52}

\newcommand{\evTgtSaveMedian}{40}
\newcommand{\evTgtSavedN}{25}

\newcommand{\evVerSixDiffMax}{32}
\newcommand{\evVerSixDiffMean}{19}
\newcommand{\evVerSixFail}{5.0}
\newcommand{\evVerSixGap}{0.004}
\newcommand{\evVerSixRatio}{0.97}
\newcommand{\evVerSixReq}{700}
\newcommand{\evVerSixTV}{2.6}
\newcommand{\evVerSixTotal}{2.2}
\newcommand{\evVerSixVFive}{58{,}800}
\newcommand{\evVerSixVOne}{10{,}196}
\newcommand{\evVerSixVThree}{50{,}400}
\newcommand{\evVerSixVTwo}{2{,}092{,}398}

\newcommand{\evVerThreeDiffMean}{23}

\newcommand{\evEpsmCases}{42}
\newcommand{\evEpsmGainLnMax}{0.9}
\newcommand{\evEpsmGainTwoMax}{6.5}
\newcommand{\evEpsmAlphaGainMax}{46}
\newcommand{\evSigmaDevMax}{7.5}
\newcommand{\evSigmaSettings}{5}
\newcommand{\evSigmaLhsThreeExtraMax}{30}
\newcommand{\evSigmaLhsThreeTablesChanged}{2}

\newcommand{\evHcReq}{100}
\newcommand{\evHcCal}{400}

\newcommand{\evHcOneLo}{2}
\newcommand{\evHcOneHi}{41}

\newcommand{\evHcMinMax}{8}

\newcommand{\evHcMechMax}{8}

\newcommand{\evHcMechFacMax}{5.62}
\newcommand{\evHcMinFacMax}{2.08}
\newcommand{\evHcRawMechFacMean}{0.51}
\newcommand{\evHcHitOne}{39}
\newcommand{\evHcHitExp}{31}
\newcommand{\evHcNoDistGv}{15}
\newcommand{\evHcHitMin}{30}
\newcommand{\evPairImpMax}{4.3}
\newcommand{\evPairImpMin}{0.1}
\newcommand{\evPairImpOneLo}{7}
\newcommand{\evPairImpOneHi}{46}
\newcommand{\evGapImpLo}{62}
\newcommand{\evGapImpHi}{99}
\newcommand{\evHcPairNsN}{6}
\newcommand{\evHcPairTablesN}{7}
\newcommand{\evHcPairSigNames}{VietNamH}
\newcommand{\evHcPairSigMax}{4}

\newcommand{\evOwnImpMinLo}{0.0}
\newcommand{\evOwnImpMinHi}{11.9}
\newcommand{\evOwnImpMechLo}{0.7}
\newcommand{\evOwnImpMechHi}{6.5}
\newcommand{\evOwnImpBetterN}{6}
\newcommand{\evOwnHcMinLo}{0}
\newcommand{\evOwnHcMinHi}{18}
\newcommand{\evOwnHcMechLo}{0}
\newcommand{\evOwnHcMechHi}{8}
\newcommand{\evOwnHcBetterN}{6}
\newcommand{\evParShareBLo}{74}
\newcommand{\evParShareBHi}{90}

\newcommand{\artifacturl}{https://github.com/vchakrab/DiffDel}  
\newcommand{\fullversionlink}{\expandafter\url\expandafter{\artifacturl}}
\newif\iffullversion
\fullversiontrue
\ifdefined\buildfullversion\fullversiontrue\fi

\newcommand{\Appref}[1]{\iffullversion App.~\ref{#1}\else The full version~\cite{fullversion}\fi}  

\renewcommand\vldbdoi{XX.XX/XXX.XX}
\renewcommand\vldbpages{XXX-XXX}
\renewcommand\vldbavailabilityurl{\artifacturl}

\begin{document}

\title{Meaningful Probabilistic Data Deletion Under Dependencies}

\author{Vishal Chakraborty}
\affiliation{%
  \institution{University of California, Irvine}
  \city{Irvine}
  \country{USA}}
\email{vchakrab@uci.edu}

\author{Youri Kaminsky}
\affiliation{%
  \institution{Hasso Plattner Institute,\\ University of Potsdam}
  \city{Potsdam}
  \country{Germany}}
\email{youri.kaminsky@hpi.de}

\author{Sharad Mehrotra}
\affiliation{%
  \institution{University of California, Irvine}
  \city{Irvine}
  \state{CA}
  \country{USA}}
\email{sharad@ics.uci.edu}

\author{Felix Naumann}
\affiliation{%
  \institution{Hasso Plattner Institute,\\ University of Potsdam}
  \city{Potsdam}
  \country{Germany}}
\email{felix.naumann@hpi.de}

\author{Sarvesh Pandey}
\affiliation{%
  \institution{Banaras Hindu University}
  \city{Varanasi}
  \country{India}}
\email{sarveshpandey@bhu.ac.in}

\author{Arnav Abhijit Dhariya}
\affiliation{%
  \institution{University of California, Irvine}
  \city{Irvine}
  \state{CA}
  \country{USA}}
\email{dhariyaa@uci.edu}

\renewcommand{\shortauthors}{Chakraborty, et al.}

\begin{abstract}
Deleting a sensitive value does not prevent its re-inference from retained data through dependencies. Blocking this leakage often requires additional deletions. Recent work formalizes a guarantee we call \emph{Semantic Erasure Against Leakage}~(\infdel): the adversary's belief in the deleted value must not exceed its prior based on background knowledge alone. Enforcing \infdel~can cause substantial over-deletion, suppressing data that raises belief only slightly above the prior.
We study \diffinfdelfull~(\diffinfdel), a relaxation that bounds this increase by a user-chosen multiplicative factor. The adversary observes both the retained data and the deletion pattern---which cells were deleted. The bound holds for any adversary whose inferences rely on background knowledge and known dependencies.
We model exact and approximate dependencies as weighted rules and bound the inferences they support from retained data. We separately control leakage from the deletion pattern through \emph{masking privacy}, a guarantee in the style of differential privacy. We prove how these bounds compose, develop two mechanisms satisfying \diffinfdel, and establish limits on how much any mechanism satisfying masking privacy can adapt its mask to the deleted value. On seven datasets, capping belief at $1.25$ times the baseline prior avoids \evParExpBLo--\evParExpBHi\% of the auxiliary deletions made by a minimal \infdel\ mask.
\end{abstract}

\maketitle

\vldbtopmatter

\section{Introduction}
\label{sec:intro}
Data regulations grant users the right to have their data deleted~\cite{GDPR2016,chakraborty2023data,BuildingDelCompDB,DataprotectGhana,shastri2019understanding}. A deletion request may concern a single sensitive value, but data in a database are often related by dependencies, e.g., functional dependencies, denial constraints, business rules, etc. Remaining data can reveal the deleted value through these depedencies. Moreover, data from which a sensitive fact can be deduced are often themselves considered sensitive~\cite{CJEU2022OT, CJEU2024Lindenapotheke}. Deletion is thus meaningful only if it limits what the remaining data reveal about the deleted value. We introduce \diffinfdel{}, a deletion guarantee that sets this limit, and two mechanisms that enforce it.

\input{figures/budget}

\noindent\textbf{Running example.}
A hospital prepares the prescription database $D$ of Fig.~\ref{fig:running-example} for an insurer's analytics team, which wants to know which medicines are prescribed for each disease and how prescribing varies by region. Alice~($t_1$) shares her \schele{Disease}, \schele{Medication}, \schele{Dosage}, and \schele{ZIP} code but withholds her age group, so the hospital deletes the \emph{target cell} $c^*=t_1[\schele{AgeGroup}]$ from the release. Her age group is \data{65+}; the other values are \data{40--64} and \data{Under40}. Deleting $c^*$ alone achieves little, because the following dependencies hold in $D$:
\vspace{-0.2in}
\begin{enumerate}[wide=0pt,label=$\boldsymbol{\sigma_{\arabic*}}$:,itemsep=0pt,parsep=0pt,topsep=2pt]
\item \data{DrugA} is prescribed only to patients in \data{65+}; the alternative, \data{DrugB}, goes to all age groups. Alice's \data{DrugA} thus gives her age group away outright.
\item Patients in the same \schele{ZIP} code tend, slightly, to fall in the same age group. The patient of $t_2$ shares Alice's \schele{ZIP} code and is in \data{65+}.
\item Among patients under $65$, disease and dosage together largely determine the age group since most younger patients are dosed differently. It does not apply to Alice.
\end{enumerate}
\vspace{-0.05in}

No domain expert has to write such dependencies down: discovery algorithms extract exact, conditional, and approximate dependencies from the data~\cite{Huhtala1999,Chu2013DC,FanCFD2011,pena2019discovery,Xiao2022,Kuang2024,Caruccio2021} and estimate how reliably each one holds~\cite{Parciak2024,Fan2008}.

The hospital therefore has to delete more: Alice's \schele{Medication} to block $\sigma_1$, her \schele{ZIP} to remove the weak evidence of $\sigma_2$. We call the cells deleted in addition to the target cell the \emph{mask} and their deletions \emph{auxiliary deletions}. Each takes away data the study needs, so the goal is a small mask that still protects the deleted value.

\smallskip\noindent\textbf{Deleting beyond the request.}
Many systems already delete more than a user asked for. Deletions are cascaded along annotated edges, e.g., from a post to its comments~\cite{CohnDeletionSocialNetwrks}; deletion of data whose retention period has ended~\cite{Sarkar2022Timely,Lethe}; privacy-compliant deletion of directly or indirectly linked records, with the views derived from it~\cite{albab2023k9db}; removal of referenced rows in SQL's \texttt{ON DELETE CASCADE}. In each case, a specified relationship (an annotation, a retention period, ownership, or a foreign key) determines what else is deleted. None considers whether the remaining data reveal the deleted value.

Recent work~\cite{Chakraborty2024} addressed this with a deletion guarantee for a given set of dependencies, which we call \infdelfull~(\infdel). Under \infdel{}, the remaining data must not raise the belief of an adversary that sees the released copy, i.e., the probability that it assigns to the deleted value, above what its background knowledge alone supports. The mechanism \minalg{}~\cite{Chakraborty2024} enforces \infdel{} with the smallest mask that blocks all dependency-based inference for all possible values of the target cell, so the mask does not depend on the actual value. For Alice, \minalg{} deletes her \schele{Medication}, \schele{ZIP}, and \schele{Dosage}. The \schele{ZIP} code, which the regional analysis needs, is thus lost to block dependency $\sigma_3,$ which is barely better than chance.

\smallskip\noindent\textbf{Over-deletion from binary guarantees.}
\infdel{} is binary: it blocks every given dependency completely, whether it reveals the deleted value with certainty, like $\sigma_1$, or is barely better than chance, like $\sigma_2$. Most dependencies hold only approximately~\cite{EffAD,ApproxDC}; we call the probability that a dependency determines a cell beyond chance~\cite{Parciak2024} its \emph{weight}: $1$ for $\sigma_1$, $0.10$ for $\sigma_2$, and $0.9$ for $\sigma_3$. To delete less under \infdel{}, one has to pick a threshold, enforce every dependency above it as if it were exact, and ignore the rest, but a threshold says nothing about how much the ignored dependencies raise belief.

Our evaluation shows what this costs. A threshold above every weight ignores all dependencies and deletes only the target cell; an adversary that follows the dependencies then holds a belief more than \evBoundBPct\% above its belief under \infdel{} for \evAttSixDepOneBLo\% to \evAttSixDepOneBHi\% of the requests on our real datasets. A threshold of \evBinBigTheta{} avoids \evBinBigSixMRLo\% to \evBinBigSixMRHi\% of the auxiliary deletions across our real datasets (Fig.~\ref{fig:binary}~(ii)), but the dependencies it ignores raise belief more than \evBoundBPct\% above its value under \infdel{} for \evBinBigSixAboveLo\% to \evBinBigSixAboveHi\% of a dataset's requests (Fig.~\ref{fig:binary}~(iii)). A binary framework can neither state this leakage nor bound it.

\smallskip\noindent\textbf{Quantitative bound.}
We argue that a deletion guarantee should be quantitative, as differential privacy~(DP)~\cite{Dwork2014} is for data releases: it should bound the inference that remains rather than eliminate it at any cost. In the example, an adversary that knows Alice's disease, which is shared, holds baseline probabilities of $0.40$, $0.35$, and $0.25$ that she is in \data{65+}, \data{40--64}, and \data{Under40}, simply from the age distribution of patients with that disease. A policy that tolerates belief up to $25\%$ above the largest baseline allows a bound of $1.25\times0.40=0.50$ on the belief in any age group. With her \schele{Medication} deleted, Alice's \schele{ZIP} code can stay: the adversary is right with probability $0.40$ from its baseline alone and, in the remaining $0.60$ of the cases, $\sigma_2$ determines her age group with its weight of $0.10$, so belief rises only to $0.40+0.60\times0.10=0.46$, below the bound. Regulations already frame disclosure as a matter of risk rather than possibility: the GDPR asks which means are ``reasonably likely to be used''~\cite{GDPR2016}, HIPAA requires that the remaining risk be ``very small''~\cite{HHSdeid2012}, and anonymization guidance calls for assessing inference as a risk~\cite{WP29Anonymisation}. Two obstacles stand in the way of such a bound.

\smallskip\noindent\textbf{First obstacle: weak dependencies add up.}
One instance of $\sigma_2$ leaves belief at $0.46$. If a second patient in Alice's \schele{ZIP} code were also in \data{65+}, each would fail to determine her age group with probability $0.90$, so the two together would determine it beyond chance with probability $1-0.90^2=0.19$, and belief would rise to $0.40+0.60\times0.19\approx0.51$, above the bound. A threshold judges each dependency on its own, whereas a bound on belief has to account at once for every \emph{inference chain}, i.e., every sequence of dependency instances that leads from the remaining data to the deleted value.

\smallskip\noindent\textbf{Second obstacle: the mask itself can leak.} $\sigma_3$ does not apply to Alice, but the guarantee has to hold whatever the deleted value is. Had she been under $65$, $\sigma_1$ would rule out \data{DrugA}, $\sigma_3$ would apply, and her disease and dosage would raise the belief in her age group to as much as $0.40+0.60\times0.9=0.94$, far above the bound, so her dosage would have to be deleted.

Now consider a mechanism that deletes for each value just what that value requires: \schele{Medication} alone for \data{65+}, and \schele{Dosage} alone for the two younger groups. An adversary that knows the mechanism and sees Alice's \schele{Dosage} still in place learns that she is in \data{65+}, and its belief jumps to $1$, although the remaining data alone support only $0.46$. We call this \emph{mask-pattern leakage}. \infdel{} never has to worry about it: its mask is the same for every value, which is why \minalg{} deletes Alice's dosage and why the mask reveals nothing. The moment a guarantee tolerates some inference, it creates room for value-dependent masks, which can save further deletions, and the choice of such a mask can itself disclose the deleted value. A quantitative guarantee therefore has to bound what the mask reveals as well as what the remaining data reveal.

\smallskip\noindent\textbf{\diffinfdelfull~(\diffinfdel).}
Some inference cannot be removed by any deletion, not even under \infdel{}: background knowledge alone lets the adversary believe each value of the target cell with probability up to $P$, the $0.40$ above. We call $P$ the \emph{baseline prior}. \diffinfdel{} requires that, given a \emph{bound factor} $\alpha\in[1,1/P)$ set by policy, the adversary's belief in the deleted value after observing both the remaining data and the mask be at most $\alpha P$. For $\alpha=1$, no inference through the dependencies is tolerated, as under \infdel{}. To our knowledge, \diffinfdel{} is the first deletion guarantee for approximate dependencies. Like $\beta$-likeness~\cite{CaoKarras2012} and Pufferfish~\cite{pufferfish}, it bounds belief relative to a baseline for a declared class of adversaries: those that know the mechanism and the weighted dependencies, see the database only after the deletion, and infer the deleted value through the dependencies. \diffinfdel{} splits $\alpha$ between the two channels, the dependencies and the mask, and bounds each with its share (Fig.~\ref{fig:budget}).

\smallskip\noindent\textbf{Bounding dependency leakage.}
We call the probability that the inference chains determine the deleted value beyond chance the \emph{dependency leakage}, e.g., the $0.10$ and $0.19$ above. Computing it exactly is \#P-hard. We bound it from above by a noisy-OR over the chains and enforce the dependency share of $\alpha$ against that bound.

\smallskip\noindent\textbf{Bounding mask-pattern leakage.}
We measure mask-pattern leakage as DP would, by how much the choice of the mask can multiply the odds of the deleted value, and bound it through \emph{masking privacy}, which adapts Blowfish privacy~\cite{blowfish14} to deletion: changing the deleted value, or the values of the cells that may be deleted along with it, changes the probability of each mask by at most a bounded factor. The two bounds compose into the bound $\alpha P$.

A mechanism that selects the same mask, or the same distribution over masks, for every possible value of the deleted cells reveals nothing through its choice. Its masks can still be smaller than \minalg{}'s, since they only have to keep dependency leakage within its share of $\alpha$ rather than block every inference. In the example, always deleting Alice's \schele{Medication} and \schele{Dosage} blocks $\sigma_1$ and $\sigma_3$ whatever her age group is and keeps her \schele{ZIP} code, which \minalg{} deletes.

\smallskip\noindent\textbf{\diffinfdel{} mechanisms.}
A deletion is \emph{demand-driven} when an individual requests it, as Alice does, and \emph{retention-driven} when a retention period triggers it, e.g., when the hospital strips expired attributes from the analytics copy once a month~\cite{BuildingDelCompDB,Sarkar2022Timely}. \expalg{} enumerates masks and bounds their dependency leakage offline, once per attribute, which suits retention-driven deletions. \gumalg{} searches a small family of masks online, which suits demand-driven ones. By default, both release only masks that keep belief within the bound for every possible value of the deleted cells. If a policy tolerates a small probability $\delta$ of exceeding the bound, both may also adapt the mask to the deleted value.

\smallskip\noindent\textbf{Contributions.} In summary, we:\\
(1)~formalize an inference model for weighted dependencies~(Sec.~\ref{sec:preliminaries}) and \diffinfdel{}, a single bound $\alpha P$ on belief in a deleted value~(Sec.~\ref{sec:problem});\\
(2)~show that computing dependency leakage exactly is \#P-hard and bound it by a noisy-OR over the inference chains~(Sec.~\ref{sec:leakage});\\
(3)~bound mask-pattern leakage by masking privacy and show how the two bounds compose~(Sec.~\ref{sec:mask-pattern});\\
(4)~design \expalg{} for retention-driven and \gumalg{} for demand-driven deletions, and prove and confirm experimentally that masking privacy limits how far a mechanism can adapt its mask~(Sec.~\ref{sec:mechanisms});\\
(5)~evaluate both on seven datasets against \minalg{}~\cite{Chakraborty2024}~(Sec.~\ref{sec:evaluation}). At $\alpha=1.25$, \expalg{} avoids \evParExpBLo\% to \evParExpBHi\% of \minalg{}'s auxiliary deletions, although bounding mask-pattern leakage costs 7.6 to 32.6 percentage points of the possible savings. Against a learned imputer, belief exceeds the bound on at most \evPairImpMax{} percentage points more requests than under \minalg{}. Proofs are deferred to the full version\iffullversion\else~\cite{fullversion}\fi.
\section{Preliminaries}
\label{sec:preliminaries}\label{sec:inference-space}
We present the data model and dependencies, define masks and deletion mechanisms, and recall inference-aware deletion.

\subsection{Data and Dependencies}
\label{sec:data}

For notational ease, let $D$ be a database with a single relation containing tuples $t_1,\ldots,t_n$. A \emph{cell} $c=t[A]$ is attribute $A$ of tuple $t$, and $D[c]\in\dom(A)$ is its value in $D$. Domains are finite and have at least two values. We write $D\setminus C$ for $D$ with the cells in the set $C$ deleted, i.e., set to \data{null}. A deletion request names a \emph{target cell} $c^*$ with value $v=D[c^*]$. In Fig.~\ref{fig:running-example}, $c^*=t_1[\schele{AgeGroup}]$ and $v=\data{65+}$.

\noindent\textbf{Dependencies.}
We express dependencies as \emph{relational dependency rules} (RDRs)~\cite{Chakraborty2024}, which subsume functional dependencies (FDs), denial constraints (DCs), and their conditional variants~\cite{Fan2008, CondDep}. An RDR $\sigma$ consists of
(i)~a dependency $A(u)\not\perp A_1(u_1),\allowbreak\ldots,\allowbreak A_p(u_p)$ between its \emph{head} $A(u)$ and its \emph{tail} $\{A_1(u_1),\allowbreak\ldots,\allowbreak A_p(u_p)\}$, and
(ii)~a condition query $Q$, i.e., a conjunction of predicates over the tuple variables $u,u_1,\ldots,u_p$.
For example, $\sigma_2$ consists of $\schele{AgeGroup}(u)\not\perp\schele{AgeGroup}(u_1)$ and $u.\schele{ZIP}=u_1.\schele{ZIP}$, i.e., the age groups of patients with the same ZIP code are not independent.
We write $\Sigma$ for the given set of RDRs, $\Gamma\subseteq\Sigma$ for the \emph{integrity constraints}, i.e., the DCs that the schema declares and that always hold (here, $\Gamma=\{\sigma_1\}$), and $\mathcal{F}_\Gamma$ for the set of databases that satisfy $\Gamma$.

\begin{figure}[h!]
\centering
\small
\setlength{\tabcolsep}{2pt}
\begin{tabular}{|c|l|l|c|}
\hline
$\sigma$ & \textbf{Dependency $\Delta$} & \textbf{Condition $Q$} ($u\neq u_1$) & $w_{\sigma}$ \\
\hline
$\sigma_1$ & $\schele{AgeGroup}(u) \not\perp \schele{Medication}(u)$ & \texttt{u.Medication = DrugA} & 1 \\
\hline
$\sigma_2$ & $\schele{AgeGroup}(u) \not\perp \schele{AgeGroup}(u_1)$ & \texttt{u.ZIP = u1.ZIP} & 0.10 \\
\hline
$\sigma_3$ & $\schele{AgeGroup}(u) \not\perp \schele{Disease}(u), \schele{Dosage}(u)$ &
\begin{tabular}[t]{@{}l@{}}
\texttt{u.AgeGroup IN} \\
\texttt{\ \ (Under40, \data{40--64})}
\end{tabular}
& 0.9 \\
\hline
\end{tabular}
\caption{RDRs for the running example.}
\label{fig:rdrs}
\vspace{-.25cm}
\end{figure}

\begin{example}
\label{ex:instantiation}\label{ex:reinference}
Alice's medication is \data{DrugA}, so $\sigma_1$ yields the instantiation $e_1: t_1[\schele{AgeGroup}]\not\perp t_1[\schele{Medication}]$. She shares her ZIP code only with $t_2$, so $\sigma_2$ yields $e_2: t_1[\schele{AgeGroup}]\not\perp t_2[\schele{AgeGroup}]$. The RDR $\sigma_3$ applies only to patients under 65 and yields none for her. If only $c^*$ is deleted, $e_1$ infers it from \schele{Medication}. If \schele{Medication} is deleted as well, $e_2$ still infers $c^*$ from the age group of $t_2$ and both ZIP codes.
\end{example}

\noindent\textbf{Instantiations and inference.}
Each combination $(t_i,t_{i_1},\allowbreak\ldots,\allowbreak t_{i_p})$ of tuples that satisfies $Q$ yields an \emph{instantiation} $e: t_i[A]\not\perp t_{i_1}[A_1],\allowbreak\ldots,\allowbreak t_{i_p}[A_p]$ of $\sigma$. Its head and tail cells are its \emph{dependency cells}, and the other cells that $Q$ reads, e.g., both \schele{ZIP} cells for $e_2$, are its \emph{witnesses}. $\textsf{Cells}(e)$ denotes all these cells, and $\Sigma(D)$ the set of all instantiations on $D$. An instantiation $e$ \emph{infers} a dependency cell if all other cells in $\textsf{Cells}(e)$ are known, i.e., visible or already inferred. Otherwise, $e$ is \emph{blocked}. A set $S$ of instantiations infers $c^*$ from $D\setminus C$ if its instantiations, applied one after another, infer $c^*$.

\subsection{Deletion Mechanisms and Masks}
\label{sec:masks}

\noindent\textbf{Inference zone.}
Blocking an inference of $c^*$ requires deleting further cells. The \emph{inference zone} $\mathcal{Z}$ of $c^*$ consists of all other cells that may be deleted and that the dependencies could use to infer $c^*$, here Alice's cells \schele{Medication} ($\sigma_1$), \schele{ZIP} ($\sigma_2$), \schele{Disease}, and \schele{Dosage} (both $\sigma_3$). The application determines which cells may be deleted (the \emph{deletion scope}), e.g., the requester's data~\cite{albab2023k9db,Chakraborty2024}, but not data that may be retained under data regulations~\cite{shastri2019understanding,chakraborty2023data}. Our scope is the requester's non-key cells. Def.~\ref{def:zone} constructs $\mathcal{Z}$ without reading the values in the scope, so $\mathcal{Z}$ does not reveal them.

\begin{definition}[Mask and Deletion Mechanism]
\label{def:mask}
Let $c^*$ be a target cell in a database $D$ with inference zone $\mathcal{Z}$. A \emph{mask} is a set $M\subseteq\mathcal{Z}$ of cells that are deleted together with $c^*$, and $D\setminus (M \cup \{c^*\})$ is the \emph{release}. A \emph{deletion mechanism} $\mathbb{M}$ is a possibly randomized algorithm that, given $D$ and $c^*$, outputs a mask $M=\mathbb{M}(D,c^*)$.
\end{definition}

The mechanism in \stepno{1}, Fig.~\ref{fig:adversary} outputs the mask $M = \{t_1[\schele{Medication}], \allowbreak t_1[\schele{AgeGroup}] \}.$ The two cells are \data{null} in the release.


\tikzset{
  acell/.style={draw=black!60, minimum height=4.4mm, minimum width=16mm, inner sep=1pt, text height=1.7ex, text depth=0.4ex, line width=0.4pt, fill=white, font=\small},
  atgt/.style={acell, fill=red!22, draw=red!70!black},
  amsk/.style={acell, fill=orange!28, draw=orange!80!black},
  anul/.style={acell, fill=black!12, text=black!70},
  achip/.style={acell, minimum width=10mm, minimum height=4.1mm},
  akey/.style={acell, minimum width=5.2mm, minimum height=3.7mm},
  ahdr/.style={font=\small, text=black!75, inner sep=0.5pt, text height=1.7ex, text depth=0.45ex},
  astep/.style={circle, fill=black!72, text=white, font=\small\bfseries, inner sep=0pt, minimum size=3.5mm},
  atitle/.style={font=\small, anchor=west, inner sep=0pt, text height=1.7ex, text depth=0.45ex},
  anote/.style={font=\small, text=black!75, inner sep=1pt},
  alab/.style={font=\small, anchor=west, inner sep=0pt, align=left},
  aval/.style={font=\small, inner sep=1pt},
  aarr/.style={-{Latex[length=1.8mm]}, line width=0.7pt},
}
\begin{figure*}[t]
\centering
\begin{tikzpicture}[font=\small,
  nsym/.style={font=\small, anchor=west, inner sep=0pt},
  ntxt/.style={font=\small, anchor=west, inner sep=0pt, text=black!85}]
\node[astep] at (0.18,0) {1};
\node[atitle] at (0.46,0) {\textbf{Deletion:} the mechanism $\mathbb{M}$ deletes the target cell and a mask from $D$};
\foreach \x/\a in {1.25/Medication, 2.85/ZIP, 4.45/AgeGroup, 7.85/Medication, 9.45/ZIP, 11.05/AgeGroup}{
  \node[ahdr] at (\x,-0.36) {\schele{\a}};
}
\node[font=\small, anchor=east, inner sep=1pt] at (0.42,-0.72) {$t_1$};
\node[amsk] at (1.25,-0.72) {DrugA}; \node[acell] at (2.85,-0.72) {92617}; \node[atgt] at (4.45,-0.72) {65+};
\node[anote, anchor=north] at (1.25,-0.95) {mask $M$};
\node[anote, anchor=north] at (4.45,-0.95) {target cell $c^*$};
\draw[aarr] (5.37,-0.72) -- node[above, font=\small, inner sep=1.5pt] {$\mathbb{M}$} (6.93,-0.72);
\node[anul] at (7.85,-0.72) {\data{null}}; \node[acell] at (9.45,-0.72) {92617}; \node[anul] at (11.05,-0.72) {\data{null}};
\node[anote, anchor=north] at (9.45,-0.95) {release $D\setminus(M\cup\{c^*\})$};
\draw[aarr] (11.97,-0.72) -- (12.42,-0.72);
\node[astep] at (12.73,0) {2};
\node[atitle] at (13.01,0) {\textbf{Adversary}};
\node[anote, anchor=north west, text width=5.0cm, align=left, inner sep=0pt] at (12.55,-0.24)
  {sees the release and which cells are deleted. It knows the weighted $\Sigma$, $\Gamma$, and $\mathbb{M}$, and has a prior $\pi$.};
\def\ba{3.90}\def\bb{6.75}\def\bc{9.60}\def\bd{12.45}\def\be{17.60}
\def\xa{5.325}\def\xb{8.175}\def\xc{11.025}
\def\xv{13.00}\def\xk{13.48}\def\xt{13.66}
\def\yt{-1.58}
\node[astep] at (0.18,\yt) {3};
\node[atitle] at (0.46,\yt) {\textbf{Possible databases} $\poss{D}$ that agree with the release: the actual database $D$ and, e.g., $D'$ and $D''$};
\node[alab] at (0,\yt-0.43) {values of};
\node[akey, fill=orange!28, draw=orange!80!black] at (1.72,\yt-0.43) {$M$};
\node[akey, fill=red!22, draw=red!70!black] at (2.36,\yt-0.43) {$c^*$};
\node[alab] at (2.72,\yt-0.43) {in};
\foreach \x/\nm/\tr/\dg in {\xa/$D$/DrugA/65+, \xb/$D'$/DrugB/40--64, \xc/$D''$/DrugB/Under40}{
  \node[font=\small, inner sep=1pt] at (\x-1.12,\yt-0.43) {\nm};
  \node[achip, fill=orange!28, draw=orange!80!black] at (\x-0.30,\yt-0.43) {\tr};
  \node[achip, fill=red!22, draw=red!70!black, minimum width=11.5mm] at (\x+0.775,\yt-0.43) {\dg};
}
\node[anote, anchor=west, text=black!55] at (\bd+0.12,\yt-0.43) {not possible (violates $\sigma_1$):};
\node[achip, draw=black!35, densely dashed, text=black!50] at (\bd+3.74,\yt-0.43) {DrugA};
\node[achip, draw=black!35, densely dashed, text=black!50, minimum width=11.5mm] at (\bd+4.725,\yt-0.43) {40--64};
\node[astep] at (0.18,\yt-0.86) {4};
\node[atitle] at (0.46,\yt-0.86) {\textbf{Sources of belief}};
\node[anote, text=black!55] at (\xb,\yt-0.86) {what each possible database contributes};
\node[aval, font=\small\bfseries, anchor=west] at (\bd+0.12,\yt-0.86) {bounded by};
\draw[black!45, line width=0.3pt] (0,\yt-1.05) -- (\be,\yt-1.05);
\node[alab] at (0,\yt-1.25) {(i) background knowledge};
\node[aval] at (\xa,\yt-1.25) {$\pi(D)$}; \node[aval] at (\xb,\yt-1.25) {$\pi(D')$}; \node[aval] at (\xc,\yt-1.25) {$\pi(D'')$};
\node[aval] at (\xv,\yt-1.25) {$P$};
\node[alab] at (0,\yt-1.59) {(ii) unblocked inferences};
\node[aval] at (\xa,\yt-1.59) {$r_\Sigma(D,M)$}; \node[aval] at (\xb,\yt-1.59) {$r_\Sigma(D',M)$}; \node[aval] at (\xc,\yt-1.59) {$r_\Sigma(D'',M)$};
\node[aval] at (\xv,\yt-1.59) {$L_0$};
\draw[black!60, line width=0.4pt] (\xk-0.07,\yt-1.13) -- (\xk,\yt-1.13) -- (\xk,\yt-1.71) -- (\xk-0.07,\yt-1.71);
\node[aval, anchor=west] at (\xt,\yt-1.25) {remaining data (Sec.~\ref{sec:leakage}):};
\node[aval, anchor=west] at (\xt,\yt-1.59) {$P+(1{-}P)\,L_0=\alpha_L P$};
\node[alab] at (0,\yt-1.93) {(iii) choice of the mask};
\node[aval] at (\xa,\yt-1.93) {$\Pr[\mathbb{M}(D,c^*){=}M]$}; \node[aval] at (\xb,\yt-1.93) {$\Pr[\mathbb{M}(D',c^*){=}M]$}; \node[aval] at (\xc,\yt-1.93) {$\Pr[\mathbb{M}(D'',c^*){=}M]$};
\node[aval] at (\xv,\yt-1.93) {$e^{\varepsilon_m}$};
\node[aval, anchor=west] at (\xt,\yt-1.93) {factor $\alpha/\alpha_L$ (Sec.~\ref{sec:mask-pattern})};
\draw[black!45, line width=0.3pt] (0,\yt-2.11) -- (\be,\yt-2.11);
\node[alab, font=\small\bfseries] at (0,\yt-2.31) {belief in $v$};
\node[aval] at ({(\ba+\bd)/2},\yt-2.31) {$\Pr_\pi[\,\mathbf{D}[c^*]{=}v\mid D\setminus (M \cup \{c^*\}),\ \mathbb{M}(\mathbf{D},c^*){=}M\,]$};
\node[aval, anchor=west] at (\bd+0.12,\yt-2.31) {$\le\; e^{\varepsilon_m}\cdot\alpha_L P\;=\;\boldsymbol{\alpha P}$};
\foreach \b in {\ba,\bb,\bc,\bd}{\draw[black!35, line width=0.3pt] (\b,\yt-0.22) -- (\b,\yt-0.64);}
\foreach \b in {\ba,\bd}{\draw[black!35, line width=0.3pt] (\b,\yt-1.05) -- (\b,\yt-2.47);}
\foreach \b in {\bb,\bc}{\draw[black!35, line width=0.3pt] (\b,\yt-1.05) -- (\b,\yt-2.11);}
\def\yn{-4.32}
\draw[densely dotted, black!55, line width=0.5pt] (0,\yn) rectangle (\be,\yn-1.71);
\node[anote, font=\small\bfseries, text=black!75, fill=white, inner sep=1.5pt, anchor=west] at (0.12,\yn) {Summary of Notation};
\foreach \x in {6.85,12.95}{\draw[densely dotted, black!55, line width=0.5pt] (\x,\yn) -- (\x,\yn-1.71);}
\def\ns{0.322}
\foreach \i/\sym/\txt in {
  0/{$D$, $c^*$}/{database, target cell},
  1/{$\sigma$, $w_\sigma$}/{weighted RDR, its weight},
  2/{$\Sigma$, $\Sigma(D)$}/{set of RDRs, their instantiations on $D$},
  3/{$\Gamma$, $\mathcal{F}_\Gamma$}/{integrity constraints, databases satisfying $\Gamma$},
  4/{$\mathcal{Z}$}/{inference zone of $c^*$}}{
  \node[nsym] at (0.12,\yn-0.28-\ns*\i) {\sym}; \node[ntxt] at (1.47,\yn-0.28-\ns*\i) {\txt};
}
\foreach \i/\sym/\txt in {
  0/{$\mathcal{H}^{c^*}[D]$}/{dependency hypergraph of $c^*$},
  1/{$\Mdet$}/{mask of \minalg{} (guarantees \infdel)},
  2/{$P$}/{baseline prior (belief after \infdel)},
  3/{$r_\Sigma(D,M)$}/{dependency leakage},
  4/{$\mathcal{L}(\mathcal{H},M)$}/{noisy-OR bound of the mask $M$ on $\mathcal{H}$}}{
  \node[nsym] at (6.97,\yn-0.28-\ns*\i) {\sym}; \node[ntxt] at (8.32,\yn-0.28-\ns*\i) {\txt};
}
\foreach \i/\sym/\txt in {
  0/{$L_0$}/{leakage tolerance},
  1/{$\alpha$}/{bound factor, $\alpha=e^{\varepsilon_m}\alpha_L$},
  2/{$\alpha_L$}/{dependency factor},
  3/{$\varepsilon_m$}/{masking-privacy parameter},
  4/{$\delta$}/{failure probability}}{
  \node[nsym] at (13.07,\yn-0.28-\ns*\i) {\sym}; \node[ntxt] at (14.07,\yn-0.28-\ns*\i) {\txt};
}
\end{tikzpicture}
\vspace{-6pt}
\caption{Data model and adversary.}
\label{fig:adversary}
\vspace{-12pt}
\end{figure*}

\subsection{Inference-Aware Deletion}
\label{sec:seal}

\noindent Prior approaches determine, from given rules, what to delete along with the target cell $c^*$. In privacy-compliant deletion~\cite{albab2023k9db,CohnDeletionSocialNetwrks,Tsai2023Edna}, the rules are, e.g., ownership annotations in K9db~\cite{albab2023k9db} and edge annotations on a data graph in Meta's DelF~\cite{CohnDeletionSocialNetwrks}. These systems delete the data that the rules connect to $c^*$ and implicitly assume that the remaining data do not reveal $c^*$. Inference-aware deletion~\cite{Chakraborty2024} makes this requirement explicit, as in inference control~\cite{SuO91,BrodskyFarkasJajodia2000,Vimercati2014,DongWang2018,TattleTale}. Its rules are the RDRs in $\Sigma$. Its mechanism \minalg{} instantiates the RDRs, finds every sequence of instantiations that can infer $c^*$, and outputs a smallest mask $\Mdet$ under which none of them infers $c^*$.

\begin{example}
\label{ex:seal}
In Example~\ref{ex:instantiation}, deleting Alice's \schele{Medication} blocks $e_1$, and deleting her \schele{ZIP} blocks $e_2$. Since \minalg{} does not read the values that may be deleted, it also instantiates $\sigma_3$, which would infer $c^*$ from \schele{Disease} and \schele{Dosage} if Alice were under 65, and deletes \schele{Dosage}. Thus, $\Mdet=\{\schele{Medication},\allowbreak\schele{ZIP},\allowbreak\schele{Dosage}\}$. A mechanism that deleted \schele{Dosage} only for patients under 65 would reveal $v$, because a visible dosage would then imply \data{65+}.
\end{example}

\smallskip\noindent\textbf{Guarantee.}
The guarantee of~\cite{Chakraborty2024}, which we refer to as \infdel{}, requires a mask under which $\Sigma$ cannot infer $c^*$ on any of the \emph{possible databases} $\poss{D}$, i.e., the databases in $\mathcal{F}_\Gamma$ that agree with $D$ on all cells outside $\mathcal{Z}\cup\{c^*\}$ (\stepno{3} in Fig.~\ref{fig:adversary}). The mask $\Mdet$ is such a mask.


\begin{definition}[Blocking Mask~\cite{Chakraborty2024}]
\label{def:blocking}
Let $c^*$ be a target cell in a database $D\in\mathcal{F}_\Gamma$ with inference zone $\mathcal{Z}$, and $M\subseteq\mathcal{Z}$ a mask. The mask $M$ \emph{blocks every inference} on a database $D'$ if no set $S\subseteq\Sigma(D')$ of instantiations infers $c^*$ from the release $D'\setminus(M\cup\{c^*\})$. The mask $M$ is \emph{blocking} if it blocks every inference on every $D'\in\mathrm{Poss}(D)$.
\end{definition}

 \minalg{} outputs a smallest blocking mask, $M_{\det}$. Blocking is a  property of the mask and $\Sigma$. The protection it gives the user is a bound on what an adversary can believe about $c^*$, which~\cite{Chakraborty2024} does not state. We state it next, since $\alpha$-\infdel{} relaxes exactly this bound.

\smallskip\noindent\textbf{Adversary.}
The adversary (\stepno{2} in Fig.~\ref{fig:adversary}) sees only the release $D\setminus(M\cup\{c^*\})$, i.e., the values of all remaining cells, and knows which of the deleted cells is the target cell. It also knows the schema, $\Sigma$, $\Gamma$, and which cells belong to $\mathcal{Z}\cup\{c^*\}$, so only the possible databases (\stepno{3} in Fig.~\ref{fig:adversary}) are consistent with what it sees. We model it as follows.

\begin{definition}[Adversary]
\label{def:adversary}
An \emph{adversary} is a probability distribution $\pi$ over the possible databases $\poss{D}$ with $\pi(D)>0$, called its \emph{prior}.
\end{definition}

\noindent The prior models the adversary's background knowledge~\cite{Rastogi2007,pufferfish}. Given the release of a possible database $D'$ under a mask $M$, the adversary's \emph{belief from the remaining data} is the posterior probability $\Pr_\pi[\,\mathbf{D}[c^*]=D'[c^*]\mid D'\setminus (M \cup \{c^*\})\,]$ that $c^*$ has the value $D'[c^*]$, where $\mathbf{D}$ is a random database drawn from $\pi$.

\begin{definition}[Baseline Prior]
\label{def:baseline}
A value $P\in(0,1)$ is a \emph{baseline prior} of an adversary $\pi$ if, for every database $D'$ with $\pi(D')>0$, its belief from the remaining data under the mask $\Mdet$ is at most $P$, i.e.,
$\Pr_\pi[\,\mathbf{D}[c^*]=D'[c^*]\mid D'\setminus (\Mdet \cup \{c^*\})\,]\;\le\;P.$
\end{definition}

\noindent\textcolor{black}{ $P$ is what the adversary knows about $c^*$ when nothing it could infer from is visible, e.g., how common each age group is among patients with Alice's disease, which gives $0.40$, $0.35$, and $0.25$ in Sec.~1. No deletion lowers it.}

\infdel{} bounds the inferences that can be derived from the RDRs in $\Sigma$ for the target cell $c^*$. Its guarantee rests on an assumption about adversaries whose inferences go through $\Sigma$: once every such inference is blocked, the adversary gains nothing over its prior.

\begin{assumption}[Completeness]
\label{as:complete}
Let $\pi$ be an adversary with baseline prior $P$. For every database $D'$ with $\pi(D')>0$ and every mask $M\subseteq\mathcal{Z}$ that blocks every inference on $D'$,
$\Pr_\pi[\,\mathbf{D}[c^*]=D'[c^*]\mid D'\setminus (M \cup \{c^*\})\,]\;\le\;P.$
\end{assumption}

Under Completeness, a blocking mask holds the adversary at its baseline: the cells of $\mathcal{Z}$ it leaves visible add nothing once every inference through them is blocked. This is the guarantee \infdel{} provides; $\alpha$-\infdel{} relaxes it to masks that leave some inferences open (Sec.~\ref{sec:problem}) and coincides with it for $\alpha=1$.

\section{\diffinfdel}
\label{sec:problem}
To define \diffinfdel, we extend RDRs with weights~(Sec.~\ref{sec:weights}), extend \infdel's adversary and its completeness assumption to weighted dependencies~(Sec.~\ref{sec:adversary}), and then state the guarantee (Sec.~\ref{sec:guarantee}).

\subsection{Weighted Dependencies}
\label{sec:weights}

As for approximate dependencies~\cite{Parciak2024,Xiao2022,Caruccio2021,Kuang2024}, each RDR $\sigma$ has a \emph{weight} $w_\sigma\in(0,1]$. The weight indicates how often an instantiation of $\sigma$ determines one of its dependency cells from the others, corrected for chance~\cite{Parciak2024}, and is estimated from the data by dependency discovery~\cite{Parciak2024,Fan2008}. Here, $\sigma_1$, $\sigma_2$, and $\sigma_3$ have the weights $1$, $0.10$, and $0.9$, respectively. The constraints in $\Gamma$ have weight~1. Each instantiation $e\in\Sigma(D)$ of $\sigma$ inherits the weight $w_e=w_\sigma$. We model $e$ as \emph{informative}, i.e., as determining the missing dependency cell, with probability $w_e$. As in probabilistic databases~\cite{suciu2011probabilistic} and ProbLog~\cite{DeRaedt2007}, we assume that the instantiations are informative independently of each other. Instantiations of the same RDR with the same cells count as one, since they carry the same evidence.

\begin{definition}[Dependency Leakage]
\label{def:inference-model}
Let $c^*$ be a target cell in a database $D$, $\Sigma$ a set of weighted RDRs, and $M$ a mask. The \emph{dependency leakage} $r_\Sigma(D,M)$ is the probability that the informative instantiations infer $c^*$ from the release $D\setminus(M\cup\{c^*\})$, i.e.,
$r_\Sigma(D,M)=\allowbreak\sum_{S}\ \prod_{e\in S}w_e\allowbreak\prod_{e\in\Sigma(D)\setminus S}(1-w_e),$ where $S$ ranges over the sets $S\subseteq\Sigma(D)$ that infer $c^*$ from this release.
\end{definition}

\begin{example}
\label{ex:dependency-leakage}
Under the mask $\{\schele{Medication}\}$, only $e_2$ can infer $c^*$, and it is informative with probability $0.10$. This probability is the dependency leakage $r_\Sigma(D,\{\schele{Medication}\})$ that we define next. If a second patient in Alice's ZIP code were also in \data{65+}, two instantiations could infer $c^*$, and at least one of them would be informative with probability $1-0.90^2=0.19$. Under a mask that blocks every inference, e.g., $\Mdet$, no instantiation can infer $c^*$, and the dependency leakage is~$0$.
\end{example}

\subsection{Adversary Model}
\label{sec:adversary}\label{sec:model}\label{subsec:chains}

\noindent The adversary of \diffinfdel\ is that of \infdel, which sees the release and knows which cells are deleted. In addition, it knows the weights and the mechanism $\mathbb{M}$ with its parameters (Fig.~\ref{fig:adversary}), since a guarantee must not rely on a secret algorithm~\cite{Wong2007Minimality,Xiao2010Transparent}. It can reason about why $\mathbb{M}$ chose the mask $M$: unlike $\Mdet$, the mask $M$ may depend on the deleted values, so its choice alone can reveal $v$ (Ex.~\ref{ex:seal}).

\noindent\textbf{Adversary's belief.}
The \emph{belief} of the adversary in $v$ is therefore the posterior probability $\Pr_\pi[\,\mathbf{D}[c^*]=v\mid D\setminus (M \cup \{c^*\}),\ \mathbb{M}(\mathbf{D},c^*)=M\,]$, given the release and the choice of the mask. Here, $\Pr_\pi$ also covers the random choices of $\mathbb{M}$, which are independent of $\pi$, and $\Pr$ denotes probabilities over these choices alone. The belief has three sources (\stepno{4} in Fig.~\ref{fig:adversary}): (i)~background knowledge, which $P$ bounds; (ii)~inferences that the mask does not block; (iii)~the choice of the mask.
Sources (i) and (ii) make up the belief from the remaining data, which we bound in Sec.~\ref{sec:leakage}. We bound Source~(iii) in Sec.~\ref{sec:mask-pattern}.

\hyperref[as:complete]{Completeness} (Sec.~\ref{sec:seal}) bounds the belief from the remaining data only for masks that block every inference. \diffinfdel{} also allows masks that leave inferences open, e.g., $\{\schele{Medication},\allowbreak\schele{Dosage}\}$, which leaves $e_2$ unblocked. The adversary then guesses $v$ correctly from background knowledge with probability at most $P=0.40$, and otherwise $e_2$ reveals $v$ with probability $0.10$, so its belief is at most $0.40+0.60\cdot0.10=0.46$. We extend \hyperref[as:complete]{Completeness} to state this bound for every mask. Intuitively, the remaining data inform the adversary about $c^*$ only through $\Sigma$, and each dependency helps it at most with its weight.

\begin{assumption}[Weighted Completeness]
\label{as:coverage}
Let $\pi$ be an adversary with baseline prior $P$. For every database $D'$ with $\pi(D')>0$ and every mask $M\subseteq\mathcal{Z}$,
\begin{equation}
\label{eqn:bounded}
\small
    \Pr\nolimits_\pi[\,\mathbf{D}[c^*]=D'[c^*]\mid D'\setminus (M \cup \{c^*\})\,]\;\le\;P+(1-P)\,r_\Sigma(D',M).
\end{equation}
\end{assumption}

\noindent An adversary \emph{satisfies} \wcomp{} if Eqn.~\eqref{eqn:bounded} holds for it. The right-hand side is the belief of a \emph{reference adversary} that guesses the value correctly with probability $P$ and otherwise infers it with probability $r_\Sigma(D',M)$. \wcomp{} extends \hyperref[as:complete]{Completeness}: if $M$ blocks every inference on $D'$, then $r_\Sigma(D',M)=0$ and the bound is $P$. If all weights are~1, $r_\Sigma$ is~0 or~1, the bound is trivial for~1, and \wcomp{} is exactly \hyperref[as:complete]{Completeness}.


\subsection{The \diffinfdel\ Guarantee and Problem}
\label{sec:guarantee}


\begin{definition}[\diffinfdel]
\label{def:tau-infdel}
Let $\Sigma$ be the dependencies, $\Gamma$ the integrity constraints, $P$ the baseline prior, $\alpha\in[1,1/P)$ a bound factor, and $\delta\in[0,1)$ a failure probability. A mask $M$ that a deletion mechanism $\mathbb{M}$ outputs on $D$ with positive probability is \emph{$\alpha$-safe} if every adversary with baseline prior $P$ that satisfies \wcomp{} has a belief of at most $\alpha P$ in the value $v$ of $c^*$. The mechanism $\mathbb{M}$ satisfies \emph{\diffinfdel} if, for every database $D\in\mathcal{F}_\Gamma$ and every target cell $c^*$ of $D$, it outputs an $\alpha$-safe mask with probability at least $1-\delta$ over its random choices~\cite{Machanavajjhala2008}.
\end{definition}

\noindent \diffinfdel\ bounds the belief relative to $P$, as DP bounds it relative to the prior~\cite{Dwork2014,KasiviswanathanSmith2014}, since no deletion removes background knowledge. A fixed bound of $0.50$, e.g., could not be met for $P=0.60$. A separate baseline for each value, as in $\beta$-likeness~\cite{CaoKarras2012}, would protect rare values better, but a mask that does not depend on $v$ would then have to meet the lowest of these bounds. The bound factor is below $1/P$, so that the bound $\alpha P$ is below~1. For $\delta=0$, every mask that $\mathbb{M}$ outputs is $\alpha$-safe; $\delta>0$ lets a mechanism adapt the mask to the deleted value, at the risk of exceeding the bound with probability at most $\delta$ (Sec.~\ref{sec:mechanisms}). For $\alpha=1$, or if all weights are~1, \diffinfdel\ tolerates no inference through $\Sigma$, like \infdel.

\smallskip\noindent\textbf{Problem.}
Given $\Sigma$, $\Gamma$, $P$, $\alpha$, and $\delta$, the problem is to design a deletion mechanism $\mathbb{M}$ that satisfies \diffinfdel. We compare mechanisms by their \emph{cost}, i.e., their expected mask size $\mathbb{E}\big[|\mathbb{M}(D,c^*)|\big]$ over their random choices.

\smallskip\noindent\textbf{Solution overview.}
\label{sec:problem-formalization}
Our mechanisms keep the belief in $v$ within the bound in three steps, where $\varepsilon_m$ is the masking-privacy parameter and $\mathcal{L}$ a noisy-OR bound on the dependency leakage:
\begin{equation*}
\begin{aligned}
\small
\textit{belief}\;&\le\; e^{\varepsilon_m}\big(P+(1-P)\,r_\Sigma(D,M)\big)
\le\; e^{\varepsilon_m}\big(P+(1-P)\,\mathcal{L}\big) \;\le\;\alpha P.
\end{aligned}
\end{equation*}
First, masking privacy limits the effect of the choice of the mask to a factor of $e^{\varepsilon_m}$ (Sec.~\ref{sec:mask-pattern}), and \wcomp{} bounds the rest. Second, computing $r_\Sigma$ is \#P-hard (Thm.~\ref{thm:hardness}), so we replace it by the upper bound $\mathcal{L}$ (Sec.~\ref{sec:leakage}). Third, we split $\alpha$ between the two factors (Fig.~\ref{fig:budget}), which determines how small $\mathcal{L}$ must be.

\color{black}

\section{Bounding Dependency Leakage}
\label{sec:leakage}

By \wcomp, the belief from the remaining data is at most $P+(1-P)\,r_\Sigma(D,M)$ (Eqn.~\eqref{eqn:bounded}), so it suffices to bound the dependency leakage $r_\Sigma(D,M)$. 
Computing it exactly is hard, because the sets of instantiations that infer $c^*$ can overlap. 
Example~\ref{ex:gap} illustrates this and our bound.

\begin{figure}[h]
\centering
\begin{tikzpicture}[
  hcell/.style={draw=black!70, rounded corners=2pt, fill=white, font=\scriptsize, inner sep=2pt, line width=0.5pt, text height=1.6ex, text depth=0.3ex},
  htarget/.style={hcell, fill=orange!30, draw=orange!80!black, line width=0.7pt},
  hedge/.style={line width=1.4pt, line cap=round, -{Latex[length=2mm]}},
  wlabel/.style={font=\scriptsize, inner sep=1pt},
]
\node[hcell]   (payee)  at (0,0.42)   {$t_1[\schele{Payee}]$};
\node[hcell]   (addr)   at (0,-0.42)  {$t_1[\schele{Address}]$};
\node[hcell]   (prov)   at (2.9,0)    {$t_1[\schele{Clinic}]$};
\node[htarget] (diag)   at (6.0,0)    {$c^*=t_1[\schele{AgeGroup}]$};
\draw[hedge, blue!70]         (payee) -- node[wlabel, above=1pt] {$e_a$\,1} (prov);
\draw[hedge, green!60!black]  (addr)  -- node[wlabel, below=1pt] {$e_b$\,1} (prov);
\draw[hedge, orange!80!black] (prov)  -- node[wlabel, above=1pt] {$e_c$\,0.5} (diag);
\end{tikzpicture}

\vspace{1pt}
\footnotesize
\setlength{\tabcolsep}{3pt}
\renewcommand{\arraystretch}{1.0}
\begin{tabular}{@{}lccc@{}}
\toprule
Mask (cells of $t_1$) & Minimal derivations & $\mathcal{L}(M)$ & Exact prob.\\
\midrule
$M_1=\emptyset$ & $\{e_c\}$ & 0.5 & 0.5\\
$M_2=\{\schele{Clinic}\}$ & $\{e_a,e_c\}$, $\{e_b,e_c\}$ & 0.75 & 0.5\\
$M_3=M_2\cup\{\schele{Payee},\schele{Address}\}$ & none & 0 & 0\\
\bottomrule
\end{tabular}
\caption{Hypothetical RDRs on $t_1$. Arrows point to heads.}
\label{fig:multi-edge-paths}
\vspace{-0.5cm}
\end{figure}

\begin{example}\label{ex:gap}\label{ex:nonmonotone}
Fig.~\ref{fig:multi-edge-paths} shows hypothetical RDRs on $t_1$ with three further attributes: the \schele{Clinic} that treats the patient, the account that the insurer paid (\schele{Payee}), and the clinic's \schele{Address}. Each of the latter two determines the clinic exactly ($e_a$, $e_b$), and the clinic determines the age group with weight $0.5$ ($e_c$).

\emph{(1) Ways to infer $c^*$.} Under the empty mask $M_1$, the clinic is visible, and $e_c$ infers $c^*$ with probability $0.5$. The mask $M_2$ masks the clinic, but $e_a$ or $e_b$ infers it, after which $e_c$ applies. There are thus two ways to infer $c^*$, $\{e_a,e_c\}$ and $\{e_b,e_c\}$. Each \emph{succeeds}, i.e., all its instantiations are informative, with probability $0.5$. Under $M_3$, there remains no way to infer $c^*$.

\emph{(2) Bound.} Under $M_2$, the two ways to infer $c^*$ share $e_c$ and succeed exactly if $e_c$ is informative, so the dependency leakage is $0.5$. If they were independent, at least one would succeed with probability $1-(1-0.5)^2=0.75$, which is our noisy-OR bound.

\emph{(3) Masking more can raise the bound.} The mask $M_2$ contains $M_1$, yet the noisy-OR bound rises from $0.5$ to $0.75$, while the dependency leakage stays $0.5$.
\end{example}

\subsection{Hypergraphs and Derivations}
\label{subsec:hypergraph}\label{subsec:max-hypergraph}

\noindent\textbf{Relaxed instantiations.}
Like \minalg{}~\cite{Chakraborty2024}, we instantiate the RDRs without reading the values of the cells that may be deleted, so that the inference zone does not depend on them. A \emph{relaxed instantiation} of an RDR is defined like an instantiation on $D$, except that every predicate of its condition query that reads a cell in the deletion scope is treated as satisfied. For example, $\sigma_3$ has a relaxed instantiation $e_3$ for $t_1$ (Fig.~\ref{fig:running-example-hypergraph}), although $t_1$ is in \data{65+}. The condition of $\sigma_2$ reads $t_1[\schele{ZIP}]$, so $\sigma_2$ has a relaxed instantiation that pairs $t_1$ with each other tuple. Every instantiation on a possible database is a relaxed instantiation.
A relaxed instantiation \emph{reaches} $c^*$ if one of its dependency cells is $c^*$ or a cell of a relaxed instantiation that reaches $c^*$.
Intuitively, such an instantiation can take part in an inference of $c^*$; in Example~\ref{ex:gap}, $e_a$ reaches $c^*$ through $e_c$. We represent the relaxed instantiations that reach $c^*$ as hyperedges over cells.

\begin{definition}[Maximum Hypergraph]
\label{def:max-hypergraph}\label{def:zone}
Let $D$ be a database, $c^*$ a target cell, and $\Sigma$ a set of weighted RDRs. The \emph{maximum hypergraph} of $c^*$ is the weighted hypergraph $\mathcal{H}^{c^*}_{\max}=(V,E_{\max})$ whose set $E_{\max}$ of hyperedges consists of the relaxed instantiations that reach $c^*$, and whose set of nodes is $V=\bigcup_{e\in E_{\max}}\textsf{Cells}(e)$. A hyperedge $e$ connects the cells in $\textsf{Cells}(e)$, and its weight is $w_e$. 
The inference zone $\mathcal{Z}$ of $c^*$ (Sec.~\ref{sec:masks}) is the set of nodes of $\mathcal{H}^{c^*}_{\max}$ in the deletion scope, other than $c^*$.
\end{definition}

\noindent Every possible database $D'\in\poss{D}$ agrees with $D$ outside the deletion scope, so it has the same maximum hypergraph and inference zone as $D$, and $\poss{D'}=\poss{D}$. The \emph{dependency hypergraph} $\mathcal{H}^{c^*}[D']$ on $D'$ keeps the hyperedges of $\mathcal{H}^{c^*}_{\max}$ that are instantiations on $D'$, i.e., $E(\mathcal{H}^{c^*}[D'])=E_{\max}\cap\Sigma(D')$, where $E(\mathcal{H})$ denotes the set of hyperedges of a hypergraph $\mathcal{H}$. We write $\mathcal{H}^{c^*}$ for $\mathcal{H}^{c^*}[D]$. We consider \emph{sub-hypergraphs} $\mathcal{H}$ of $\mathcal{H}^{c^*}_{\max}$, i.e., hypergraphs with $E(\mathcal{H})\subseteq E_{\max}$, and write $\mathcal{H}\subseteq\mathcal{H}'$ if $E(\mathcal{H})\subseteq E(\mathcal{H}')$.

\smallskip\noindent\textbf{Derivations.}
Let $\mathcal{H}\subseteq\mathcal{H}^{c^*}_{\max}$ be a hypergraph and $M\subseteq\mathcal{Z}$ a mask. A set $S\subseteq E(\mathcal{H})$ of hyperedges is a \emph{derivation} of $c^*$ if it infers $c^*$ from the release $D\setminus(M\cup\{c^*\})$ (Sec.~\ref{sec:data}). Whether $S$ is a derivation depends only on which cells $M$ masks, not on their values. A derivation is \emph{minimal} if none of its proper subsets is a derivation. In Example~\ref{ex:gap}, the two ways to infer $c^*$ under $M_2$ are the minimal derivations, i.e., the inference chains of Sec.~\ref{sec:intro}. We denote the set of minimal derivations by $\Deriv(\mathcal{H},M)$ and the probability that every hyperedge of a set $S$ is informative by $w_S=\prod_{e\in S}w_e$.
The mask $M$ is \emph{blocking} on $\mathcal{H}$ if $\Deriv(\mathcal{H},M)=\emptyset$, and blocking \emph{on a database $D$} if it is blocking on $\mathcal{H}^{c^*}.$

\begin{figure}[h!]
\centering
\begin{tikzpicture}[
  tcell/.style={inner sep=1.3pt, font=\small, text height=1.6ex, text depth=0.3ex},
  zcell/.style={tcell, draw=black!50, densely dotted, line width=0.5pt, rounded corners=1pt},
  ttarget/.style={tcell, fill=orange!30, draw=orange!80!black, line width=0.6pt, rounded corners=1pt},
  thead/.style={font=\small\bfseries, text height=1.6ex, text depth=0.3ex},
  hyper/.style={rounded corners=3pt, line width=0.6pt, fill opacity=0.3, draw opacity=1},
  elabel/.style={font=\small, inner sep=0.5pt},
  note/.style={font=\small, inner sep=0pt, anchor=west, text=black!75},
]
\def\xZip{0.45} \def\xAge{1.80}
\def\xMed{3.15} \def\xDis{4.40} \def\xDos{5.40}
\def\yHead{0.80} \def\yA{0.00} \def\yB{-0.72}
\node[thead] at (\xZip,\yHead) {\schele{ZIP}};
\node[thead] at (\xAge,\yHead) {\schele{AgeGroup}};
\node[thead] at (\xMed,\yHead) {\schele{Medication}};
\node[thead] at (\xDis,\yHead) {\schele{Disease}};
\node[thead] at (\xDos,\yHead) {\schele{Dosage}};
\node[tcell] at (-0.45,\yA) {$t_1$};
\node[tcell] at (-0.45,\yB) {$t_2$};
\node[zcell]   (Z1) at (\xZip,\yA) {\data{92617}};
\node[ttarget] (G1) at (\xAge,\yA) {$c^*$};
\node[zcell]   (M1) at (\xMed,\yA) {\data{DrugA}};
\node[zcell]   (S1) at (\xDis,\yA) {\data{Asthma}};
\node[zcell]   (O1) at (\xDos,\yA) {\data{10 mg}};
\node[tcell]   (Z2) at (\xZip,\yB) {\data{92617}};
\node[tcell]   (G2) at (\xAge,\yB) {\data{65+}};
\node[tcell]   (M2) at (\xMed,\yB) {\data{DrugB}};
\node[tcell]   (S2) at (\xDis,\yB) {\data{Asthma}};
\node[tcell]   (O2) at (\xDos,\yB) {\data{20 mg}};
\begin{scope}[on background layer]
  \node[hyper, fill=blue!30, draw=blue!70!black, inner sep=2.2pt, fit=(G1)(M1)] (E1) {};
  \node[hyper, fill=green!30, draw=green!55!black, inner sep=1.2pt, fit=(Z1)(G1)(Z2)(G2)] (E2) {};
\end{scope}
\coordinate (H3) at ({(\xDis+\xDos)/2},0.47);
\draw[violet!70!black, dashed, line width=0.6pt] (H3) to[bend right=14] (G1.north);
\draw[violet!70!black, dashed, line width=0.6pt] (H3) -- (S1.north east);
\draw[violet!70!black, dashed, line width=0.6pt] (H3) -- (O1.north west);
\fill[violet!70!black] (H3) circle (1.1pt);
\node[elabel, text=green!45!black, anchor=north west] at ($(E2.south west)+(0,-0.05)$) {$e_2$: $\sigma_2$, $w{=}0.10$};
\node[elabel, text=blue!70!black, anchor=north east]  at ($(E1.south east)+(0.32,-0.05)$) {$e_1$: $\sigma_1$, $w{=}1$};
\node[elabel, text=violet!70!black, anchor=west]      at ($(O1.east)+(0.12,0.05)$) {$e_3$: $\sigma_3$, $w{=}0.9$};
\node[note] at (-0.65,-1.42) {Dotted cells: inference zone $\mathcal{Z}$. Dashed edge: in $\mathcal{H}^{c^*}_{\max}$, not in $\mathcal{H}^{c^*}$.};
\node[note] at (-0.65,-1.74) {Not drawn: $\sigma_2$ also pairs $t_1$ with $t_3$, $t_4$, $t_5$ (dashed).};
\end{tikzpicture}
\caption{Running example: the maximum hypergraph.}
\label{fig:running-example-hypergraph}
\vspace{-0.4cm}
\end{figure}

\begin{example}\label{ex:hypergraphs}
Fig.~\ref{fig:running-example-hypergraph} shows the hyperedges of $\mathcal{H}^{c^*}_{\max}$ with the head $c^*$: $e_1$, $e_3$, and one hyperedge of $\sigma_2$ for each other tuple, such as $e_2$ for $t_2$. Of these hyperedges, $\mathcal{H}^{c^*}$ has $e_1$ and $e_2$ (Example~\ref{ex:instantiation}). On a possible database $D'$ on which $t_1$ keeps its ZIP code but is under 65, $\sigma_1$ rules out \data{DrugA}, and $\sigma_3$ instantiates for $t_1$, so $\mathcal{H}^{c^*}[D']$ has $e_2$ and $e_3$. Every minimal derivation is a single hyperedge with the head $c^*$: $\Deriv(\mathcal{H}^{c^*},\emptyset)=\{\{e_1\},\{e_2\}\}$, and the mask $\{t_1[\schele{Medication}]\}$ masks the tail cell of $e_1$ and leaves $\{\{e_2\}\}$.
\end{example}

\noindent Inference makes $c^*$ known when all hyperedges of some minimal derivation are informative; $r_\Sigma(D,M)$ is the probability of this event.

\begin{theorem}[Hardness]
\label{thm:hardness}
Computing the dependency leakage $r_\Sigma(D,M)$ is \#P-hard, even if every weight is $\frac12$.
\end{theorem}

\noindent The proof reduces the two-terminal reliability of a directed network~\cite{valiant1979complexity,provan1983complexity} to the problem.

\subsection{Noisy-OR Bound}
\label{subsec:reinference}

As in Example~\ref{ex:gap}(2), we treat the minimal derivations as if they were independent. A minimal derivation $S$ then fails with probability $1-w_S$, and all of them fail with probability $\prod_S(1-w_S)$. The complement of this product is the noisy-OR~\cite{Pearl1988}.

\begin{definition}[Noisy-OR Bound]
\label{def:leakage}
Let $\mathcal{H}\subseteq\mathcal{H}^{c^*}_{\max}$ be a hypergraph and $M\subseteq\mathcal{Z}$ a mask. The \emph{noisy-OR bound} $\mathcal{L}(\mathcal{H},M)$ of $M$ on $\mathcal{H}$ is the noisy-OR over the minimal derivations of $c^*$,
\begin{equation}
\label{eqn:leakage}
\mathcal{L}(\mathcal{H},M)=1-\prod_{S\in\Deriv(\mathcal{H},M)}(1-w_S).
\end{equation}
The noisy-OR bound of $M$ \emph{on the database $D$} is $\mathcal{L}(\mathcal{H}^{c^*},M)$. The \emph{maximum noisy-OR bound} of $M$ is its noisy-OR bound on the maximum hypergraph, i.e., $\mathcal{L}_{\max}(M)=\mathcal{L}(\mathcal{H}^{c^*}_{\max},M)$.
\end{definition}

\begin{theorem}[Leakage Bound]
\label{thm:leakage-bound}
Let $D$ be a database, $c^*$ a target cell with inference zone $\mathcal{Z}$, $\Sigma$ a set of weighted RDRs, and $M\subseteq\mathcal{Z}$ a mask. The following holds.
\begin{enumerate}[label=(\alph*),leftmargin=*,nosep]
\item $r_\Sigma(D,M)\le\mathcal{L}(\mathcal{H}^{c^*},M)$, i.e., the noisy-OR bound on $D$ bounds the dependency leakage. Equality holds if no two minimal derivations of $c^*$ on $\mathcal{H}^{c^*}$ share a hyperedge.
\item $\mathcal{L}(\mathcal{H}^{c^*},M)=0$ if and only if $M$ is blocking on $D$, and if and only if $r_\Sigma(D,M)=0$.
\end{enumerate}
\end{theorem}

\noindent Intuitively, minimal derivations that share hyperedges succeed together, so at least one of them succeeds less often than if they were independent.

\begin{example}\label{ex:leakage}
On $D$, the mask $\{t_1[\schele{Medication}],t_1[\schele{Dosage}]\}$ leaves only the minimal derivation $\{e_2\}$, so its noisy-OR bound is $0.10$ and equals the dependency leakage. On a possible database on which $t_1$ is under 65, the mask $\{t_1[\schele{Medication}]\}$ leaves $\{e_2\}$ and $\{e_3\}$, and its bound is $1-(1-0.10)(1-0.9)=0.91$.
\end{example}

\smallskip\noindent\textbf{Certified masks.}
Let $L_0\in[0,1)$ be a \emph{leakage tolerance}. A mask $M$ is \emph{certified} on $D$ if its noisy-OR bound on $D$ is at most $L_0$, i.e., $\mathcal{L}(\mathcal{H}^{c^*},M)\le L_0$. Sec.~\ref{subsec:composition} sets $L_0$ from the bound factor $\alpha$. Our mechanisms~(Sec.~\ref{sec:mechanisms}) rest on two further properties: the noisy-OR bound is monotone in the hypergraph but, unlike the dependency leakage, not in the mask.

\begin{lemma}
[Monotonicity]
\label{lem:monotone}
Let $c^*$ be a target cell in a database $D$ with a set $\Sigma$ of dependencies, let $\mathcal{H}\subseteq\mathcal{H}'\subseteq\mathcal{H}^{c^*}_{\max}$ be hypergraphs, $D'\in\poss{D}$ a possible database, and $M\subseteq M'\subseteq\mathcal{Z}$ masks. The following holds.
\begin{enumerate}[label=(\alph*),leftmargin=*,nosep]
\item $\mathcal{L}(\mathcal{H},M)\le\mathcal{L}(\mathcal{H}',M)$, i.e., the noisy-OR bound does not decrease when hyperedges are added. In particular, $\mathcal{L}(\mathcal{H}^{c^*}[D'],M)\le\mathcal{L}_{\max}(M)$.
\item $r_\Sigma(D,M')\le r_\Sigma(D,M)$, i.e., deleting more cells does not raise the dependency leakage.
\end{enumerate}
\end{lemma}

\noindent By~(a), a mask that is blocking on $\mathcal{H}^{c^*}_{\max}$ is blocking on every possible database. \minalg{} outputs a smallest such mask, $\Mdet$. Part~(b) holds for the dependency leakage but not for its noisy-OR bound (Example~\ref{ex:nonmonotone}(3)): for a leakage tolerance $L_0=0.6$, the mask $M_1$ is certified, and its superset $M_2$ is not. Adding cells to a certified mask thus need not keep it certified.
\section{Mask-Pattern Leakage}
\label{sec:mask-pattern}

A certified mask bounds what the remaining data reveal. Which masks are certified, however, depends on the deleted value, so the choice of a mask can reveal this value as well. 

\begin{example}\label{ex:adaptive}
The mask $\{t_1[\schele{Medication}]\}$ has the noisy-OR bound $0.10$ on $D$, where only $e_2$ remains, but $1-(1-0.10)(1-0.9)=0.91$ on a possible database on which $t_1$ is under 65, where $e_3$ applies as well. For every leakage tolerance $L_0\in[0.10,0.91)$, it is thus certified on $D$ but not on that database. A mechanism that releases the smallest certified mask therefore deletes only Alice's \schele{Medication} if she is in \data{65+}, and, say, only her \schele{Dosage} if she is under 65. An adversary that sees her \schele{Dosage} learns that she is in \data{65+}, although no dependency reveals this.
\end{example}

\noindent Sec.~\ref{subsec:neighbors} bounds this mask-pattern leakage by \emph{masking privacy}, and Sec.~\ref{subsec:composition} composes the two leakage bounds.

\subsection{Neighboring Databases and Masking Privacy}
\label{subsec:neighbors}

\noindent\textbf{What the choice of a mask reveals.}
The adversary observes that the mechanism $\mathbb{M}$ chose the mask $M$ (Sec.~\ref{sec:adversary}). By Bayes' rule, this observation multiplies the odds of the belief from the remaining data by the \emph{likelihood ratio}
\begin{equation}
\label{eqn:posterior-odds}
\Lambda_M=\frac{\Pr_\pi[\,\mathbb{M}(\mathbf{D},c^*)=M\mid\mathbf{D}[c^*]=v\,]}{\Pr_\pi[\,\mathbb{M}(\mathbf{D},c^*)=M\mid\mathbf{D}[c^*]\neq v\,]},
\end{equation}
where both probabilities are also conditioned on the release $D\setminus(M\cup\{c^*\})$. Intuitively, $\Lambda_M$ compares how likely the mechanism is to choose $M$ when the deleted value is $v$ and when it is not. We call $\ln\Lambda_M$ the \emph{mask-pattern leakage}. Unlike the dependency leakage, which is a probability, it is a log-likelihood ratio, like $\varepsilon$ in DP. In Example~\ref{ex:adaptive}, the mechanism never chooses $\{t_1[\schele{Medication}]\}$ on a database on which $t_1$ is under 65. This choice therefore rules out both younger age groups: the denominator of $\Lambda_M$ is $0$, and the mask-pattern leakage is unbounded. If a mechanism chooses its mask without reading the values of $c^*$ and of the cells in its zone, then $\Lambda_M=1$, and the mask reveals nothing.

\smallskip\noindent\textbf{Neighbors.}
To bound the likelihood ratio, we compare the output distributions of the mechanism on databases that differ in the value of $c^*$. We call such databases \emph{neighbors}, as in differential privacy (DP)~\cite{Dwork2014}, where neighbors differ in the secret. Unlike in standard DP, changing $c^*$ alone may violate the integrity constraints $\Gamma$, and the adversary does not consider such a database possible. Hence, neighbors range over the possible databases $\poss{D}$, as in privacy definitions for data with constraints~\cite{pufferfish,blowfish14}.

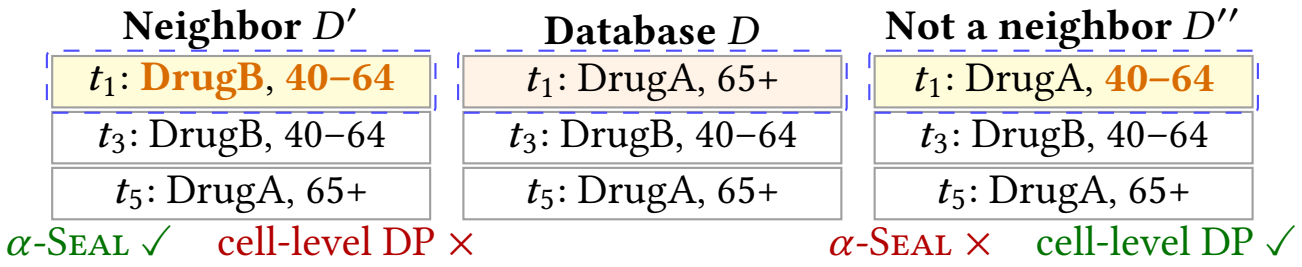
\begin{figure}[h!]
\centering
\begin{tikzpicture}[font=\small,
  tuple/.style={rectangle, draw=gray!75, minimum width=2.5cm, minimum height=0.34cm, inner sep=1pt},
  zone/.style={draw=blue!70, dashed, rounded corners=1pt, inner sep=0.8pt},
  head/.style={font=\small\bfseries},
  note/.style={font=\tiny, text=black!75}]
\newcommand{\chg}[1]{\textcolor{orange!85!black}{\textbf{#1}}}
\def\dx{2.72}
\node[head] at (-\dx,1.55) {Neighbor $D'$};
\node[head] at (0,1.55) {Database $D$};
\node[head] at (\dx,1.55) {Not a neighbor $D''$};
\node[tuple, fill=yellow!18] (a1) at (-\dx,1.2) {$t_1$: \chg{DrugB}, \chg{40--64}};
\node[tuple, fill=orange!10] (b1) at (0,1.2) {$t_1$: DrugA, 65+};
\node[tuple, fill=yellow!18] (c1) at (\dx,1.2) {$t_1$: DrugA, \chg{40--64}};
\foreach \x in {-\dx,0,\dx} {
  \node[tuple] at (\x,0.83) {$t_3$: DrugB, 40--64};
  \node[tuple] at (\x,0.46) {$t_5$: DrugA, 65+};
}
\foreach \n in {a1,b1,c1} \node[zone, fit=(\n)] {};
\node at (-\dx,0.15) {\textcolor{green!45!black}{\diffinfdel\ \checkmark}\quad \textcolor{red!70!black}{cell-level DP $\times$}};
\node at (\dx,0.15) {\textcolor{red!70!black}{\diffinfdel\ $\times$}\quad \textcolor{green!45!black}{cell-level DP \checkmark}};
\end{tikzpicture}
\caption{Neighbors under \diffinfdel\ and cell-level DP.}
\label{fig:neighbor-comparison}
\vspace{-0.25cm}
\end{figure}

\begin{example}
\label{ex:neighbors}
In Fig.~\ref{fig:neighbor-comparison}, the database $D^"$ changes only the age group of $t_1$ to \data{40--64}. It violates the constraint $\sigma_1\in\Gamma$, since $t_1$ keeps \data{DrugA}, which is prescribed only to patients in \data{65+}. The adversary therefore rules $D"$ out. The database $D'$ also changes the \schele{Medication} of $t_1$ to \data{DrugB}, as in $t_3$, and satisfies $\sigma_1$. Hence, $D'$ is a neighbor of $D$ and $D"$ is not. Under cell-level DP, whose neighbors differ in a single cell, it would be the reverse.
\end{example}

\begin{definition}[Neighboring Database]
\label{def:neighbor}
Let $D\in\mathcal{F}_\Gamma$ be a database and $c^*$ a target cell. A database $D'$ is a \emph{neighbor} of $D$, written $D\sim_{c^*}D'$, if $D'\in\poss{D}$ and $D'[c^*]\neq D[c^*]$, i.e., if the adversary considers $D'$ possible and $D'$ differs from $D$ in the value of $c^*$.
\end{definition}

\noindent The relation is symmetric, since $\poss{D'}=\poss{D}$ (Sec.~\ref{subsec:hypergraph}).

\begin{definition}[$\varepsilon_m$-Masking Privacy]
\label{def:masking-privacy}
Let $c^*$ be a target cell with inference zone $\mathcal{Z}$, and let $\varepsilon_m\ge0$. A deletion mechanism $\mathbb{M}$ satisfies \emph{$\varepsilon_m$-masking privacy} if, for every database $D\in\mathcal{F}_\Gamma$, every neighbor $D'$ of $D$, and every mask $M\subseteq\mathcal{Z}$,
\begin{equation}
\label{eqn:masking-privacy}
\Pr[\mathbb{M}(D,c^*)=M]\;\le\;e^{\varepsilon_m}\Pr[\mathbb{M}(D',c^*)=M].
\end{equation}
\end{definition}

\noindent Intuitively, the mechanism chooses each mask with similar probabilities on $D$ and on its neighbors, so its choice tells the adversary little about the value of $c^*$. For $\varepsilon_m=0$, the choice is independent of this value. Masking privacy adapts Blowfish privacy~\cite{blowfish14} to a deletion request, with the value of $c^*$ as the secret and $\Gamma$ as the public constraints. The mechanism of E.x.~\ref{ex:adaptive} violates masking privacy for all finite $\varepsilon_m$, since it outputs $\{t_1[\schele{Medication}]\}$ with probability $1$ on $D$ and with probability $0$ on a neighbor on which $t_1$ is under 65.

\subsection{Composing the Leakage Channels}
\label{subsec:composition}

\noindent Masking privacy bounds the mask-pattern leakage for every prior: if $\mathbb{M}$ satisfies $\varepsilon_m$-masking privacy, observing the choice of a mask raises the odds of the belief in $v$ by at most the factor $e^{\varepsilon_m}$, i.e., the mask-pattern leakage is at most $\varepsilon_m$. Here, the odds of a belief $x$ are $\frac{x}{1-x}$. This is the Bayesian reading of DP~\cite{KasiviswanathanSmith2014,pufferfish}, and it holds whether or not the prior satisfies Weighted Completeness.

\smallskip\noindent\textbf{Splitting the bound factor.}
We choose a masking-privacy parameter $\varepsilon_m\in[0,\ln\alpha]$ for the mask pattern and leave the \emph{dependency factor} $\alpha_L=\alpha/e^{\varepsilon_m}$ for the remaining data (Fig.~\ref{fig:budget}). By Weighted Completeness and Thm.~\ref{thm:leakage-bound}(a), a certified mask keeps the belief from the remaining data at most $P+(1-P)L_0$. We therefore set
\begin{equation}
\label{eqn:L0-derivation}
L_0=\frac{(\alpha_L-1)\,P}{1-P},\qquad\text{i.e.,}\qquad P+(1-P)L_0=\alpha_L P .
\end{equation}
The dependency leakage thus contributes the factor $\alpha_L$ and the mask-pattern leakage the factor $e^{\varepsilon_m}$. A factor of $e^{\varepsilon_m}$ on the odds raises a belief by at most the same factor, so the belief in $v$ stays at most $e^{\varepsilon_m}\alpha_L P=\alpha P$, which completes the decomposition of Fig.~\ref{fig:budget}.

\begin{theorem}[Composition]
\label{cor:certified}
Let $P$ be a baseline prior, $\alpha\in[1,1/P)$ a bound factor, $\varepsilon_m\in[0,\ln\alpha]$ a masking-privacy parameter, and $L_0$ the leakage tolerance of Eqn.~\eqref{eqn:L0-derivation} for $\alpha_L=\alpha/e^{\varepsilon_m}$. Let $\mathbb{M}$ be a deletion mechanism that satisfies $\varepsilon_m$-masking privacy, and let $D\in\mathcal{F}_\Gamma$ be a database with target cell $c^*$. Then every mask $M$ that $\mathbb{M}$ outputs on $D$ with positive probability and that is certified on $D$, i.e., $\mathcal{L}(\mathcal{H}^{c^*},M)\le L_0$, is $\alpha$-safe. Consequently, $\mathbb{M}$ satisfies \diffinfdel\ on $D$ with failure probability at most the probability that it outputs a mask that is not certified on $D$.
\end{theorem}

\begin{example}
\label{ex:budget}
Let $P=0.40$, $\alpha=1.25$, and $\varepsilon_m=0.05$. Then $\alpha_L=1.25\,e^{-0.05}=1.19$ and $L_0=\frac{0.19\cdot 0.40}{0.60}=0.13$. The mask $\{t_1[\schele{Medication}],t_1[\schele{Dosage}]\}$ has the noisy-OR bound $0.10\le L_0$ on $D$, so the belief from the remaining data is at most $0.40+0.60\cdot 0.10=0.46$. If a mechanism with $0.05$-masking privacy outputs this mask, its choice multiplies the odds $\frac{0.46}{0.54}=0.85$ by at most $e^{0.05}=1.05$, so the belief in \data{65+} is at most $\frac{0.89}{1.89}=0.47<\alpha P=0.50$.
\end{example}
\section{\diffinfdel\ Mechanisms}\label{sec:mechanisms}
A deletion mechanism must choose, with $\varepsilon_m$-masking privacy, a small certified mask, i.e., one whose noisy-OR bound is at most the leakage tolerance $L_0$. Our two mechanisms share three steps~(Sec.~\ref{subsec:three-steps}) and differ in how many masks they consider~(Sec.~\ref{subsec:exact}).

\smallskip\noindent\textbf{Overview.} Releasing the smallest mask that is certified on $D$ reveals the deleted value, because which masks are certified depends on it (Ex.~\ref{ex:adaptive}). We distinguish two classes among the considered masks:

\begin{itemize}[leftmargin=*]
\item \emph{Universally certified masks} $\certmasks$ are certified on every possible database, so releasing one reveals nothing.
\item \emph{Class candidates} $\candmasks$ are certified on some possible databases only. They save deletions if they are certified on $D$, so we release them, but rarely, within the failure probability $\delta$.
\end{itemize}

\noindent Our mechanisms release a universally certified mask most of the time and a class candidate only rarely, such that the choice satisfies $\varepsilon_m$-masking privacy and fails with probability at most $\delta$.

\begin{figure}[h!]
\centering
\begin{tikzpicture}[
  lab/.style={font=\footnotesize, inner sep=0pt, text=black, anchor=base},
  yes/.style={circle, fill=black, draw=black, line width=0.5pt, inner sep=0pt, minimum size=3.4pt},
  no/.style={circle, fill=white, draw=black, line width=0.5pt, inner sep=0pt, minimum size=3.4pt},
]
\node[lab, anchor=base west] at (0.02,1.36) {\textbf{All masks} $\allmasks$};
\node[yes] at (3.92,1.43) {};
\node[lab, anchor=base west] at (4.05,1.36) {certified on $D$};
\node[no] at (5.98,1.43) {};
\node[lab, anchor=base west] at (6.11,1.36) {not certified on $D$};
\draw[rounded corners=3pt, line width=0.6pt, draw=black] (0,0) rectangle (8.3,1.24);
\draw[rounded corners=5pt, line width=0.7pt, draw=green!45!black, fill=green!15] (0.08,0.08) rectangle (3.3,1.16);
\draw[rounded corners=5pt, line width=0.7pt, draw=blue!60!black, fill=blue!12] (3.42,0.08) rectangle (6.32,1.16);
\node[lab, text=green!30!black] at (1.69,0.90) {$\certmasks$};
\node[lab, text=blue!55!black] at (4.87,0.90) { $\candmasks$};
\node[lab] at (7.31,0.90) {all other masks};
\node[lab, font=\footnotesize\itshape, text=green!30!black] at (1.69,0.21) {always included};
\node[lab, font=\footnotesize\itshape, text=blue!55!black] at (4.87,0.21) {included, rarely released};
\node[lab, font=\footnotesize\itshape] at (7.31,0.21) {not included};
\foreach \x/\y in {0.42/0.66, 0.70/0.52, 1.02/0.68, 1.32/0.54, 1.66/0.67, 1.92/0.52}
  \node[yes] at (\x,\y) {};
\begin{scope}[shift={(2.38,0.60)}]
  \fill[black] (90:0.115) -- (126:0.046) -- (162:0.115) -- (198:0.046) -- (234:0.115)
    -- (270:0.046) -- (306:0.115) -- (342:0.046) -- (18:0.115) -- (54:0.046) -- cycle;
\end{scope}
\node[lab, anchor=base west] at (2.54,0.52) {$\Mdet$};
\foreach \x/\y in {3.80/0.54, 4.46/0.67, 5.10/0.52, 5.62/0.66}
  \node[yes] at (\x,\y) {};
\foreach \x/\y in {4.10/0.68, 4.72/0.52, 5.30/0.68, 5.93/0.54}
  \node[no] at (\x,\y) {};
\foreach \x/\y in {6.62/0.66, 6.88/0.52, 7.16/0.68, 7.44/0.54, 7.74/0.67, 8.02/0.52}
  \node[no] at (\x,\y) {};
\end{tikzpicture}
\caption{The classes of masks (dots). A mechanism releases one mask of $\certmasks\cup\candmasks$.}
\label{fig:mask-sets}
\vspace{-.4cm}
\end{figure}
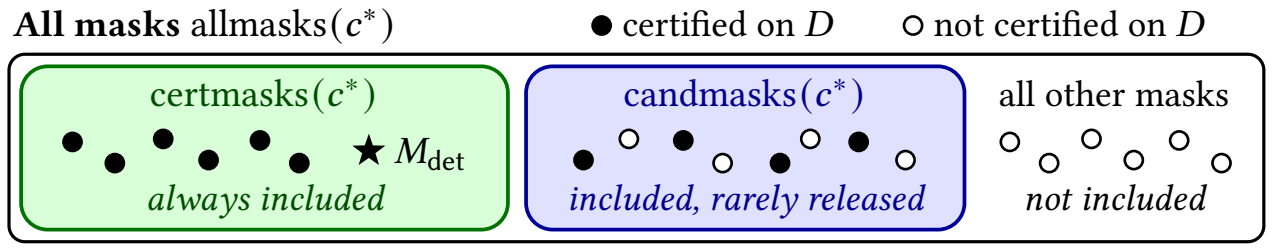

\subsection{The Three Steps}
\label{subsec:three-steps}

\noindent Algorithm~\ref{alg:exponential} has three steps. It collects both classes of masks (Steps~1 and~2) and picks one mask at random (Step~3). Steps~1 and~2 are \emph{value-oblivious}: they do not read the values of $c^*$ and of the cells in $\mathcal{Z}$. Hence, $\certmasks$ and $\candmasks$ reveal nothing about these values, and both steps can run offline.

\begin{example}
\label{ex:mechanism}\label{ex:step3}
Consider \expalg{} on Alice's request with $L_0=0.13$, $\delta=5\%$, and $\varepsilon_m=0.05$. Step~1 finds that masking \schele{Medication} and \schele{Dosage} is certified whatever her age group is, so this mask is universally certified. 
Step~2 tries the values of other patients in Alice's cells. With the values of $t_5$, a patient in \data{65+} who takes \data{DrugA}, masking \schele{Medication} alone is certified, so this mask becomes a class candidate, say the only one. 
Step~3 gives the universally certified masks the total score $Z_U$ and the candidate the score $0.055\,Z_U$. The scores sum to $1.055\,Z_U$, so the candidate is released with probability $\frac{0.055}{1.055}=5.2\%$ and a universally certified mask with $\frac{1}{1.055}=94.8\%$. If Alice were younger, the candidate mask would not be certified. Its score would be reduced to $0.053\,Z_U$, and the probabilities would be $\frac{0.053}{1.053}=5\%$ and $95\%$. The mask thus reveals little, and Alice sometimes keeps her \schele{Dosage}.
\end{example}

\begin{algorithm}[h!]\small
\caption{Outline of \expalg{} and \gumalg{}, which differ only in the masks $\allmasks$ and the certification bound $\Lb$}\label{alg:exponential}
\begin{algorithmic}[1]
\Require $D$, $c^*$, $L_0$, $\varepsilon_m$, $\delta$, $K$, $\lambda$, masks $\allmasks \ni \Mdet$, $\Lb$
\Statex \textbf{Step 1: universally certified masks} \textit{(value-oblivious)}
\State $\certmasks \gets \{M \in \allmasks : \Lb(M) \le L_0\}$\label{ln:exp-S2}
\Statex \textbf{Step 2: class candidates} \textit{(value-oblivious)}
\State $D_1,\dots,D_K \gets \mbox{\textsc{SampleDatabases}}(D, c^*, K)$\label{ln:exp-sd}
\State $(\candmasks,\mult) \gets \textsc{ClassCandidates}(\allmasks, \certmasks,$ $L_0, D_1,\dots,D_K)$\label{ln:exp-cc}
\Statex \textbf{Step 3: scores and sampling} \textit{(value-aware from line~\ref{ln:exp-D} on)}
\State $\delta' \gets \delta/(1-\delta)$; \ $\varepsilon_1 \gets$ the penalty of Eqn.~\eqref{eqn:penalty}\label{ln:exp-const}
\State $\mathrm{score}(M) \gets e^{-\lambda|M|}$ for $M\in\certmasks$; \ $Z_U \gets \sum_{M\in\certmasks}\mathrm{score}(M)$\label{ln:exp-w}
\State $\mathrm{score}(M) \gets \delta' e^{\varepsilon_1} Z_U\cdot\mult(M)\big/\sum_{M'\in\candmasks}\mult(M')$ for $M\in\candmasks$\label{ln:exp-wc}
\State instantiate $\mathcal{H}^{c^*}$\label{ln:exp-D} \Comment{first read of $c^*$ and its zone}
\State $u_D(M) \gets -1$ if $M\in\candmasks$ and $\mathcal{L}(\mathcal{H}^{c^*},M) > L_0$, \ else $0$\label{ln:exp-pen}
\State \Return $M \in \certmasks \cup \candmasks$ with probability $\propto \mathrm{score}(M)\, e^{\varepsilon_1 u_D(M)}$\label{ln:exp-sample}
\end{algorithmic}
\end{algorithm}

\noindent\textbf{Step 1} (line~\ref{ln:exp-S2}) finds universally certified masks. Instead of testing every possible database, it computes a \emph{certification bound} $\Lb(M)$, i.e., an upper bound on the noisy-OR bound of $M$ that holds on every possible database, and keeps the masks with $\Lb(M)\le L_0$.

\smallskip\noindent\textbf{Step 2} (lines~\ref{ln:exp-sd}--\ref{ln:exp-cc}) finds candidates that are likely to be certified on $D$, without reading the values to be protected. It draws $K$ \emph{sampled databases}, i.e., copies of $D$ in which $c^*$ and the cells in $\mathcal{Z}$ take values that occur in other tuples. For each one, it picks a smallest mask that is certified on it, i.e., the mask that a mechanism adapting to these values would release. The picked masks that are not universally certified are the class candidates, and the \emph{multiplicity} $\mult(M)$ counts the samples that pick $M$. 

\smallskip\noindent\textbf{Step 3} (lines~\ref{ln:exp-const}--\ref{ln:exp-sample}) chooses the mask at random. Every mask gets a \emph{score}, and line~\ref{ln:exp-sample} releases a mask with a probability proportional to its score, as in the exponential mechanism~\cite{McSherry2007}.

\emph{Scores} (lines~\ref{ln:exp-w} and~\ref{ln:exp-wc}). The scores are set before any deleted value is read. A universally certified mask $M$ gets the score $e^{-\lambda|M|}$, so every additional cell makes it $e^{\lambda}$ times less likely. $Z_U$ is the sum of these scores. The class candidates together get the score $\delta'e^{\varepsilon_1}Z_U$ and share it in proportion to their multiplicities.

\emph{Penalty} (lines~\ref{ln:exp-D}--\ref{ln:exp-sample}). The mechanism reads the values of $c^*$ and its zone and checks which candidates are certified on $D$. A candidate that is not certified has the \emph{utility} $u_D(M)=-1$, so line~\ref{ln:exp-sample} multiplies its score by $e^{-\varepsilon_1}$. It is penalized but not removed: otherwise, a released candidate would prove that it is certified on $D$.

\emph{Constants} (line~\ref{ln:exp-const}). We choose $\delta'$ and $\varepsilon_1$ as large as the guarantees allow. $\delta'=\delta/(1-\delta)$ limits the failures: if no candidate is certified on $D$, all are penalized, their total score is $\delta'Z_U$, and one of them is released with probability $\delta'/(1+\delta')=\delta$. The \emph{penalty} $\varepsilon_1$ limits what the mask reveals. Between two neighbors, it changes the probability of a mask by the factor $e^{\varepsilon_1}$ directly and by at most $\frac{1+\delta'e^{\varepsilon_1}}{1+\delta'}$ through the normalization. Masking privacy requires the product of these factors to be at most $e^{\varepsilon_m}$. Solving for the largest such $e^{\varepsilon_1}$ gives
\begin{equation}
\label{eqn:penalty}
e^{\varepsilon_1}=\frac{\sqrt{1+4\delta'(1+\delta')\,e^{\varepsilon_m}}-1}{2\delta'}.
\end{equation}
Thus, $\varepsilon_1$ lies between $\varepsilon_m/2$ and $\varepsilon_m$; for $\delta=0$, $\varepsilon_1=\varepsilon_m$. In Example~\ref{ex:mechanism}, $\delta'=0.053$ and $e^{\varepsilon_1}=1.049$, which gives the candidate's score $\delta'e^{\varepsilon_1}Z_U=0.055\,Z_U$ and, penalized, $\delta'Z_U=0.053\,Z_U$. Its two probabilities differ by the factor $1.046\le e^{\varepsilon_m}=1.051$.

\subsection{\expalg{} and \gumalg{}}\label{subsec:exact}\label{subsec:delmarg}

Both mechanisms run Algorithm~\ref{alg:exponential}. They differ in the set of masks $\allmasks$ and in the certification bound $\Lb$ of Step~1.

\smallskip\noindent\textbf{Masks.}
Let $|\mathcal{Z}| = z.$ \expalg{} considers all $2^z$ subsets of the zone, since masking a further cell can increase the noisy-OR bound (Sec.~\ref{subsec:reinference}) and thus make a certified mask uncertified. \gumalg{} considers only $z+2$ masks: $\Mdet$ and the first $i$ cells, for $i=0,\dots,z$, of the \emph{one-pass order}, which sorts the cells in increasing order of
\begin{equation}
\label{def:peeling}
\priority(c)=\mathcal{L}_{\max}(\{c\})-\mathcal{L}_{\max}(\mathcal{Z}\setminus\{c\}),
\end{equation}
with ties broken by schema order. A cell ranks early if masking only this cell leaves a small bound (first term) and if leaving only it visible gives a large one (second term). \gumalg{} can thus miss the smallest universally certified mask, e.g., if two cells that block the same derivations both rank early.

\smallskip\noindent\textbf{Certification bounds.}
\gumalg{} uses the maximum noisy-OR bound $\mathcal{L}_{\max}$ (Def.~\ref{def:leakage}), which is a certification bound by Lemma~\ref{lem:monotone}(a). It can be loose, because $\mathcal{H}^{c^*}_{\max}$ can contain hyperedges that \emph{conflict}, i.e., require different values of the same cell. In Fig.~\ref{fig:running-example-hypergraph}, $\sigma_2$ pairs $t_1$ with each of the four other tuples. Their ZIP codes differ, so a possible database contains at most one of these hyperedges, but $\mathcal{L}_{\max}$ counts all four: for the mask of \schele{Medication} and \schele{Dosage}, it is $1-0.9^4=0.34>L_0$. \expalg{} therefore uses the \emph{tight bound} $\Lt(M)$, the largest noisy-OR bound of $M$ over all maximal sub-hypergraphs of $\mathcal{H}^{c^*}_{\max}$ without conflicting hyperedges, which is $0.10$ here. Both bounds are $0$ for $\Mdet$, so $\certmasks$ is never empty.

\smallskip\noindent\textbf{Asymptotic analysis.}
Noisy-OR computations dominate the cost; each takes time exponential in the number of hyperedges in the worst case. \expalg{} performs $O(2^zq)$ of them offline, where $q$ is the number of maximal sub-hypergraphs without conflicts, and $O(h2^z)$ more for $\delta>0$, where $h$ is the number of dependency hypergraphs of possible databases. A request then needs only lookups, and the space is $O(2^z)$, or $O(h2^z)$ for $\delta>0$. \gumalg{} runs \minalg{} once offline and takes $O(z)$ computations per request in $O(z)$ space. For $\delta>0$, it adds $O(Kz)$ time and space offline and $O(K)$ computations per request. Exp.~5 reports running times.


\subsection{Correctness and Adaptation Bound}
\label{subsec:adaptation}

\begin{theorem}[Correctness]
\label{thm:exp-guarantees}\label{thm:delmarg-guarantees}
Let $P$, $\alpha$, $\varepsilon_m$, and $L_0$ be as in Thm.~\ref{cor:certified}, and let $\delta\in[0,1)$. Then \expalg{} and \gumalg{}, run with $L_0$, $\varepsilon_m$, and $\delta$, satisfy $\varepsilon_m$-masking privacy, and on every database $D\in\mathcal{F}_\Gamma$, they release a mask that is not certified on $D$ with probability at most $\delta$.
\end{theorem}

\noindent Both mechanisms satisfy \diffinfdel. Intuitively, the masks and scores are the same on $D$ and on its neighbors, so only the penalty can change the probability of a mask. Masking privacy also limits how far any mechanism can adapt its mask to the deleted value:

\begin{theorem}[Adaptation Bound]
\label{cor:ceiling}
Let $\mathbb{M}$ be a deletion mechanism with $\varepsilon_m$-masking privacy that, on every database $D$, releases a mask that is not certified on $D$ with probability at most $\delta$. Then, for all neighbors $D\sim_{c^*}D'$, mechanism $\mathbb{M}$ releases on $D$ a mask that is not certified on $D'$ with probability at most $e^{\varepsilon_m}\delta$.
\end{theorem}

\noindent Intuitively, these masks are failures on $D'$, where their probability is at most $\delta$, and masking privacy allows at most $e^{\varepsilon_m}$ times this probability on $D$. Such masks are thus rare whatever $\varepsilon_m$ is: at most $\alpha\delta$ even for the largest $\varepsilon_m=\ln\alpha$.

\color{black}
\section{Evaluation}\label{sec:evaluation}
In this section, we describe the setup, state our research questions and findings (Sec.~\ref{subsec:eval:overview}), and present the experiments (Sec.~\ref{subsec:eval-exps}).

\begin{table*}[t]
\centering
\caption{(a)~Datasets, (b)~overheads of a request, and (c)~requests (\%) above $\alpha P$, all at $\alpha=1.25$. Cells (k): number of cells in thousands. E: \expalg{}; G: \gumalg{}; E$_\delta$, G$_\delta$: with $\delta=5\%$; \onealg{}: only $c^*$ deleted.}
\label{tab:eval}
\makeatletter
\def\@currentlabel{\thetable a}\label{tab:datasets}
\def\@currentlabel{\thetable b}\label{tab:mechs}
\def\@currentlabel{\thetable c}\label{tab:attacks}\label{fig:attacks}
\makeatother
\vspace{-6pt}
\definecolor{zebrablue}{RGB}{234,240,248}
\scriptsize
\setlength{\tabcolsep}{2.2pt}\setlength{\aboverulesep}{0pt}\setlength{\belowrulesep}{0pt}\setlength{\extrarowheight}{2.4pt}
\begin{tabular}{@{}llrrrrcrr!{\vrule width 0.9pt}rrrrrrrrr!{\vrule width 0.9pt}rcrrrrrrrr@{}}
\toprule
 & \multicolumn{8}{c!{\vrule width 0.9pt}}{\textbf{(a)~Datasets}} & \multicolumn{9}{c!{\vrule width 0.9pt}}{\textbf{(b)~Overheads of a request}} & \multicolumn{10}{c}{\textbf{(c)~Requests (\%) above $\alpha P$}} \\
\cmidrule(lr){2-9}\cmidrule(lr){10-18}\cmidrule(l){19-28}
 & & & & & & & & & \multicolumn{5}{c}{Online Time (ms)} & Offl. & \multicolumn{3}{c!{\vrule width 0.9pt}}{Memory (KB)} & \multicolumn{2}{c}{Model} & \multicolumn{4}{c}{Imputer} & \multicolumn{4}{c}{HoloClean} \\
\cmidrule(lr){10-14}\cmidrule(lr){15-15}\cmidrule(lr){16-18}\cmidrule(lr){19-20}\cmidrule(lr){21-24}\cmidrule(l){25-28}
\rule{0pt}{8pt} & Content & Cells (k) & Attr. & $|\Sigma|$ & Tgt. & $P$ & Dens. & $|\Mdet|$ & Min & E & G & E$_\delta$ & G$_\delta$ & E (s) & Min & E & G & One & Min/E/G & One & Min & E & G & One & Min & E & G \\
\midrule
HealthIns & Health insurance & 97 & 11 & 41 & 3 & .28--.54 & 2.1 & 4.5 & 8.1 & 6.1 & 8.1 & 6.4 & 10.6 & 0.9 & 426 & 69.6 & 448 & \cellcolor[RGB]{219,219,219}16 & 0 & \cellcolor[RGB]{218,218,218}16 & \cellcolor[RGB]{246,246,246}2.3 & \cellcolor[RGB]{240,240,240}6.5 & \cellcolor[RGB]{240,240,240}6.5 & \cellcolor[RGB]{238,238,238}7 & 0 & 0 & 0 \\
\rowcolor{zebrablue}PoliceShootings & Police shootings & 77 & 12 & 38 & 2 & .16--.52 & 1.3 & 7.0 & 8.4 & 6.4 & 9.5 & 6.8 & 13.1 & 1.0 & 422 & 67.1 & 496 & \cellcolor[RGB]{119,119,119}\textcolor{white}{47} & 0 & \cellcolor[RGB]{179,179,179}30 & \cellcolor[RGB]{242,242,242}4.8 & \cellcolor[RGB]{240,240,240}6.0 & \cellcolor[RGB]{241,241,241}5.7 & \cellcolor[RGB]{192,192,192}26 & 0 & 0 & 0 \\
GSSvocab & Social survey & 231 & 8 & 103 & 6 & .07--.57 & 4.2 & 6.1 & 8.2 & 9.7 & 33.7 & 10.5 & 42.5 & 10.6 & 516 & 151 & 788 & \cellcolor[RGB]{108,108,108}\textcolor{white}{50} & 0 & \cellcolor[RGB]{123,123,123}\textcolor{white}{46} & 0 & \cellcolor[RGB]{248,248,248}0.7 & \cellcolor[RGB]{249,249,249}0.3 & \cellcolor[RGB]{138,138,138}\textcolor{white}{41} & 0 & \cellcolor[RGB]{248,248,248}1 & \cellcolor[RGB]{248,248,248}1 \\
\rowcolor{zebrablue}Comics & Comic characters & 175 & 8 & 59 & 4 & .27--.50 & 3.9 & 6.0 & 6.3 & 6.6 & 14.0 & 7.3 & 20.4 & 1.6 & 450 & 85.8 & 527 & \cellcolor[RGB]{214,214,214}18 & 0 & \cellcolor[RGB]{222,222,222}14 & 0 & \cellcolor[RGB]{243,243,243}4.3 & \cellcolor[RGB]{245,245,245}3.0 & \cellcolor[RGB]{236,236,236}8 & \cellcolor[RGB]{236,236,236}8 & \cellcolor[RGB]{236,236,236}8 & \cellcolor[RGB]{240,240,240}6 \\
GSS7402 & Women (GSS) & 82 & 9 & 21 & 4 & .19--.59 & 1.3 & 3.9 & 4.4 & 3.4 & 4.4 & 3.5 & 5.5 & 0.1 & 394 & 28.8 & 409 & \cellcolor[RGB]{223,223,223}14 & 0 & \cellcolor[RGB]{233,233,233}9.8 & \cellcolor[RGB]{247,247,247}1.1 & \cellcolor[RGB]{243,243,243}4.4 & \cellcolor[RGB]{243,243,243}4.2 & \cellcolor[RGB]{236,236,236}8 & \cellcolor[RGB]{245,245,245}3 & \cellcolor[RGB]{245,245,245}3 & \cellcolor[RGB]{243,243,243}4 \\
\rowcolor{zebrablue}VietNamH & Households & 54 & 9 & 46 & 4 & .18--.59 & 3.6 & 8.0 & 7.0 & 5.8 & 21.5 & 6.2 & 31.2 & 2.2 & 432 & 64.8 & 647 & \cellcolor[RGB]{137,137,137}\textcolor{white}{41} & 0 & \cellcolor[RGB]{185,185,185}28 & 0 & \cellcolor[RGB]{247,247,247}1.7 & \cellcolor[RGB]{247,247,247}1.6 & \cellcolor[RGB]{148,148,148}38 & 0 & \cellcolor[RGB]{243,243,243}4 & \cellcolor[RGB]{243,243,243}4 \\
Ohlsson & Motor insurance & 581 & 9 & 47 & 4 & .06--.30 & 1.7 & 4.3 & 8.2 & 7.1 & 10.2 & 7.3 & 11.5 & 1.2 & 439 & 75.7 & 457 & \cellcolor[RGB]{228,228,228}12 & 0 & \cellcolor[RGB]{234,234,234}9.1 & \cellcolor[RGB]{247,247,247}1.7 & \cellcolor[RGB]{244,244,244}4.0 & \cellcolor[RGB]{247,247,247}1.8 & \cellcolor[RGB]{247,247,247}2 & \cellcolor[RGB]{236,236,236}8 & \cellcolor[RGB]{245,245,245}3 & \cellcolor[RGB]{238,238,238}7 \\
\bottomrule
\end{tabular}
\vspace{-4pt}
\end{table*}

\smallskip\noindent\textbf{Platform.} All experiments were conducted using Python~3.13.9 with MySQL~9.7.4 on an Apple MacBook Pro (M4 Pro processor, 12-core CPU) and 24\,GB of memory.

\smallskip\noindent\textbf{Datasets.} We use six real and one synthetic dataset~\cite{rdatasets}, spanning domains such as health, public census, motor insurance, and fictional comic characters~(Table~\ref{tab:datasets}; Tgt.: target attributes; Dens.: hyperedges per cell; $|\Mdet|$: mean size of \minalg{}'s mask). 
Due to space constraints, here we focus on three representative ones. \cite{fullversion} has the links and the detailed results for all seven datasets.
(1)~\emph{HealthIns} is an extract of the Medical Expenditure Panel Survey~(1996) and has 8{,}802 persons and 11 attributes, such as health status, insurance, and region.
(2)~\emph{PoliceShootings} contains information regarding 6{,}421 cases of fatal police shootings from The Washington Post (2015 to 2021).
(3)~\emph{GSSvocab} contains responses of 28{,}867 persons from the US General Social Survey (1978 to 2016).

\smallskip\noindent\textbf{Dependencies.} All deletion mechanisms (here and the baselines)  take the set $\Sigma$ of dependencies as input. We obtain the dependencies by exhaustively generating them with data profiling tools such as~\cite{metanome}. A rule $X\to A$ predicts $t[A]$ from $t[X]$ and applies to a tuple $t$ if another tuple agrees with $t$ on $X$. A conditional rule $(B=b,\ X\to A)$ also requires $B=b$ of both tuples. We keep a rule if it predicts significantly better than chance.
The weight of a rule is its $g_3$-score~\cite{KivinenMannila1995,Huhtala1999}, i.e., the accuracy of predicting $t[A]$ from the tuples that agree with $t$ on $X$, corrected for chance agreement~\cite{Cohen1960}, since $g_3$ overrates a skewed attribute~\cite{Parciak2024}. We compute it from 95\% confidence bounds, so that it errs upward.
We compute the dependencies and their weights on tuples not selected for deletion.
Dependencies for all datasets are listed in~(App.~\ref{app:catalog},\cite{fullversion}).

\smallskip\noindent\textbf{Baselines.} We compare against \minalg{}~\cite{Chakraborty2024} which guarantees \infdel{} with the lowest number of extra deletions. 
The baseline prior $P$ of a target attribute is the upper 95\% Wilson bound~\cite{Wilson1927} of the relative frequency of its most frequent value measured after \minalg{}(Sec.~\ref{sec:adversary}).
We also use \onealg{} to denote deleting only the target cell, and \allalg{} to denote deleting the entire inference zone. 
The value-aware \emph{value-adapted mask} certified on $D$ is used only for reference. 

\smallskip\noindent\textbf{Mechanisms.} Unless stated otherwise, we evaluate \expalg{} and \gumalg{}  in the most \emph{strict setting}, i.e., $\varepsilon_m=0$ and $\delta=0.$

\begin{figure*}[t]
\centering
\includegraphics[width=\textwidth]{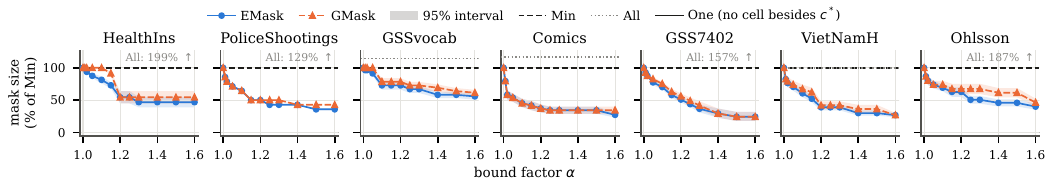}
\caption{Mask size against the bound factor $\alpha$ (strict setting).}
\label{fig:pareto}
\end{figure*}

\smallskip\noindent\textbf{Workload.} Following related work~\cite{Lethe, Chakraborty2024}, we delete 100 target cells per table, chosen uniformly at random, and report the mean. 

\smallskip\noindent\textbf{Metrics.} For a mask, the \emph{mask reduction} $\mathrm{MR}=100\cdot(1-\mathbb{E}[|M|]/\mathbb{E}[|\Mdet|])$ is the share of \minalg{}'s auxiliary deletions that a mechanism avoids (\%), with expectations over the requests and the output distribution. We also measure the time and memory overheads of a request. Differences are reported in \emph{percentage points (pp)}.

\subsection{Research Questions and Findings}\label{subsec:eval-rq}\label{subsec:eval:overview}

\smallskip\noindent\textbf{RQ1: How much deletion does a bound on re-inference save (Exp.~1)?} A small bound factor $\alpha$ yields most of the savings. At $\alpha = 1.25$, \expalg{} avoids \evParExpBLo\% to \evParExpBHi\% of \minalg{}'s auxiliary deletions. This is \evParShareBLo\% to \evParShareBHi\% of its savings at $\alpha = 1.6$ (Fig.~\ref{fig:pareto}).

\smallskip\noindent\textbf{RQ2: Which leakage thresholds matter (Exps.~3, 4, 8)?} Relaxing the dependency leakage dominates: raising the dependency factor $\alpha_L$ from $1.1$ to $1.25$ saves up to \evEpsmAlphaGainMax\,pp. Relaxing masking privacy saves at most \evEpsmGainLnMax\,pp through $\varepsilon_m \le \ln 1.6$ and at most \evDeltaGainMax\,pp through a failure budget of $\delta = 5\%$. A fixed bound factor $\alpha$ is therefore best spent entirely on the dependency leakage. 

\smallskip\noindent\textbf{RQ3: What do \expalg{} and \gumalg{} cost (Exp.~5)?} Both mechanisms answer a request with comparable space and time overheads. \expalg{} needs an offline phase of at most \evOffSixMax\,s per attribute.

\smallskip\noindent\textbf{RQ4: What does masking privacy cost (Exp.~2)?} Compared with the value-adapted mask, which ignores masking privacy, \expalg{} gives up \evPriceSixMin{} to \evPriceSixMax\,pp of mask reduction. This price comes from masking privacy: on \evOptShareB\% of the requests, no mechanism with strict masking privacy can delete fewer cells than \expalg{} does (Thm.~\ref{cor:ceiling}). This price has to be paid for masking privacy. Without it, the deleted cells alone distinguish two neighbors on \evVerThreeDiffMean\% of the pairs that we tested, i.e., the mask reveals the deleted value.

\smallskip\noindent\textbf{RQ5: How far do attackers get post-deletion (Exps.~7 and~10)?} 
The adversary of the model never exceeds the bound, and all \evVerSixTotal{} million checks of the theorems pass, which validates the implementation. Attackers outside the model, which are not covered by the guarantee,  gain little. The most likely value of a learned imputer is the deleted one on 33\% of the requests after \expalg{}, 32\% after \minalg{}, and 43\% after \onealg{}. This strengthens the case for bounded leakage.

\smallskip\noindent\textbf{RQ6: Can a binary framework with a threshold on the weights replace bounded leakage (Exp.~6)?} No threshold both keeps the bound and saves as many deletions as \expalg{}. A threshold controls which dependencies are ignored, not how much they reveal.

\subsection{Experiments}\label{subsec:eval-exps}\label{subsec:eval-pareto}\label{subsec:eval-params}\label{subsec:eval-mechs}\label{subsec:eval-budget}\label{subsec:eval-guarantees}

\noindent\textbf{Experiment 1 (deletion savings; RQ1).}
To measure the savings due to a bounded re-inference, we vary the bound factor $\alpha$ over twelve values between $1$ and $1.6$ and report the mask size of \expalg{} and \gumalg{} as a percentage of the mask size of \minalg{} (Fig.~\ref{fig:pareto}).
\emph{Comparison with \minalg{}:} At $\alpha = 1$, both mechanisms delete exactly what \minalg{} deletes, since the two guarantees coincide. As the bound factor $\alpha$ grows, the masks shrink on every dataset, and most of the savings occur early.
Table~\ref{tab:datasets} lists the mean size $|\Mdet|$ of \minalg{}'s mask, 3.9 to 8.0 cells.
As expected, \minalg{} deletes more, because it blocks every dependency, regardless of its weight.

\noindent\emph{Savings per attribute:} In the strict setting, a mechanism releases only certified masks with perfect masking privacy. 
In Fig.~\ref{fig:pareto}, we plot for various values of $\alpha,$ the size of the mask released by \expalg{} and \gumalg{} as a percentage of the size of $\Mdet$ released by \minalg{}.
At $\alpha=1.25$, \evTgtSavedN{} of the \evTgtN{} target attributes get a smaller mask, and the median saving is \evTgtSaveMedian\%. 
They are \evTgtSaveLowP\% for $P<0.3$ and \evTgtSaveHighP\% otherwise.

\noindent\emph{Across mechanisms:} On average over $\alpha\ge1.1$, the reduction of \gumalg{} is \evGumLossMin\% to \evGumLossMax\% lower than that of \expalg~(Table~\ref{tab:mechs}). This is expected, since \gumalg{} chooses only among the prefixes of one order of the cells, whereas \expalg{} chooses among all possible masks.

\begin{figure}[h!]
\centering
\adjustbox{trim={0 0 {.5\width} 0},clip,width=.8\columnwidth}{\includegraphics{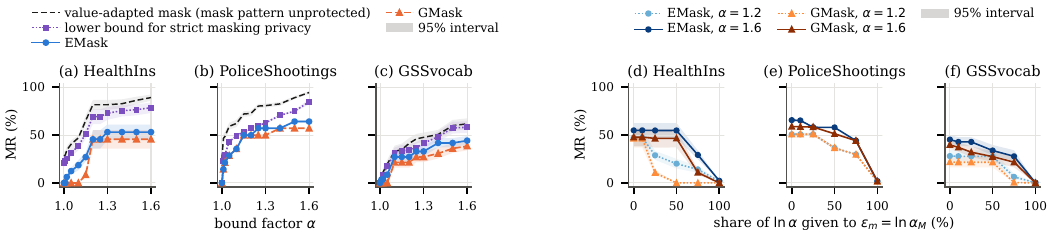}}
\vspace{-12pt}
\caption{Mask reduction in Exps.~2 \&~3.}
\label{fig:price}
\vspace{-.3cm}
\end{figure}

\smallskip\noindent\textbf{Experiment 2 (price of masking privacy; RQ4).}
We compare \expalg{} and \gumalg{} with the value-adapted mask at the same bound factor $\alpha$ (Fig.~\ref{fig:price}a--c). The difference in mask reduction is the price of masking privacy. For \expalg{}, on average over $\alpha \ge 1.1$, this price is \evPriceHi\,pp on HealthIns, \evPricePs\,pp on PoliceShootings, and \evPriceRestLo{} to \evPriceRestHi\,pp on the other five datasets.
This price is expected. By Thm.~\ref{cor:ceiling}, a mechanism with strict masking privacy and $\delta=0$ can only release masks that meet the bound on every possible database. To see how much of the price every such mechanism must pay, we compute for every request the smallest mask that meets the bound on the database and on its \evOptWorlds{} sampled databases. No mechanism with strict masking privacy can release a smaller mask (lower bound in Fig.~\ref{fig:price}a--c). At $\alpha=1.25$, \expalg{} releases a mask of exactly this size on \evOptShareB\% of the \evOptReq{} requests.

\smallskip\noindent\textbf{Experiment 3 (cost of bounding the dependency leakage; RQ2).}
To isolate the cost of bounding the dependency leakage, we consider the value-adapted mask, which meets only this bound (Fig.~\ref{fig:price}a--c, dashed). At $\alpha = 1.25$, the leakage bound $L_0$ lies between \evBndLzeroBLo{} and \evBndLzeroBHi, depending on the baseline prior of the target attribute.
At $L_0 = 0$, the value-adapted mask deletes only \evBndCostZeroLo\% to \evBndCostZeroHi\% of the cells that \minalg{} deletes, because \minalg{} also blocks dependencies that apply only to other values of the target cell and its zone. As the bound factor $\alpha$ grows, the cost falls to \evBndCostALo\% to \evBndCostAHi\% at $\alpha = 1.1$, \evBndCostBLo\% to \evBndCostBHi\% at $\alpha = 1.25$, and \evBndCostCLo\% to \evBndCostCHi\% at $\alpha = 1.6$.
This is because of the weights: a dependency with a weight of at most the leakage bound $L_0$ needs no deletion on its own, and \evRdrBelowA\% of the RDRs have a weight below $0.2$.

An adversary could treat the derivations as independent evidence and add them in log-odds, as naive Bayes does. This pooling overstates evidence that overlaps, as with derivations. This lowers the reduction of \expalg{} by at most \evLoLossMax\,pp on average.

\begin{figure}[t]
\centering
\adjustbox{trim={{.5\width} 0 0 0},clip,width=.8\columnwidth}{\includegraphics{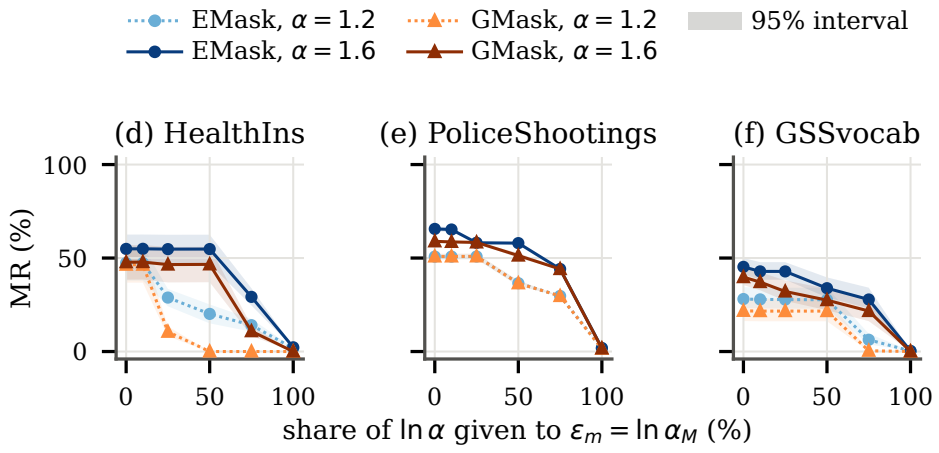}}
\vspace{-12pt}
\caption{Splitting $\alpha$ between $\varepsilon_m$ and $\alpha_L$ in Exp.~4.}
\label{fig:split}
\vspace{-.3cm}
\end{figure}

\smallskip\noindent\textbf{Experiment 4 (splitting the bound factor; RQ2).}
To investigate how a fixed bound factor $\alpha$ should be divided between masking privacy and the dependency leakage, we fix $\alpha = e^{\varepsilon_m}\alpha_L\in\{1.2, 1.4, 1.6\}$. We vary the share of $\ln\alpha$ that goes to the masking-privacy parameter $\varepsilon_m$ from $0$ to $100\%$ (Fig.~\ref{fig:split}d--f). Since $\varepsilon_m>0$ has an effect only together with a failure budget, we set $\delta = 5\%$.
In all \evBudCases{} combinations of dataset, mechanism, and bound factor, giving the whole budget to the dependency leakage yields the smallest mask, or a mask within \evBudMaxGain\,pp of it. Giving a quarter of the budget to masking privacy costs \evBudQuarterMean\,pp of reduction on average, and three quarters cost \evBudWorstMean\,pp.
Thm.~\ref{cor:ceiling} explains this behavior: for $\alpha \le 1.6$, a mask that does not meet the bound on some neighbor is released with probability at most \evCeilMax\%, whereas a larger dependency factor $\alpha_L$ raises the leakage bound $L_0$ for every request.

\smallskip\noindent\textbf{Experiment 5 (time and space overhead; RQ3).}
To measure the cost of a request, we record the time to answer it from scratch and the memory allocated while answering it, for $\alpha = 1.25$ (Table~\ref{tab:mechs}).
A request is answered using indexes on the dependencies, so the costs do not depend on the number of tuples. In the strict setting, \expalg{} answers a request in \evExpTimeSixMin{} to \evExpTimeSixMax\,ms. It is faster than \minalg{} (\evMinTimeSixMin{} to \evMinTimeSixMax\,ms), because it only looks up a table that it computes offline in \evOffSixMin{} to \evOffSixMax\,s per target attribute. \gumalg{} needs no offline phase and answers a request in \evGumTimeSixMin{} to \evGumTimeSixMax\,ms, with \evGumEvalsMin{} to \evGumEvalsMax{} leakage computations. With $\delta>0$, the sampled databases increase these times. All mechanisms allocate less than 1\,MB per request in the strict setting, and at most \evSpaceAllSixMax\,KB with $\delta = 5\%$.

\smallskip\noindent\textbf{Experiment 6 (binary dependencies; RQ6).}
To test whether a threshold on the weights can replace the leakage bound, we keep RDRs with weights at least $\theta$ and treat them as exact. We ignore the other RDRs and let \minalg{} block the kept ones ($\theta = 0$ is \minalg{} itself). We measure the mask reduction and the share of requests whose mask does not meet the bound for $\alpha = 1.25$ under all weighted RDRs (Fig.~\ref{fig:binary}).
No threshold that we tested both keeps the bound and saves as many deletions as \expalg{}. With $\theta = \evBinSafeTheta$, up to \evBinSafeSixAboveHi\% of the requests of a table already exceed the bound, and the masks shrink by only \evBinSafeSixMRLo\% to \evBinSafeSixMRHi\%, less than under \expalg{} on every table. With $\theta = \evBinBigTheta$, the masks shrink by \evBinBigSixMRLo\% to \evBinBigSixMRHi\%, but \evBinBigSixAboveLo\% to \evBinBigSixAboveHi\% of the requests exceed the bound.

\smallskip\noindent\textbf{Experiment 7 (attacks; RQ5).}
To test the bound against attackers, we measure how often an attacker's belief in the deleted value exceeds the bound $\alpha P$ (Table~\ref{tab:attacks}). All attackers know the RDRs and see which cells are deleted.

\noindent\emph{Adversary of the model:} This attacker implements our inference model and satisfies Assumption~\ref{as:coverage}. It checks our implementation against the theorems. On all \evAttReqSix{} requests and for every $\alpha$, it stays within the bound after \minalg{}, \expalg{}, and \gumalg{}, as Thm.~\ref{thm:exp-guarantees} guarantees. After \onealg{}, it exceeds $1.25P$ on \evAttSixDepOneBLo\% to \evAttSixDepOneBHi\% of the requests.

\noindent\emph{Attackers outside the model:} The \emph{learned imputer} predicts the deleted value from the visible cells with random forests and naive Bayes~\cite{Stekhoven2012,Jayaraman2022,Kifer2009}. \emph{HoloClean}~\cite{Rekatsinas2017}, a data-cleaning system, infers the value from co-occurring values, value frequencies, and the RDRs as denial constraints.
No mask computed from $\Sigma$ can remove what these attackers learn outside $\Sigma$, so we compare each release with \minalg{} on the same requests. Out of every 100 requests, the imputer exceeds the bound on \evPairImpMin{} to \evPairImpMax{} more after \expalg{} or \gumalg{} than after \minalg{}, and on \evPairImpOneLo{} to \evPairImpOneHi{} more after \onealg{}.
Its guesses agree: on average over the seven datasets, the most likely value of the imputer is the deleted one on 43\% of the requests after \onealg{}, 33\% after \expalg{} and \gumalg{}, and 32\% after \minalg{}. \infdel{} has the same limit: the imputer exceeds the bound $P$ of \minalg{} on up to 11.9\% of the requests. For HoloClean, the difference between \expalg{} or \gumalg{} and \minalg{} is not statistically significant on \evHcPairNsN{} of the \evHcPairTablesN{} datasets.

\smallskip\noindent\textbf {Experiment 8 (failure probability; RQ2).} We varied $\delta$ over $\{0, 1\%, 5\%, 10\%\}$ for all the values of $\alpha$, at $\varepsilon_m=0$. A larger $\delta$ yields a limited reduction in mask size as expected~(Thm.~\ref{cor:ceiling}). With $\delta=5\%$, \expalg{} avoids \evDextExpBLo\% to \evDextExpBHi\% of the deletions of \minalg{} at $\alpha=1.25$ and \evDextExpCLo\% to \evDextExpCHi\% at $\alpha=1.6$. This is at most \evDeltaGainMax\,pp more than with $\delta=0$.

\smallskip\noindent\textbf{Experiments 9 to 11 (RQ2, RQ5).}
\Appref{app:eval} details three further experiments, whose results are stated under RQ2 and RQ5: the cell order of \gumalg{} (Exp.~9), checks of the theorems (Exp.~10), and \evSigmaSettings{} other declarations of $\Sigma$ (Exp.~11).
\section{Related Work}
\label{sec:related}

\noindent\textbf{Deletion.}
Existing systems propagate deletions through views~\cite{Buneman2002,Kimelfeld2012,Makhija2025}, cascade them along annotations~\cite{CohnDeletionSocialNetwrks} and ownership relationships~\cite{albab2023k9db}, purge deleted data~\cite{BuildingDelCompDB,Sarkar2022Timely}, or disguise it~\cite{Tsai2023Edna}, and formal definitions constrain the state of the data collector~\cite{Garg2020,Cohen2023}; all of them act on declared relationships and do not ask what the remaining data reveals. \infdel~\cite{Chakraborty2024} closes this gap for exact dependencies: \minalg{} determines which further cells a deletion must include, so that no declared dependency infers the deleted value. 
Cell suppression~\cite{Cox1980} is its counterpart for the linear constraints of statistical tables~\cite{Fischetti2001}. 
Both treat every dependency as exact, and \infdel\ is all-or-nothing: cells are deleted until nothing is derivable. \diffinfdel\ replaces this requirement with a quantitative one: an inference may remain, as long as the belief of the adversary in the deleted value stays within the factor $\alpha$ of its baseline prior. 


\smallskip\noindent\textbf{Inference control.}
Inference control~\cite{FarkasJajodia2002} is inference-aware query answering: it prevents users from inferring sensitive data from query answers~\cite{Biskup2009} and constraints~\cite{SuO91}. Angerona~\cite{Guarnieri2017}, the closest to our model, describes each user's belief with a ProbLog program and rejects a query that would raise the belief in a secret above a fixed threshold. \diffinfdel\ is inference-aware deletion, which differs in two respects. First, inference control never removes data. The secret stays in the database, protected by a monitor that checks every query~\cite{BrodskyFarkasJajodia2000}. A deletion must hold without a monitor: whoever accesses the database sees all remaining cells at once. Second, Angerona needs the prior of each user and computes beliefs exactly, which is tractable only for restricted programs. In \diffinfdel, a weight indicates how reliably a dependency infers a cell; all other knowledge enters through the baseline prior, and the leakage is a bound on every adversary that satisfies \wcomp.

\smallskip\noindent\textbf{Privacy guarantees for published data.}
$\beta$-likeness~\cite{CaoKarras2012} bounds the belief in a sensitive value by $1+\beta$ times its frequency, which is the form of our bound $\alpha P$. Pufferfish~\cite{pufferfish,Song2017,Zhang2022Attribute}, Blowfish~\cite{blowfish14}, and Dependent DP~\cite{Liu2016DDP} extend differential privacy to correlated data~\cite{Yang2015}. All of these transform what is released, by generalization~\cite{CaoKarras2012}, perturbation~\cite{Evfimievski2003,Rastogi2007}, or noise~\cite{Kotsogiannis2019,Johnson2018}. A deletion cannot do this. The remaining cells are released with their true values, and the only freedom is which cells to delete. Hence, the leakage bound limits what the true remaining values reveal, and masking privacy, i.e., Blowfish privacy with the value of the target cell as the secret and the set of exact dependencies as the public constraints, limits what the choice of the mask reveals, an effect known from query auditing~\cite{Kenthapadi2005}, anonymization~\cite{Wong2007Minimality,Xiao2010Transparent}, and unlearning~\cite{Chen2021Unlearning}.
\section{Conclusion \& Future Work}
\label{sec:conclusion}

We introduced \diffinfdelfull~(\diffinfdel), a quantitative guarantee for data deletion under weighted dependencies. Given a set of weighted dependencies, it bounds the adversary's belief in the deleted value by $\alpha P$, where $P$ bounds this belief after \infdel. A small relaxation saves many deletions as most dependencies hold approximately in practice. However, tolerating leakage opens a second channel: the choice of the mask can now also reveal the deleted value. Masking privacy bounds this channel and limits how far mechanisms can adapt their masks to the deleted value.

Our work opens up several new directions. First, we generalized the completeness assumption in existing work to \wcomp{}, but it remains open to characterize which dependencies a reasonable $\Sigma$ must contain: a missing dependency is not covered by the guarantee, while an unnecessary one can cost additional deletions. The data alone cannot answer this, since some dependencies might hold only by chance, and automatically selecting the meaningful ones is itself an open problem~\cite{Seeger2026}. Legal experts may settle on a standard, like Google's~\cite{aktay2020mobility} or what the GDPR's ``reasonably likely to be used'' to identify a person~\cite{GDPR2016} means.

Second, meaningful deletion spans three layers of a data processing system: the semantic layer (what can be inferred), the data representation layer (what queries return), and the physical layer (what is stored on disk). Like~\cite{albab2023k9db, Chakraborty2024}, our mechanisms determine a mask at the semantic layer and enforce it at the representation layer by replacing its cells with \data{null}; carrying a deletion over to the disk is a separate line of work~\cite{Lethe,BuildingDelCompDB,Stahlberg2007}. The mask determines what has to be erased from disk, and the storage layout determines which masks are cheap to erase, so realizing both together efficiently remains an open problem~\cite{BuildingDelCompDB, chakraborty2023data}.


Finally, our inference framework can be used in access control~\cite{SuO91,TattleTale}, inference control~\cite{BrodskyFarkasJajodia2000}, and data outsourcing~\cite{Vimercati2014,DongWang2018}, but guarantees in these settings may need a bound for every user, over a sequence of queries, or on the association between values, which remain to be explored.
\color{black}
\balance


\bibliographystyle{ACM-Reference-Format}
\bibliography{references}

\iffullversion
\appendix
\newpage

App.~\ref{app:formalization} to App.~\ref{app:mech} prove the results of Secs.~\ref{sec:preliminaries} to~\ref{sec:mechanisms} and give the detailed algorithms presented in Sec.~\ref{sec:mechanisms}. App.~\ref{app:eval} contains the full results and evaluation of all the seven datasets.

\section{Formalization: Proofs for Sections~\ref{sec:preliminaries} and~\ref{sec:problem}}
\label{app:formalization}\label{app:adversary}

\noindent\textbf{Notation.}
The target cell $c^*$ is fixed throughout. $\Omega$ denotes the deletion scope (Sec.~\ref{sec:masks}), and $\mathcal{Z}^{+}=\mathcal{Z}\cup\{c^*\}$. For an instantiation $e$, $\textsf{Dep}(e)$ denotes the set of its dependency cells, so that $\textsf{Cells}(e)\setminus\textsf{Dep}(e)$ is the set of its witnesses (Sec.~\ref{sec:preliminaries}). For a mask $M$, $K_0$ denotes the set of cells that are visible in $D\setminus(M\cup\{c^*\})$, i.e., all cells outside $M\cup\{c^*\}$. For a set $S$ of instantiations, the set of cells that are known after the steps of $S$ are applied repeatedly is $K_M(S)=\bigcup_{t\ge0}K^t$, where $K^0=K_0$ and
\[
K^{t+1}=K^t\cup\{x\in\textsf{Dep}(e):\ e\in S,\ \textsf{Cells}(e)\setminus\{x\}\subseteq K^t\}.
\]
A step of $e$ thus needs the witnesses of $e$ and all but one of its dependency cells, and it adds the remaining dependency cell. Hence, $S$ infers $c^*$ from $D\setminus(M\cup\{c^*\})$ iff $c^*\in K_M(S)$.
The random set $\mathbf{I}\subseteq\Sigma(D)$ of informative instantiations contains each instantiation $e$ independently with probability $w_e$, and $\Pr_\Sigma$ denotes probabilities over $\mathbf{I}$. By Def.~\ref{def:inference-model}, $r_\Sigma(D,M)=\Pr_\Sigma[c^*\in K_M(\mathbf{I})]$.
For a database $D'$, $R_M(D')$ denotes the event $\mathbf{D}\setminus(M\cup\{c^*\})=D'\setminus(M\cup\{c^*\})$ that the adversary observes the release of $D'$, and $R_M=R_M(D)$. $C_M$ denotes the event $\mathbb{M}(\mathbf{D},c^*)=M$ that the mechanism chooses the mask $M$.

\begin{lemma}[Closure]
\label{lem:closure}
Let $S$ and $S'$ be sets of instantiations, and let $M$ and $M'$ be masks. The following holds.
\begin{enumerate}[label=(\roman*),leftmargin=*,nosep]
\item $K_M(S)$ is the smallest set of cells that contains $K_0$ and every cell that a step of $S$ adds to it. In particular, $K_M(S)$ does not depend on the order in which the steps are applied.
\item If $S\subseteq S'$ and $M'\subseteq M$, then $K_M(S)\subseteq K_{M'}(S')$.
\end{enumerate}
\end{lemma}
\begin{proof}
(i)~The sets $K^t$ increase with $t$, so $K_M(S)$ contains $K_0$ and is closed under the steps of $S$. By induction on $t$, every set with these two properties contains $K^t$. Applying the steps in any order until none adds a cell yields a set with both properties that is contained in $K_M(S)$, hence equal to it.
(ii)~$K_{M'}(S')$ contains the cells that are visible in $D\setminus(M'\cup\{c^*\})$, which include the cells visible in $D\setminus(M\cup\{c^*\})$, and it is closed under the steps of $S'\supseteq S$. By~(i), it contains $K_M(S)$.
\end{proof}

\begin{lemma}[Monotonicity of the Dependency Leakage]
\label{lem:r-monotone}
The dependency leakage $r_\Sigma(D,M)$ does not increase when cells are added to the mask $M$, and it does not decrease when RDRs are added to $\Sigma$ or their weights are raised.
\end{lemma}
\begin{proof}
The first claim follows from Lemma~\ref{lem:closure}(ii) for every outcome of $\mathbf{I}$. For the second, let $\Sigma'$ result from $\Sigma$ by adding RDRs and raising weights, so that $\Sigma(D)\subseteq\Sigma'(D)$ and $w_e\le w'_e$ for every $e\in\Sigma(D)$. We couple the two random sets of informative instantiations: draw independent $U_e$, uniform on $[0,1]$, for the instantiations $e\in\Sigma'(D)$, and let $e$ be informative under $\Sigma$ if $e\in\Sigma(D)$ and $U_e\le w_e$, and under $\Sigma'$ if $U_e\le w'_e$. Both random sets have the distribution of Sec.~\ref{sec:preliminaries}, and the first is contained in the second. The claim follows from Lemma~\ref{lem:closure}(ii).
\end{proof}

\noindent The next lemma makes case~(1) of Sec.~\ref{sec:guarantee} precise: the guarantee covers every adversary that uses fewer rules, smaller weights, or less background knowledge than declared.

\begin{lemma}[Weaker Adversaries]
\label{lem:weaker}
Let $\Sigma'$ result from $\Sigma$ by removing RDRs or lowering weights, and let $P'\le P$. Let $\pi$ be an adversary with baseline prior $P'$ that satisfies the inequality of Assumption~\ref{as:coverage} with $P'$ and $\Sigma'$ in place of $P$ and $\Sigma$. Then $P$ is a baseline prior of $\pi$, and $\pi$ satisfies Assumption~\ref{as:coverage}.
\end{lemma}
\begin{proof}
By Def.~\ref{def:baseline}, every value in $[P',1)$ is a baseline prior of $\pi$, in particular $P$. The function $(p,r)\mapsto p+(1-p)\,r=1-(1-p)(1-r)$ does not decrease in $p$ or in $r$ on $[0,1]^2$, and $r_{\Sigma'}(D',M)\le r_\Sigma(D',M)$ by Lemma~\ref{lem:r-monotone}. Hence, $P'+(1-P')\,r_{\Sigma'}(D',M)\le P+(1-P)\,r_\Sigma(D',M)$ for every database $D'$ and every mask $M$.
\end{proof}

\section{Dependency Leakage: Proofs and Algorithm for Section~\ref{sec:leakage}}
\label{app:proofs-leakage}

\subsection{Possible Databases and Inference Chains}

\begin{lemma}[Possible Databases]
\label{prop:zone}
Let $D'$ be a database that agrees with $D$ on every cell outside the deletion scope $\Omega$. Then $D'$ has the same relaxed instantiations as $D$, and hence the same maximum hypergraph and inference zone. Every instantiation on $D'$ is a relaxed instantiation, with the same cells and weight. If $D'\in\poss{D}$, then $\poss{D'}=\poss{D}$.
\end{lemma}
\begin{proof}
A relaxed instantiation is a binding that a condition query returns when its predicates on cells of $\Omega$ are treated as satisfied (Sec.~\ref{subsec:hypergraph}). The other predicates read only cells outside $\Omega$, on which $D$ and $D'$ agree, so $D$ and $D'$ have the same relaxed instantiations. The cells and the weight of an instantiation depend only on its RDR and its binding, so $D'$ has the same maximum hypergraph and inference zone. A binding that a condition query returns on $D'$ satisfies all its predicates on $D'$, in particular those on cells outside $\Omega$, so it is a relaxed instantiation. Finally, let $D'\in\poss{D}$. Then $D'$ agrees with $D$ outside $\mathcal{Z}^{+}\subseteq\Omega$, so both have the same zone, and the databases of $\mathcal{F}_\Gamma$ that agree with $D'$ outside $\mathcal{Z}^{+}$ are those that agree with $D$ outside $\mathcal{Z}^{+}$ (Sec.~\ref{sec:adversary}), i.e., $\poss{D'}=\poss{D}$.
\end{proof}

\noindent An \emph{inference chain} to $c^*$ under a mask $M$ is a sequence $e_1,\ldots,e_k$ of instantiations together with cells $x_1,\ldots,x_k$, where $x_k=c^*$, such that, for every $i$, $x_i\in\textsf{Dep}(e_i)$, $x_i\notin K_0\cup\{x_1,\ldots,x_{i-1}\}$, and $\textsf{Cells}(e_i)\setminus\{x_i\}\subseteq K_0\cup\{x_1,\ldots,x_{i-1}\}$. The chain infers $x_i$ with $e_i$.

\begin{lemma}[Inference Chains]
\label{lem:chains}
Let $M\subseteq\mathcal{Z}$ be a mask. The following holds.
\begin{enumerate}[label=(\roman*),leftmargin=*,nosep]
\item The set of instantiations of an inference chain infers $c^*$. Every minimal set $S\subseteq\Sigma(D)$ that infers $c^*$ is the set of instantiations of an inference chain.
\item Every minimal set $S\subseteq\Sigma(D)$ that infers $c^*$ consists of hyperedges of $\mathcal{H}^{c^*}$. Hence, $\Deriv(\mathcal{H}^{c^*},M)$ consists exactly of these sets.
\item $c^*\in K_M(\mathbf{I})$ if and only if $\mathbf{I}$ contains a minimal derivation of $\Deriv(\mathcal{H}^{c^*},M)$.
\end{enumerate}
By Lemma~\ref{prop:zone}, the same holds for every database $D'$ that agrees with $D$ outside $\Omega$, with $\Sigma(D')$ and $\mathcal{H}^{c^*}[D']$ in place of $\Sigma(D)$ and $\mathcal{H}^{c^*}$.
\end{lemma}
\begin{proof}
(i)~For a chain, induction on $i$ gives $x_i\in K_M(S)$. Conversely, let $S$ be minimal, and compute $K_M(S)$ step by step. For each inferred cell $x$, let $t(x)$ be the step at which $x$ enters, and fix an $e(x)\in S$ with $x\in\textsf{Dep}(e(x))$ and $\textsf{Cells}(e(x))\setminus\{x\}\subseteq K^{t(x)-1}$. Let $A$ be the smallest set that contains $c^*$ and, whenever it contains $x$, the cells of $\textsf{Cells}(e(x))\setminus\{x\}$ that are not in $K_0$. Listing the cells of $A$ by increasing $t$, each with its instantiation $e(x)$, yields an inference chain. Its instantiations are distinct: if $e(x)=e(y)$ for $x\neq y$, then $y\in\textsf{Cells}(e(x))\setminus\{x\}$ gives $t(y)<t(x)$, and symmetrically $t(x)<t(y)$. The set of these instantiations infers $c^*$ and is contained in $S$, hence equal to $S$ by minimality.

(ii)~By~(i), $S$ is the set of instantiations of a chain $e_1,\ldots,e_k$. The instantiation $e_k$ reaches $c^*$ (Def.~\ref{def:max-hypergraph}), since $c^*\in\textsf{Dep}(e_k)$. Let $i<k$. If $x_i\notin\textsf{Cells}(e_j)$ for every $j>i$, then removing $e_i$ and $x_i$ leaves an inference chain whose set of instantiations is a proper subset of $S$ that infers $c^*$, which contradicts minimality. Hence, $x_i\in\textsf{Cells}(e_j)$ for some $j>i$. By backward induction on $i$, $e_j$ reaches $c^*$, and so does $e_i$, whose dependency cell $x_i$ is a cell of $e_j$. By Lemma~\ref{prop:zone}, every instantiation on $D$ is a relaxed instantiation, so $S\subseteq E_{\max}\cap\Sigma(D)=E(\mathcal{H}^{c^*})$. A set of hyperedges of $\mathcal{H}^{c^*}$ is thus a minimal derivation iff it is a minimal set of instantiations that infers $c^*$, since all its subsets are sets of hyperedges of $\mathcal{H}^{c^*}$.

(iii)~If $\mathbf{I}$ contains a minimal derivation, then $c^*\in K_M(\mathbf{I})$ by~(i) and Lemma~\ref{lem:closure}(ii). Conversely, if $c^*\in K_M(\mathbf{I})$, then $\mathbf{I}$ contains a minimal set that infers $c^*$, which is a minimal derivation by~(ii).
\end{proof}

\subsection{Proof of the Hardness Theorem}
\label{app:hardness}

\begin{proof}[Proof of Thm.~\ref{thm:hardness}]
We reduce from the two-terminal reliability of an undirected network: given a simple undirected graph $G$ with nodes $s\neq t$ whose edges are present independently with probability $\frac12$, compute the probability that $s$ and $t$ are connected. Equivalently, count the sets of edges that connect $s$ and $t$. This problem is \#P-hard~\cite{valiant1979complexity,provan1983complexity}. We may assume that $G$ is connected: an edge outside the component of $t$ lies on no path between $s$ and $t$, and if $s$ lies outside this component, the probability is $0$.

Let $D$ have one tuple $t_u$ with an identifier and an attribute \schele{A} for each node $u$. For each edge $\{u,v\}$, let $\Sigma$ contain an RDR with weight $\frac12$ whose condition query compares the identifiers of its two tuple variables with $u$ and $v$. It returns the single binding $(t_u,t_v)$, and its instantiation $e_{uv}$ has the dependency cells $t_u[\schele{A}]$ and $t_v[\schele{A}]$ and the two identifier cells as witnesses. Let $c^*=t_t[\schele{A}]$, and let the deletion scope $\Omega$ consist of the \schele{A}-cells. The condition queries read only identifier cells, which lie outside $\Omega$, so the relaxed instantiations are the instantiations $e_{uv}$. Since $G$ is connected, each of them reaches $c^*$, and the inference zone consists of all \schele{A}-cells other than $c^*$. Let the mask $M$ consist of the cells of the zone other than $t_s[\schele{A}]$, so that $t_s[\schele{A}]$ is the only visible \schele{A}-cell.

For a set $S$ of instantiations, let $E_S$ be the set of the corresponding edges. The \schele{A}-cells of $K_M(S)$ are exactly the cells of the nodes that are connected to $s$ in the graph $(V(G),E_S)$. Indeed, the cells of these nodes are inferred by induction on the length of a path from $s$. Conversely, the set of these cells, together with the cells outside $\Omega$, contains $K_0$ and is closed under the steps of $S$, since a step of $e_{uv}$ needs one of $t_u[\schele{A}]$ and $t_v[\schele{A}]$ and adds the other. By Lemma~\ref{lem:closure}(i), it contains $K_M(S)$. Hence, $S$ infers $c^*$ iff $E_S$ connects $s$ and $t$. The map $S\mapsto E_S$ is a bijection, and every set $S$ is the set of informative instantiations with probability $2^{-|\Sigma|}$. Therefore, $r_\Sigma(D,M)$ is the two-terminal reliability of $G$. The construction is polynomial in the size of $G$.
\end{proof}

\subsection{Proofs of the Leakage Bound and of Monotonicity}

\begin{proof}[Proof of Thm.~\ref{thm:leakage-bound}]
For a set $S$ of hyperedges, let $\mathsf{A}_S$ be the event $S\subseteq\mathbf{I}$. By independence, $\Pr_\Sigma[\mathsf{A}_S]=w_S$.

(a)~By Lemma~\ref{lem:chains}(iii), $1-r_\Sigma(D,M)=\Pr_\Sigma\big[\bigcap_{S}\overline{\mathsf{A}_S}\big]$, where $S$ ranges over $\Deriv(\mathcal{H}^{c^*},M)$. Each event $\overline{\mathsf{A}_S}$ is decreasing, i.e., it remains true when instantiations are removed from $\mathbf{I}$, and intersections of decreasing events are decreasing. By Harris's inequality~\cite{harris1960lower}, decreasing events of independent binary variables are positively correlated. By induction over the minimal derivations, $\Pr_\Sigma\big[\bigcap_S\overline{\mathsf{A}_S}\big]\ge\prod_S(1-w_S)$, i.e., $r_\Sigma(D,M)\le\mathcal{L}(\mathcal{H}^{c^*},M)$. If no two minimal derivations share a hyperedge, the events $\mathsf{A}_S$ depend on disjoint sets of independent indicators. They are then independent, and equality holds.

(b)~If $M$ is blocking on $D$, then $\Deriv(\mathcal{H}^{c^*},M)=\emptyset$, so $\mathcal{L}(\mathcal{H}^{c^*},M)=0$, and $r_\Sigma(D,M)=0$ by Lemma~\ref{lem:chains}(iii). Otherwise, there is a minimal derivation $S$, and $r_\Sigma(D,M)\ge\Pr_\Sigma[\mathsf{A}_S]=w_S>0$ and $\mathcal{L}(\mathcal{H}^{c^*},M)\ge w_S>0$, since every weight is positive.
\end{proof}

\begin{proof}[Proof of Lemma~\ref{lem:monotone}]
(a)~Whether a set of hyperedges infers $c^*$ under $M$ does not depend on the hypergraph that contains it. A set of hyperedges of $\mathcal{H}$ is therefore a derivation in $\mathcal{H}$ iff it is one in $\mathcal{H}'$, and, since all its subsets consist of hyperedges of $\mathcal{H}$, it is minimal in $\mathcal{H}$ iff it is minimal in $\mathcal{H}'$. Hence, $\Deriv(\mathcal{H},M)\subseteq\Deriv(\mathcal{H}',M)$, and the product of Eqn.~\eqref{eqn:leakage} over $\Deriv(\mathcal{H},M)$ is at least the product over $\Deriv(\mathcal{H}',M)$, since each factor $1-w_S$ lies in $[0,1]$. For $D'\in\poss{D}$, $\mathcal{H}^{c^*}[D']\subseteq\mathcal{H}^{c^*}_{\max}$ by the definition of the dependency hypergraph, which gives $\mathcal{L}(\mathcal{H}^{c^*}[D'],M)\le\mathcal{L}_{\max}(M)$.
(b)~This is the first claim of Lemma~\ref{lem:r-monotone}.
\end{proof}

\subsection{Computing the Noisy-OR Bound}
\label{subsec:graphconstruction_appendix}\label{subsec:graphconstruction}

\begin{algorithm}[h]\small
\caption{\textsc{NoisyOR}$(M,\mathcal{H})$: the noisy-OR bound $\mathcal{L}(\mathcal{H},M)$}
\label{alg:compute-leakage}
\begin{algorithmic}[1]
\Require mask $M$, hypergraph $\mathcal{H}=(V,E)\subseteq\mathcal{H}^{c^*}_{\max}$ with weights $w$
\State $K_0\gets V\setminus(M\cup\{c^*\})$ \Comment{visible cells}
\State \Return $1-\prod_{S\in\textsc{Der}(c^*,\emptyset)}\big(1-\prod_{e\in S}w_e\big)$ \Comment{Eqn.~\eqref{eqn:leakage}}
\Function{Der}{$x,F$} \Comment{memoized on $(x,F)$}
  \If{$x\in K_0$} \Return $\{\emptyset\}$ \EndIf
  \State $\mathcal{T}\gets\emptyset$
  \ForAll{$e\in E$ with $x\in\textsf{Dep}(e)$ and $(\textsf{Cells}(e)\setminus\{x\})\cap F=\emptyset$} \Comment{OR}
    \State $\mathcal{B}\gets\{\{e\}\}$
    \ForAll{$y\in(\textsf{Cells}(e)\setminus\{x\})\setminus K_0$} \Comment{AND}
      \State $\mathcal{B}\gets\{S\cup T:\ S\in\mathcal{B},\ T\in\textsc{Der}(y,F\cup\{x\})\}$
    \EndFor
    \State $\mathcal{T}\gets\mathcal{T}\cup\mathcal{B}$
  \EndFor
  \State \Return the inclusion-minimal sets of $\mathcal{T}$
\EndFunction
\end{algorithmic}
\end{algorithm}

\noindent Alg.~\ref{alg:compute-leakage} enumerates the minimal derivations of $c^*$ by a backward search from $c^*$ and returns their noisy-OR. $\textsc{Der}(x,F)$ returns the minimal sets of hyperedges that infer the cell $x$ without inferring a cell of $F$. A visible cell needs no hyperedge. A cell $x$ that is not visible is inferred by any hyperedge $e$ that has $x$ as a dependency cell (an OR over hyperedges), provided each cell of $e$ other than $x$ that is not visible, whether a dependency cell or a witness, is inferred in turn (an AND over these cells). The set $F$ holds the cells on the current search path, and a hyperedge that needs one of them is skipped, which excludes circular inference such as inferring $x$ from $y$ and $y$ from $x$. Combining derivations of different cells can yield a set that contains another derivation, so $\textsc{Der}$ keeps only the inclusion-minimal sets. A blocking mask yields no derivation and the bound $0$. The number of minimal derivations, and thus the time of Alg.~\ref{alg:compute-leakage}, can be exponential in $|E|$.

\noindent\textbf{Other upper bounds.}
The guarantees use only two properties of the noisy-OR bound: it bounds the dependency leakage from above (Thm.~\ref{thm:leakage-bound}(a)), and it does not decrease when hyperedges are added (Lemma~\ref{lem:monotone}(a)). Any computable function with these two properties may replace it in the test of certification. Our implementation uses the following one when the enumeration of Alg.~\ref{alg:compute-leakage} exceeds a budget (App.~\ref{app:implementation}). For a cell $y$ and a set $F$ of cells, let $U(y\mid F)=1$ if $y\in K_0$, and otherwise
\[
U(y\mid F)=1-\prod_{e\in E_{y,F}}\Big(1-w_e\cdot\min_{z\in O_{e,y}}U(z\mid F\cup\{y\})\Big),
\]
where $E_{y,F}$ is the set of hyperedges $e$ with $y\in\textsf{Dep}(e)$ and $(\textsf{Cells}(e)\setminus\{y\})\cap F=\emptyset$, $O_{e,y}=(\textsf{Cells}(e)\setminus\{y\})\setminus K_0$ is the set of the other cells of $e$ that are not visible, and the minimum over an empty set is $1$.

\begin{lemma}[Recursive Bound]
\label{lem:recursive}
$r_\Sigma(D,M)\le U(c^*\mid\emptyset)$ on $\mathcal{H}^{c^*}$, and $U$ does not decrease when hyperedges are added.
\end{lemma}
\begin{proof}
For a cell $y\notin K_0$ and a set $F$ of cells outside $K_0$ with $y\notin F$, let $\mathsf{B}(y,F)$ be the event that $\mathbf{I}$ contains the instantiations of an inference chain that infers $y$ last and no cell of $F$. As in the proof of Lemma~\ref{lem:chains}(ii), such a chain may be taken to consist of hyperedges of $\mathcal{H}^{c^*}$. We show $\Pr_\Sigma[\mathsf{B}(y,F)]\le U(y\mid F)$ by induction on the number of cells outside $K_0\cup F$.
Let $e$ be the last instantiation of such a chain. Then $y\in\textsf{Dep}(e)$, $e\in E_{y,F}$, and every cell $z\in\textsf{Cells}(e)\setminus\{y\}$ outside $K_0$ is inferred by a prefix of the chain, which infers no cell of $F\cup\{y\}$. Hence, $\mathsf{B}(y,F)$ is contained in the union, over $e\in E_{y,F}$, of the events $\mathsf{A}_e$ that $e\in\mathbf{I}$ and that $\mathsf{B}(z,F\cup\{y\})$ holds for every such $z$. No chain that infers no cell of $F\cup\{y\}$ contains $e$: a step of $e$ either infers $y$ or needs $y$, which is not visible. The events $\mathsf{B}(z,F\cup\{y\})$ therefore do not depend on whether $e\in\mathbf{I}$, and $\Pr_\Sigma[\mathsf{A}_e]\le w_e\min_z U(z\mid F\cup\{y\})$ by induction. The events $\mathsf{A}_e$ are increasing, so, by Harris's inequality as in the proof of Thm.~\ref{thm:leakage-bound}(a), the probability of their union is at most $1-\prod_e(1-\Pr_\Sigma[\mathsf{A}_e])\le U(y\mid F)$. Since $r_\Sigma(D,M)=\Pr_\Sigma[\mathsf{B}(c^*,\emptyset)]$, the first claim follows. Adding a hyperedge adds a factor of at most $1$ to a product or leaves it unchanged, and $U(y\mid F)$ does not decrease in the values $U(z\mid F\cup\{y\})$; the second claim follows by the same induction.
\end{proof}

\section{Mask-Pattern Leakage: Proofs for Section~\ref{sec:mask-pattern}}
\label{app:proofs-mask}

Throughout this section, $M$ is a mask that $\mathbb{M}$ outputs on $D$ with positive probability, $v=D[c^*]$, $b_1=\Pr_\pi[\,\mathbf{D}[c^*]=v\mid R_M,\ C_M\,]$ is the belief in $v$, and $b_0=\Pr_\pi[\,\mathbf{D}[c^*]=v\mid R_M\,]$ is the belief from the remaining data (Sec.~\ref{sec:adversary}). Both are defined, since $\Pr_\pi[R_M,C_M]\ge\pi(D)\Pr[\mathbb{M}(D,c^*)=M]>0$. The odds of a belief $x$ are $\mathrm{odds}(x)=\frac{x}{1-x}$, with $\mathrm{odds}(1)=\infty$. Let $A$ and $B$ be the sets of databases $D'$ with $\pi(D')>0$ and $D'\setminus(M\cup\{c^*\})=D\setminus(M\cup\{c^*\})$ that have $D'[c^*]=v$ and $D'[c^*]\neq v$, respectively. For a database $D'$, let $p(D')=\Pr[\mathbb{M}(D',c^*)=M]$. Since the random choices of $\mathbb{M}$ are independent of $\mathbf{D}$,
\[
\mathrm{odds}(b_1)=\frac{\sum_{a\in A}\pi(a)\,p(a)}{\sum_{b\in B}\pi(b)\,p(b)}
\]
and $\mathrm{odds}(b_0)=\pi(A)/\pi(B)$. Dividing gives $\mathrm{odds}(b_1)=\Lambda_M\cdot\mathrm{odds}(b_0)$ for the likelihood ratio $\Lambda_M$ of Eqn.~\eqref{eqn:posterior-odds}, if $B\neq\emptyset$.

\begin{lemma}[Odds Bound]
\label{thm:composition}
If $\mathbb{M}$ satisfies $\varepsilon_m$-masking privacy, then $\mathrm{odds}(b_1)\le e^{\varepsilon_m}\,\mathrm{odds}(b_0)$ for every prior $\pi$ over $\poss{D}$ with $\pi(D)>0$.
\end{lemma}
\begin{proof}
If $B=\emptyset$, then $b_0=b_1=1$, and both sides are $\infty$. Otherwise, every $a\in A$ and $b\in B$ are neighbors: both lie in $\poss{D}$, so $b\in\poss{a}$ by Lemma~\ref{prop:zone}, and $b[c^*]\neq a[c^*]$ (Def.~\ref{def:neighbor}). Let $\beta=\min_{b\in B}p(b)$. By Eqn.~\eqref{eqn:masking-privacy}, $p(a)\le e^{\varepsilon_m}\beta$ for every $a\in A$. Since $D\in A$ and $p(D)>0$, this gives $\beta>0$. The numerator of $\mathrm{odds}(b_1)$ is thus at most $e^{\varepsilon_m}\beta\,\pi(A)$, and its denominator is at least $\beta\,\pi(B)$, which yields the claim.
\end{proof}

\begin{proof}[Proof of Thm.~\ref{cor:certified}]
\label{app:proof-cor42}
Let $\pi$ be an adversary with baseline prior $P$ that satisfies Assumption~\ref{as:coverage}, and let $M$ be certified on $D$. By Assumption~\ref{as:coverage} for $D'=D$, Thm.~\ref{thm:leakage-bound}(a), and Eqn.~\eqref{eqn:L0-derivation},
\begin{align*}
b_0&\le P+(1-P)\,r_\Sigma(D,M)\le P+(1-P)\,\mathcal{L}(\mathcal{H}^{c^*},M)\\
&\le P+(1-P)\,L_0=\alpha_LP=:q,
\end{align*}
and $q\le\alpha P<1$. By Lemma~\ref{thm:composition}, and since $\mathrm{odds}$ increases, $\mathrm{odds}(b_1)\le e^{\varepsilon_m}\,\mathrm{odds}(q)$, i.e.,
\[
b_1\le\frac{e^{\varepsilon_m}q}{1-q+e^{\varepsilon_m}q}\le e^{\varepsilon_m}q=e^{\varepsilon_m}\alpha_LP=\alpha P,
\]
where the second step uses $1-q+e^{\varepsilon_m}q\ge1$. Hence, $M$ is $\alpha$-safe. A mask that is not $\alpha$-safe is therefore not certified on $D$, which gives the failure probability.
\end{proof}

\noindent\textbf{Coverage.}\label{app:coverage}
The next lemma extends Thm.~\ref{cor:certified} to an adversary with more background knowledge than the baseline prior $P$ (Sec.~\ref{sec:guarantee}) and to an adversary that also uses rules outside $\Sigma$.

\begin{lemma}[Coverage]
\label{lem:coverage}
Let $M$ be a mask that a mechanism with $\varepsilon_m$-masking privacy releases on $D$ with positive probability and that is certified on $D$ for $\Sigma$ and the leakage tolerance $L_0$ of $P$ and $\alpha_L$. The following holds.
\begin{enumerate}[label=(\alph*),leftmargin=*,nosep]
\item \emph{Larger baseline prior:} Let $\pi$ be an adversary with a baseline prior $P'$, where $P\le P'<1/\alpha$, that satisfies Assumption~\ref{as:coverage} for $P'$. Then $b_1\le\alpha P'$.
\item \emph{Omitted rules:} Let $\Sigma^+\supseteq\Sigma$ be a set of weighted RDRs in which every RDR of $\Sigma^+\setminus\Sigma$ has a weight of at most $\theta$, and let $k$ be the number of minimal derivations of $c^*$ under $\Sigma^+$ and $M$ on $D$ that contain an instantiation of an RDR of $\Sigma^+\setminus\Sigma$. Then every adversary with baseline prior $P$ that satisfies Assumption~\ref{as:coverage} for $\Sigma^+$ has
\begin{align*}
b_1&\le\alpha P+e^{\varepsilon_m}(1-P)(1-L_0)\bigl(1-(1-\theta)^k\bigr)\\
&\le\alpha P+e^{\varepsilon_m}k\theta .
\end{align*}
\end{enumerate}
\end{lemma}
\begin{proof}
(a)~The leakage tolerance $L_0=(\alpha_L-1)P/(1-P)$ increases with $P$, so $\mathcal{L}(\mathcal{H}^{c^*},M)\le L_0\le(\alpha_L-1)P'/(1-P')$. The proof of Thm.~\ref{cor:certified} with $P'$ in place of $P$ gives $b_0\le\alpha_LP'<1$ and $b_1\le e^{\varepsilon_m}\alpha_LP'=\alpha P'$.
(b)~By Lemma~\ref{lem:chains}(ii), a minimal derivation under $\Sigma^+$ that contains no instantiation of an RDR of $\Sigma^+\setminus\Sigma$ is a minimal derivation under $\Sigma$, and vice versa. Each of the $k$ other minimal derivations $S$ contains a hyperedge of weight at most $\theta$, so $w_S\le\theta$. By Eqn.~\eqref{eqn:leakage}, the noisy-OR bound $L^+$ of $M$ on $D$ under $\Sigma^+$ satisfies $1-L^+\ge(1-\mathcal{L}(\mathcal{H}^{c^*},M))(1-\theta)^k\ge(1-L_0)(1-\theta)^k$. Assumption~\ref{as:coverage} and Thm.~\ref{thm:leakage-bound}(a) for $\Sigma^+$ give $b_0\le q$ for $q=P+(1-P)L^+\le\alpha_LP+(1-P)(1-L_0)\bigl(1-(1-\theta)^k\bigr)$. As in the proof of Thm.~\ref{cor:certified}, $b_1\le e^{\varepsilon_m}q$ if $q<1$, and this holds trivially if $q\ge1$. The last inequality uses $(1-\theta)^k\ge1-k\theta$.
\end{proof}

\noindent\textbf{Value-oblivious mechanisms.}
A mechanism that chooses its mask without reading $c^*$ and its zone reveals nothing through this choice (Sec.~\ref{subsec:neighbors}).

\begin{lemma}[Value-Oblivious Mechanisms]
\label{prop:seal}
Let $\mathbb{M}$ be a deletion mechanism that reads no cell of $\mathcal{Z}^{+}$. Then $\mathbb{M}$ has the same output distribution on all databases of $\poss{D}$, satisfies $0$-masking privacy, and has $b_1=b_0$ for every prior $\pi$ over $\poss{D}$ with $\pi(D)>0$.
\end{lemma}
\begin{proof}
The databases of $\poss{D}$ agree outside $\mathcal{Z}^{+}$, so $\mathbb{M}$ has the same output distribution on all of them, and Eqn.~\eqref{eqn:masking-privacy} holds with $\varepsilon_m=0$. In particular, $p(D')$ is the same value $p(D)>0$ for all databases $D'\in A\cup B$, so $\mathrm{odds}(b_1)=p(D)\,\pi(A)/(p(D)\,\pi(B))=\mathrm{odds}(b_0)$, i.e., $b_1=b_0$.
\end{proof}

\noindent\textbf{\minalg{} satisfies \diffinfdel\ with $\alpha=1$.}
\minalg{} reads only $\mathcal{H}^{c^*}_{\max}$, so it is value-oblivious, and its mask $\Mdet$ is blocking on $\mathcal{H}^{c^*}_{\max}$. By Lemma~\ref{lem:monotone}(a), $\Mdet$ is blocking on every database of $\poss{D}$, so $r_\Sigma(D,\Mdet)=0$ by Thm.~\ref{thm:leakage-bound}(b). Every adversary that satisfies Assumption~\ref{as:coverage} then has $b_0\le P$, and $b_1=b_0$ by Lemma~\ref{prop:seal}. Hence, \minalg{} satisfies \diffinfdel\ with $\alpha=1$ and $\delta=0$, i.e., \infdel{} is the special case $\alpha=1$ (Sec.~\ref{sec:intro}).

\noindent\textbf{Relation to Blowfish privacy.}
A Blowfish policy~\cite{blowfish14} consists of a set of secret pairs, which the adversary must not distinguish, and a set of databases that satisfy the publicly known constraints. Two databases of this set are neighbors if they differ in a secret pair and, among such pairs of databases, minimally in their tuples. A mechanism is $\varepsilon$-Blowfish private if the probabilities of every output on two neighbors differ by at most the factor $e^{\varepsilon}$. A deletion request induces the policy whose secret pairs are the pairs of values of the tuple of $c^*$ that differ in $c^*$, and whose constraints are $\Gamma$ and the values of the cells outside $\mathcal{Z}^{+}$, so that the constrained databases are those of $\poss{D}$.

\begin{lemma}[Blowfish Privacy]
\label{prop:blowfish}
A deletion mechanism with $\varepsilon_m$-masking privacy is $\varepsilon_m$-Blowfish private for the policy that the request induces.
\end{lemma}
\begin{proof}
Two Blowfish neighbors $D_1$ and $D_2$ for this policy lie in $\poss{D}$ and differ in the value of $c^*$. By Lemma~\ref{prop:zone}, $D_2\in\poss{D_1}$, so $D_1\sim_{c^*}D_2$ (Def.~\ref{def:neighbor}). Eqn.~\eqref{eqn:masking-privacy} bounds the ratio of the probabilities of every mask, and summing over a set of masks bounds the ratio for every set of outputs.
\end{proof}

\noindent The converse holds if $\mathcal{Z}^{+}$ lies in one tuple, since two databases of $\poss{D}$ that differ in $c^*$ then differ in exactly this tuple. If the deletion scope spans several tuples, Def.~\ref{def:neighbor} also relates databases that differ in more tuples than the constraints force. Blowfish privacy excludes such pairs, but Lemma~\ref{thm:composition} needs them: every cell of the zone may be deleted, and the adversary must then consider every value of it.

\section{Mechanisms: Algorithms and Proofs for Section~\ref{sec:mechanisms}}
\label{app:mech}\label{app:mechanisms}

\subsection{Subroutines}\label{app:subroutines}

A computation is \emph{value-oblivious} if it reads no cell of $\mathcal{Z}^{+}$ (Sec.~\ref{subsec:three-steps}). This section gives the subroutines of Alg.~\ref{alg:exponential}: \textsc{SampleDatabases} (Alg.~\ref{alg:sample}), \textsc{ClassCandidates} (Alg.~\ref{alg:classcand}), and \textsc{TightBound} (Alg.~\ref{alg:robust}), which computes the tight bound $\Lt$. \textsc{NoisyOR} is Alg.~\ref{alg:compute-leakage}.

\begin{algorithm}[h]\small
\caption{\textsc{SampleDatabases}$(D, c^*, K)$}\label{alg:sample}
\begin{algorithmic}[1]
\State $t \gets$ the tuple of $c^*$; \ $A_0, \dots, A_z \gets$ the attributes of the cells of $\mathcal{Z}^{+}$
\For{$k = 1, \dots, K$}
  \If{$k$ is odd} \Comment{values that occur together}
    \State draw a tuple $s \ne t$ uniformly; \ $u_i \gets s[A_i]$ for $i = 0, \dots, z$
  \Else \Comment{each cell separately}
    \State for $i = 0, \dots, z$: draw a tuple $s_i \ne t$ uniformly; \ $u_i \gets s_i[A_i]$
  \EndIf
  \State $D_k \gets D$ with $t[A_i]$ replaced by $u_i$ for $i = 0, \dots, z$
  \State $\mathcal{H}_k \gets$ the dependency hypergraph $\mathcal{H}^{c^*}[D_k]$
\EndFor
\State \Return $\mathcal{H}_1, \dots, \mathcal{H}_K$
\end{algorithmic}
\end{algorithm}

\noindent Alg.~\ref{alg:sample} is stated for a deletion scope within one tuple, as in our evaluation. The draws use only the identifier of $t$, the attribute of $c^*$, and tuples other than $t$, so no cell of $\mathcal{Z}^{+}$ is read. A sampled database need not satisfy $\Gamma$. It agrees with $D$ outside $\mathcal{Z}^{+}$, which is all that the guarantees use:

\begin{lemma}[Sampled Databases]
\label{lem:sampled}
Let $D'$ agree with $D$ on every cell outside $\mathcal{Z}^{+}$, e.g., $D'\in\poss{D}$ or $D'$ a sampled database. Then $D'$ has the same maximum hypergraph and inference zone as $D$, and $\mathcal{L}(\mathcal{H}^{c^*}[D'],M)\le\mathcal{L}_{\max}(M)$ for every mask $M\subseteq\mathcal{Z}$.
\end{lemma}
\begin{proof}
Since $\mathcal{Z}^{+}\subseteq\Omega$, Lemma~\ref{prop:zone} applies, so $D'$ has the same maximum hypergraph and inference zone, and $\mathcal{H}^{c^*}[D']\subseteq\mathcal{H}^{c^*}_{\max}$. The proof of Lemma~\ref{lem:monotone}(a) gives the bound.
\end{proof}

\noindent\textbf{Class candidates.}
For each sampled database $D_k$, \textsc{ClassCandidates} (Alg.~\ref{alg:classcand}) picks a smallest mask of $\allmasks$ that is universally certified or certified on $D_k$. Such a mask exists, since $\Mdet\in\certmasks$. If the picked mask is not universally certified, it is a class candidate, and its \emph{multiplicity} $\mult(M)$ counts the sampled databases for which it is picked. \expalg{} examines the masks of $\allmasks=2^{\mathcal{Z}}$ in order of size and stops at the first size with such a mask. \gumalg{} evaluates all $z+2$ masks of its family.

\begin{algorithm}[h]\small
\caption{\textsc{ClassCandidates}$(\allmasks, \certmasks, L_0, \mathcal{H}_1, \dots, \mathcal{H}_K)$}\label{alg:classcand}
\begin{algorithmic}[1]
\State $\candmasks \gets \emptyset$; \ $\mult \gets 0$
\For{$k = 1, \dots, K$}
  \State $C \gets \{M \in \allmasks : M \in \certmasks \text{ or } \textsc{NoisyOR}(M, \mathcal{H}_k) \le L_0\}$
  \State $M^{(k)} \gets$ a smallest mask of $C$ \Comment{ties: smaller bound on $\mathcal{H}_k$, then a fixed order}
  \State \textbf{if} $M^{(k)} \notin \certmasks$ \textbf{then} add $M^{(k)}$ to $\candmasks$; \ $\mult(M^{(k)}) \gets \mult(M^{(k)}) + 1$
\EndFor
\State \Return $(\candmasks, \mult)$
\end{algorithmic}
\end{algorithm}

\noindent\textbf{Tight bound.}
A \emph{constant predicate} compares one cell with a constant. Let $X$ be the set of cells of $\mathcal{Z}^{+}$ that constant predicates of the relaxed instantiations of $\mathcal{H}^{c^*}_{\max}$ read. An \emph{assignment} $\kappa$ gives some cells of $X$ a value of their domain, and $\mathcal{H}^{c^*}_{\max}[\kappa]$ is the sub-hypergraph of $\mathcal{H}^{c^*}_{\max}$ that keeps a hyperedge iff all its constant predicates on the cells that $\kappa$ assigns hold under $\kappa$. For an assignment $\kappa$ of all cells of $X$, $\mathcal{H}^{c^*}_{\max}[\kappa]$ contains no conflicting hyperedges (Sec.~\ref{subsec:exact}). The tight bound is
\begin{equation}\label{eqn:robust-leakage}
\Lt(M) = \max_{\kappa}\ \mathcal{L}(\mathcal{H}^{c^*}_{\max}[\kappa],M),
\end{equation}
where $\kappa$ ranges over the assignments of all cells of $X$. Only the truth values of the constant predicates matter, so the maximum ranges over finitely many hypergraphs. \textsc{TightBound} (Alg.~\ref{alg:robust}) computes it by branch and bound over the cells of $X$: the hypergraph of a partial assignment contains the hypergraph of each of its extensions, so its noisy-OR bound bounds theirs (Lemma~\ref{lem:monotone}(a)). If the search exceeds a budget, it returns $\mathcal{L}_{\max}(M)$, which is the value for the empty assignment.

\begin{algorithm}[h]\small
\caption{\textsc{TightBound}$(M, \mathcal{H}^{c^*}_{\max})$: the tight bound $\Lt(M)$ of Eqn.~\eqref{eqn:robust-leakage}}\label{alg:robust}
\begin{algorithmic}[1]
\State $X \gets$ cells of $\mathcal{Z}^{+}$ that constant predicates of $\mathcal{H}^{c^*}_{\max}$ read; \ $\mathit{best} \gets 0$
\State \Call{Search}{$\emptyset$}; \ \Return $\mathit{best}$
\Function{Search}{$\kappa$} \Comment{$\kappa$ assigns values to some cells of $X$}
  \State $u \gets \textsc{NoisyOR}(M, \mathcal{H}^{c^*}_{\max}[\kappa])$ \Comment{bounds every extension of $\kappa$}
  \State \textbf{if} $u \le \mathit{best}$ \textbf{then return}
  \State \textbf{if} $\kappa$ assigns every cell of $X$ \textbf{then} $\mathit{best} \gets u$; \ \textbf{return}
  \State choose an unassigned cell $x \in X$
  \For{each constant $b$ that a predicate compares $x$ with, and one value that differs from all of them}
    \State \Call{Search}{$\kappa \cup \{x \mapsto b\}$}
  \EndFor
\EndFunction
\end{algorithmic}
\end{algorithm}

\begin{lemma}[Tight Bound]\label{lem:robust}
$\Lt(M)$ is computed from $\mathcal{H}^{c^*}_{\max}$ alone, and for every database $D'$ that agrees with $D$ outside $\mathcal{Z}^{+}$ and every mask $M \subseteq \mathcal{Z}$,
$\mathcal{L}(\mathcal{H}^{c^*}[D'],M) \le \Lt(M) \le \mathcal{L}_{\max}(M)$.
Hence, $\Lt$ is a certification bound, and every mask with $\Lt(M) \le L_0$ is universally certified.
\end{lemma}
\begin{proof}
$X$, the constant predicates, and the hypergraphs $\mathcal{H}^{c^*}_{\max}[\kappa]$ are determined by the relaxed instantiations of $\mathcal{H}^{c^*}_{\max}$, and the maximum ranges over all assignments, so the computation is value-oblivious.
Let $\kappa'$ be the values of $D'$ on $X$. Every hyperedge of $\mathcal{H}^{c^*}[D']$ is an instantiation on $D'$, so all its predicates hold in $D'$, including its constant predicates on cells of $X$. With Lemma~\ref{lem:sampled}, $\mathcal{H}^{c^*}[D'] \subseteq \mathcal{H}^{c^*}_{\max}[\kappa'] \subseteq \mathcal{H}^{c^*}_{\max}$, and Lemma~\ref{lem:monotone}(a) applies to each inclusion.
\end{proof}

\subsection{Scoring}\label{app:proofs-mechanisms}\label{sec:appex-exp-thm}

Step~3 of Alg.~\ref{alg:exponential} releases a universally certified mask or a class candidate $M$ with probability
\begin{equation}\label{eqn:exp}
\Pr[\mathbb{M}(D,c^*)=M]\;\propto\;\mathrm{score}(M)\;e^{\,\varepsilon_1 u_D(M)},
\end{equation}
where $u_D(M)=0$ if $M$ is certified on $D$ and $u_D(M)=-1$ otherwise. This is an exponential mechanism~\cite{McSherry2007} with the score as base measure.

\begin{definition}[Score]\label{def:base}
Let $\delta'=\delta/(1-\delta)$, $\lambda=20$, and let $\varepsilon_1$ be given by Eqn.~\eqref{eqn:penalty} for $\delta>0$ and $\varepsilon_1=\varepsilon_m$ for $\delta=0$. The \emph{score} of a mask $M\in\certmasks$ is $\mathrm{score}(M)=e^{-\lambda|M|}$, and $Z_U$ denotes the total score of $\certmasks$. The score of a class candidate $M\in\candmasks$ is
\[
\mathrm{score}(M)=\delta' e^{\varepsilon_1} Z_U\cdot\frac{\mult(M)}{\sum_{M'\in\candmasks}\mult(M')}.
\]
\end{definition}

\noindent The class candidates thus have the total score $\delta'e^{\varepsilon_1}Z_U$ and are released with total probability at most $\delta'e^{\varepsilon_1}/(1+\delta'e^{\varepsilon_1})$. At $\delta=5\%$, this is $5\%$ for $\varepsilon_m=0$ and $7.6\%$ for $\varepsilon_m=\ln 1.6$. The factor $e^{-\lambda}$ per cell places almost all of the probability of $\certmasks$ on its smallest masks. No class candidate has more cells than $\Mdet$, since each is a smallest mask of a set that contains $\Mdet$. A released mask $M$ with more cells than $\Mdet$ is thus universally certified, and its probability is at most $\mathrm{score}(M)/\mathrm{score}(\Mdet)\le e^{-\lambda}$. At most $2^z$ masks of \expalg{}'s family and $z$ masks of \gumalg{}'s family have more cells than $\Mdet$. Any value-oblivious score preserves the guarantees.

\begin{lemma}[Scoring]\label{lem:scoring}
Let all masks of $\certmasks\neq\emptyset$ be universally certified, and let $\certmasks$, $\candmasks$, and $\mult$ be computed value-obliviously. A mechanism that releases a mask by Eqn.~\eqref{eqn:exp} with the scores of Def.~\ref{def:base} satisfies $\varepsilon_m$-masking privacy and, on every database $D$, releases a mask that is not certified on $D$ with probability at most $\delta$.
\end{lemma}

\noindent The proof uses the following characterization of $\varepsilon_1$.

\begin{lemma}[Penalty]\label{lem:eps1}
For $\delta \in (0, 1)$ and $\delta' = \delta/(1-\delta)$, the equation
\begin{equation}\label{eqn:eps1-implicit}
\varepsilon_m = \varepsilon_1 + \ln\frac{1 + \delta' e^{\varepsilon_1}}{1 + \delta'}
\end{equation}
has exactly one solution $\varepsilon_1 \ge 0$ for every $\varepsilon_m \ge 0$. It is given by Eqn.~\eqref{eqn:penalty} and satisfies $\varepsilon_m/2 \le \varepsilon_1 \le \varepsilon_m$.
\end{lemma}
\begin{proof}
With $x = e^{\varepsilon_1}$, Eqn.~\eqref{eqn:eps1-implicit} reads $\delta' x^2 + x - (1 + \delta')e^{\varepsilon_m} = 0$. The left side increases for $x \ge 0$, is at most $0$ at $x = 1$, and is unbounded, so there is exactly one root $x \ge 1$, the positive root of the quadratic, which is Eqn.~\eqref{eqn:penalty}.
For $\varepsilon_1 \ge 0$, $1 \le \frac{1 + \delta' e^{\varepsilon_1}}{1 + \delta'} \le e^{\varepsilon_1}$, so Eqn.~\eqref{eqn:eps1-implicit} gives $\varepsilon_1 \le \varepsilon_m \le 2\varepsilon_1$.
\end{proof}

\begin{proof}[Proof of Lemma~\ref{lem:scoring}]
Fix the random choices of the value-oblivious computations. They are the same on all databases of $\poss{D}$, so it suffices to prove the two bounds for fixed choices and to take the expectation over them.
Write $\mathrm{score}(\mathcal{A})$ for the total score of a set $\mathcal{A}$ of masks, $a=\mathrm{score}(\certmasks)=Z_U>0$, and $b=\mathrm{score}(\candmasks)$. By Def.~\ref{def:base}, $b = \delta' e^{\varepsilon_1} a$ if $\candmasks \ne \emptyset$, and $b = 0$ otherwise.
For a database $D' \in \poss{D}$, let $x_{D'}$ be the total score of the class candidates that are not certified on $D'$. The masks of $\certmasks$ are certified on $D'$, so the normalizing constant of Eqn.~\eqref{eqn:exp} on $D'$ is
\[
Z_{D'} = a + (b - x_{D'}) + e^{-\varepsilon_1} x_{D'},
\]
and $a + e^{-\varepsilon_1} b \le Z_{D'} \le a + b$, because $0 \le x_{D'} \le b$.

\emph{Failure probability.}
Only class candidates can be uncertified on $D$, so the probability $\delta_D$ of releasing a mask that is not certified on $D$ is
\begin{equation}\label{eqn:failbound}
\delta_D = \frac{e^{-\varepsilon_1} x_D}{a + b - (1 - e^{-\varepsilon_1})\, x_D}
\;\le\; \frac{e^{-\varepsilon_1}\, b}{a + e^{-\varepsilon_1}\, b} \;\le\; \delta .
\end{equation}
The numerator increases and the denominator decreases with $x_D \in [0, b]$, which gives the first inequality. If $b = 0$, the middle term is $0$. Otherwise, it equals $\frac{\delta' a}{a + \delta' a} = \frac{\delta'}{1 + \delta'} = \delta$.

\emph{Masking privacy.}
Let $D \sim_{c^*} D'$. Then $D'$ agrees with $D$ outside $\mathcal{Z}^{+}$, so $\certmasks$, $\candmasks$, $\mult$, and the scores are the same on $D$ and $D'$. A mask outside $\certmasks\cup\candmasks$ has probability $0$ on both databases. If $b = 0$, both databases have the output distribution $\mathrm{score}(M)/a$ on $\certmasks$, and Eqn.~\eqref{eqn:masking-privacy} holds with $\varepsilon_m = 0$. Otherwise, for $M \in \certmasks\cup\candmasks$,
\begin{align*}
\frac{\Pr[\mathbb{M}(D, c^*) = M]}{\Pr[\mathbb{M}(D', c^*) = M]}
&= e^{\,\varepsilon_1 (u_D(M) - u_{D'}(M))} \cdot \frac{Z_{D'}}{Z_D}\\
&\le e^{\varepsilon_1} \cdot \frac{a + b}{a + e^{-\varepsilon_1} b}
= e^{\varepsilon_1} \cdot \frac{1 + \delta' e^{\varepsilon_1}}{1 + \delta'}\\
&= e^{\varepsilon_m},
\end{align*}
where the last step is Eqn.~\eqref{eqn:eps1-implicit} (Lemma~\ref{lem:eps1}).
\end{proof}

\noindent\textbf{The constants are the largest possible.}
Let the class candidates have the total score $c\,Z_U$, and let the penalty be $\varepsilon_1$. If all class candidates are uncertified on $D$, the failure probability is $c\,e^{-\varepsilon_1}/(1+c\,e^{-\varepsilon_1})$, which is at most $\delta$ iff $c\le\delta'e^{\varepsilon_1}$. Def.~\ref{def:base} uses the largest such $c$. With this $c$, the bound on the ratio in the proof above is $e^{\varepsilon_1}\frac{1+\delta'e^{\varepsilon_1}}{1+\delta'}$, which increases with $\varepsilon_1$ and equals $e^{\varepsilon_m}$ exactly for the $\varepsilon_1$ of Eqn.~\eqref{eqn:penalty}.

\subsection{Proofs of Validity and of the Adaptation Bound}\label{app:proofs-expgum}

\begin{proof}[Proof of Thm.~\ref{thm:exp-guarantees}]
We verify the conditions of Lemma~\ref{lem:scoring} for both mechanisms.

\emph{\expalg{}.} $\allmasks = 2^{\mathcal{Z}}$ and the tight bound $\Lt$ are computed from $\mathcal{H}^{c^*}_{\max}$ (Lemma~\ref{lem:robust}), which is the same for $D$ and all databases of $\poss{D}$ (Lemma~\ref{prop:zone}), and $L_0$ depends only on $P$ and $\alpha_L$. Hence, $\certmasks = \{M : \Lt(M) \le L_0\}$ is computed value-obliviously, and each of its masks is universally certified by Lemma~\ref{lem:robust}. $\Mdet$ is blocking on $\mathcal{H}^{c^*}_{\max}$, so $\Lt(\Mdet) \le \mathcal{L}_{\max}(\Mdet) = 0$ and $\Mdet \in \certmasks$.
The sampled databases are computed from cells outside $\mathcal{Z}^{+}$ and from random choices that do not depend on the cells of $\mathcal{Z}^{+}$ (Alg.~\ref{alg:sample}), so $\candmasks$ and $\mult$ (Alg.~\ref{alg:classcand}) are computed value-obliviously. Line~\ref{ln:exp-sample} of Alg.~\ref{alg:exponential} samples by Eqn.~\eqref{eqn:exp}.

\emph{\gumalg{}.} The priority values, the one-pass order, its prefixes, and $\Mdet$ are computed from $\mathcal{H}^{c^*}_{\max}$, so $\allmasks$ is the same for $D$ and all databases of $\poss{D}$, and so is $\certmasks = \{M \in \allmasks : \mathcal{L}_{\max}(M) \le L_0\}$. Every mask of $\certmasks$ is universally certified by Lemma~\ref{lem:sampled}, and $\Mdet \in \certmasks$, because $\mathcal{L}_{\max}(\Mdet) = 0$. $\candmasks$ and $\mult$ are computed as for \expalg{}.
For a mask $M$ that is universally certified or a class candidate, let $p_M = \mathrm{score}(M)\, e^{\varepsilon_1 u_D(M)}>0$ be its unnormalized probability in Eqn.~\eqref{eqn:exp}. For independent $G_M \sim \mathrm{Gumbel}(0, 1)$,
\[
\Pr\big[\arg\max\nolimits_{M'} (\ln p_{M'} + G_{M'}) = M\big] = p_M \Big/ \textstyle\sum_{M'} p_{M'}
\]
(Gumbel-max trick~\cite{durfee2019practical}), so \gumalg{} samples by Eqn.~\eqref{eqn:exp}. It computes $\ln p_M$ relative to the smallest mask of $\certmasks$, so no score underflows.

Lemma~\ref{lem:scoring} gives $\varepsilon_m$-masking privacy and the failure bound for both mechanisms.
\end{proof}

\begin{proof}[Proof of Thm.~\ref{cor:ceiling}]
Let $D\sim_{c^*}D'$, and let $\mathcal{A}$ be the set of masks that are not certified on $D'$. By Eqn.~\eqref{eqn:masking-privacy}, applied to each mask of $\mathcal{A}$, $\Pr[\mathbb{M}(D, c^*) \in \mathcal{A}] \le e^{\varepsilon_m}\Pr[\mathbb{M}(D', c^*) \in \mathcal{A}] \le e^{\varepsilon_m}\delta$, since $\mathbb{M}$ releases on $D'$ a mask that is not certified on $D'$ with probability at most $\delta$. The proof uses no property of certification.
\end{proof}

\noindent\textbf{Consequence for $\varepsilon_m=0$ and $\delta=0$.}\label{app:consequences}
Let $\mathbb{M}$ be as in Thm.~\ref{cor:ceiling} with $\varepsilon_m=0$ and $\delta=0$, and let $D$ have a neighbor $D^*$. Then every mask that $\mathbb{M}$ releases on $D$ is certified on every database $D_1\in\poss{D}$. Indeed, with $\varepsilon_m=0$, $\mathbb{M}$ has the same output distribution on any two neighbors. If $D_1[c^*]\neq D[c^*]$, then $D_1$ is a neighbor of $D$. Otherwise, $D_1[c^*]=D[c^*]\neq D^*[c^*]$ and $\poss{D_1}=\poss{D}$ (Lemma~\ref{prop:zone}), so $D_1$ and $D$ are both neighbors of $D^*$. In both cases, $\mathbb{M}$ has the same output distribution on $D_1$ as on $D$, and with $\delta=0$, every mask that it releases on $D_1$ is certified on $D_1$. Hence, the size of the smallest mask that is certified on $D$ and on a set of further databases of $\poss{D}$ bounds from below the size of every mask that such a mechanism releases on $D$ (Exp.~2).

\subsection{Implementation}\label{app:implementation}

All algorithms are implemented as in Alg.~\ref{alg:exponential} and Algs.~\ref{alg:compute-leakage} to~\ref{alg:robust}, with the following details.

\noindent\textbf{Hypergraphs.} A hypergraph is constructed by expanding a frontier from $c^*$. Starting with the frontier $\{c^*\}$, the RDRs are instantiated that have a frontier cell as a dependency cell, and the other cells of these instantiations are added to the frontier, until the frontier is empty; this yields the instantiations that reach $c^*$ (Def.~\ref{def:max-hypergraph}). 
For $\mathcal{H}^{c^*}_{\max}$, the predicates on cells of $\Omega$ are treated as satisfied. An RDR is instantiated on the tuple $t$ of the request from one hash index per RDR, which maps the values of its tail attributes to the number of tuples that can serve as a partner; no tuple other than $t$ is scanned at request time. RDRs with the same head that read the same cells of $t$ yield one hyperedge with the largest of their weights. In $\mathcal{H}^{c^*}_{\max}$, this also merges conditional RDRs that differ only in their constant. These RDRs conflict, so the merged hypergraph still contains the dependency hypergraph of every database of $\poss{D}$, with weights that are no smaller, and the noisy-OR bound does not decrease when weights are raised.

\noindent\textbf{Noisy-OR bounds.} \textsc{NoisyOR} returns $1$ if exact hyperedges alone infer $c^*$, and $0$ if the mask is blocking, without enumerating derivations. If the enumeration exceeds a budget of $5{,}000$ partial derivations, it returns the bound $U$ of Lemma~\ref{lem:recursive}. The value on a database is capped by the certification bound $\Lb(M)$, so that a universally certified mask is always treated as certified. Both values bound the dependency leakage from above.

\noindent\textbf{Offline and online phases.} \expalg{} computes and stores $\Lt(M)$ for all $2^z$ masks of a target attribute offline. \gumalg{} computes and stores $\Mdet$ for each target attribute offline, 
and it computes the priority values ($2z$ noisy-OR bounds on $\mathcal{H}^{c^*}_{\max}$) and the bounds of its $z+2$ masks at request time. The draws of \textsc{SampleDatabases} are seeded by the identifier of $t$ and the attribute of $c^*$, so they are the same on all databases of $\poss{D}$.

\providecommand{\FloatBarrier}{}
\section{Evaluation: Details and Results for All Seven Datasets (Section~\ref{sec:evaluation})}\label{app:eval}

This appendix follows Sec.~\ref{sec:evaluation}: the setting (App.~\ref{app:setup}) and then one subsection per experiment (Apps.~\ref{app:pareto} to~\ref{app:sigma}), each with the figures and tables for \emph{all seven datasets}, except App.~\ref{app:sigma}, which uses three datasets of Sec.~\ref{sec:evaluation}. App.~\ref{app:catalog} lists every RDR of every table with its weight.

\subsection{Setting}\label{app:setup}

\textbf{Datasets.}
Table~\ref{tab:app-datasets} describes the seven datasets. According to the documentation of their R packages, HealthIns is an extract of the Medical Expenditure Panel Survey of 1996, PoliceShootings is the database of fatal police shootings of the Washington Post (2015 to 2021), GSSvocab (1978 to 2016) and GSS7402 (women, 1974 to 2002) are extracts of the US General Social Survey, Comics describes the characters of Marvel and DC comics, VietNamH is an extract of the Vietnam Living Standards Survey of 1997, and Ohlsson lists the motorcycle insurance policies of the Swedish insurer Wasa (1994 to 1998).
We use the files of the Rdatasets collection~\cite{rdatasets} unchanged except for one rule that is applied to every table: columns with more than half of the values distinct, columns with more than half of the values missing, and constant columns are removed. No value and no tuple is edited. A tuple describes one person, household, character, or insurance policy, the unit to which a deletion request applies, so the deletion scope is the tuple; the domain of an attribute is its active domain.

\begin{table*}[!t]
\centering
\caption{The seven datasets. Zone: average size of the inference zone of a request; $|V|$, $|E_{\max}|$, $|E_D|$: cells of the hypergraph of a request and hyperedges of its maximum and of its dependency hypergraph (averages); $|\Mdet|$: average number of auxiliary cells that \minalg{} deletes; density: hyperedges per cell of the dependency hypergraph of a request. The last column lists the baseline prior $P$ of every attribute.}\label{tab:app-datasets}
\footnotesize
\begin{tabular}{llrrrrrrrrrp{0.31\linewidth}}
\toprule
Dataset & R package & Cells (k) & Attr. & $|\Sigma|$ & Zone & $|V|$ & $|E_{\max}|$ & $|E_D|$ & $|\Mdet|$ & Density & Baseline $P$ per attribute (* = target attribute of the workload) \\
\midrule
HealthIns & AER & 8.8 & 11 & 41 & 9.0 & 10.0 & 32.0 & 20.6 & 4.5 & 2.1 & health 0.93, age 0.04, limit 0.87, gender 0.54*, insurance 0.81, married 0.63, selfemp 0.88, family 0.28*, region 0.36*, ethnicity 0.84, education 0.51 \\
PoliceShootings & crimedatasets & 6.4 & 12 & 38 & 9.0 & 10.0 & 34.0 & 12.9 & 7.0 & 1.3 & date 0.00, manner\_of\_death 0.95, armed 0.61, age 0.04, gender 0.96, race 0.52*, city 0.02, state 0.16*, signs\_of\_mental\_illness 0.78, threat\_level 0.66, flee 0.66, body\_camera 0.87 \\
GSSvocab & carData & 29 & 8 & 103 & 7.0 & 8.0 & 52.0 & 33.8 & 6.1 & 4.2 & year 0.07*, gender 0.57*, nativeBorn 0.91, ageGroup 0.25*, educGroup 0.30*, vocab 0.23*, age 0.02, educ 0.30* \\
Comics & openintro & 22 & 8 & 59 & 7.0 & 8.0 & 47.0 & 31.6 & 6.0 & 3.9 & id 0.50*, align 0.49*, hair 0.33*, gender 0.74, alive 0.77, appearances 0.27*, first\_appear 0.00, publisher 0.71 \\
GSS7402 & AER & 9 & 9 & 21 & 6.1 & 7.1 & 14.9 & 10.8 & 3.9 & 1.3 & kids 0.27*, age 0.03, education 0.35, year 0.19*, siblings 0.19*, ethnicity 0.81, city16 0.59*, lowincome16 0.80, immigrant 0.90 \\
VietNamH & Ecdat & 6 & 9 & 46 & 8.0 & 9.0 & 44.0 & 32.2 & 8.0 & 3.6 & sex 0.74, age 0.04, educyr 0.19*, farm 0.59*, urban 0.72, hhsize 0.24*, lnmed 0.18*, lnexp12m 0.04, commune 0.01 \\
Ohlsson & insuranceData & 65 & 9 & 47 & 8.0 & 9.0 & 41.0 & 15.5 & 4.3 & 1.7 & agarald 0.03, kon 0.85, zon 0.39, mcklass 0.30*, fordald 0.06*, bonuskl 0.28*, duration 0.14*, antskad 0.99, skadkost 0.99 \\
\bottomrule
\end{tabular}

\end{table*}

\textbf{Weighted RDRs.}\label{appendix:weights}
RDR discovery, the weights, and the baseline priors use only the tuples that are not selected for deletion. They therefore do not depend on a deleted value, as Sec.~\ref{sec:guarantee} requires of the baseline prior, and an adversary can compute them from the release.
RDR discovery enumerates the rules $X \to A$ with $|X| \le 2$ and the conditional rules $(B = b,\ X \to A)$ with $|X| = 1$ (Sec.~\ref{sec:evaluation}); every attribute is considered as head, so each inference direction is a rule of its own.
A rule predicts $t[A]$ as the most frequent value of $A$ among the other tuples that agree with $t$ on $X$ and, for a conditional rule, have $B=b$. Let $n$ be the number of tuples for which such a tuple exists (the \emph{support}); the other tuples are not counted. $p_1$ is the share of the $n$ tuples whose prediction is correct, where a tie between $k$ most frequent values counts $1/k$, and $p_0$ is the average, over the $n$ tuples, of the relative frequency of the predicted value in the column $A$, i.e., the accuracy of the same predictions if $X$ carried no information. 
The weight is the gain of this prediction beyond chance,
\begin{equation}
\label{eqn:accuracy}
w=\max\Big(0,\ \frac{p_1-p_0}{1-p_0}\Big),
\end{equation}
computed as $w = (\overline{p}_1 - \underline{p}_0)/(1 - \underline{p}_0)$, where $\overline{p}_1$ and $\underline{p}_0$ are the upper and the lower 95\% Wilson bound~\cite{Wilson1927} for $n$ trials, so that the weight errs upward (Sec.~\ref{sec:guarantee}); $w = 1$ if every prediction is correct.
It is the weight of the inference model (Sec.~\ref{sec:preliminaries}): an instantiation that is informative with probability $w$, and otherwise correct only by chance, is correct with probability $w+(1-w)\,p_0=p_1$. As $p_0$ is at most the baseline prior $P$ of $A$, $P+(1-P)\,w\ge p_1$, i.e., the reference adversary of Sec.~\ref{sec:adversary} is at least as accurate as the rule.
A rule is kept if $n \ge \max(30,\ 0.1\%\text{ of the tuples})$ and $\underline{p}_1 > \overline{p}_0$. A rule with two attributes in $X$ must also be significantly more accurate than each of its one-attribute rules, $\underline{p}_1$ above the upper Wilson bound of their accuracy, and is not considered if one of them is exact. A conditional rule $(B = b,\ X \to A)$, for a value $b$ that at least $\max(30,\ 0.1\%)$ tuples have, must pass the same test against the rules that it refines: $X \to A$ and $X \cup \{B\} \to A$ without the condition, and the rule that predicts $A$ from $B = b$ alone. A rule for which no tuple is counted has $n=0$ and is dropped.
The baseline prior $P$ of an attribute is the upper 95\% Wilson bound of the relative frequency of its most frequent value; the target attributes are the heads of unconditional rules with $0.05\le P<0.6$.
The weight is $g_3$~\cite{Huhtala1999,KivinenMannila1995} corrected for chance. The accuracy $p_1$ is $g_3$ computed leave-one-out over the tuples that share $X$ with another tuple, and $(p_1-p_0)/(1-p_0)$ is Cohen's $\kappa$~\cite{Cohen1960} between the predicted and the actual values, with $p_1$ as their observed agreement and $p_0$ as the agreement expected by chance.

Table~\ref{tab:app-rdrs} summarizes the discovered RDRs, and App.~\ref{app:catalog} lists them.

\begin{table*}[!t]
\centering
\caption{Discovered RDRs. Heads: attributes that are the head of an RDR; $w$: weight; support: median number of tuples for which a rule makes a prediction.}\label{tab:app-rdrs}
\footnotesize
\begin{tabular}{lrrrrrrrr}
\toprule
Dataset & $|\Sigma|$ & Heads & min $w$ & med.\ $w$ & max $w$ & $w{=}1$ & $w{<}0.1$ & support \\
\midrule
HealthIns & 41 & 5 & 0.02 & 0.30 & 0.97 & 0 & 10 & 3369 \\
PoliceShootings & 38 & 9 & 0.01 & 0.30 & 1.00 & 2 & 8 & 846 \\
GSSvocab & 103 & 7 & 0.01 & 0.22 & 1.00 & 2 & 29 & 2537 \\
Comics & 59 & 8 & 0.00 & 0.19 & 1.00 & 1 & 19 & 13132 \\
GSS7402 & 21 & 5 & 0.02 & 0.10 & 0.35 & 0 & 10 & 9120 \\
VietNamH & 46 & 9 & 0.01 & 0.14 & 1.00 & 3 & 21 & 4967 \\
Ohlsson & 47 & 7 & 0.01 & 0.11 & 1.00 & 1 & 23 & 8256 \\
\bottomrule
\end{tabular}

\end{table*}

\textbf{Workload, parameters and metrics.}
The workload, the algorithms and the metrics are those of Sec.~\ref{sec:evaluation}: 100 requests per table with a fixed seed; $\delta = 5\%$, $\varepsilon_m = 0$, $K = 8$ and $\lambda=20$ unless a parameter is varied; $\alpha \in \{1, 1.01, 1.02, 1.05, 1.1, 1.15, 1.2, 1.25, 1.3, 1.4, 1.5, 1.6\}$.
All reductions, no-reduction shares (the share of requests for which the released mask has as many cells as $\Mdet$) and failure probabilities (the probability that the released mask is uncertified) are exact expectations over the output distribution of a mechanism; a difference between two reductions is stated in percentage points (pp). Times are averages over the 100 requests, measured by executing the algorithms from scratch for every request on an Apple MacBook Pro with an M4 processor (12-core CPU) and 24 GB of memory.

\textbf{Leakage computation.} The enumeration of the minimal derivations exceeds its budget of 5{,}000 partial derivations in at most \evFbShareMax\% of the noisy-OR computations of a table; this occurs on \evFbTables{} and never on \evFbNone{}. The bound of Lemma~\ref{lem:recursive} is then used (App.~\ref{app:implementation}).

\FloatBarrier
\subsection{Exp.~1: Deletion Savings against the Bound}\label{app:pareto}

Fig.~\ref{fig:pareto} of the paper shows all seven datasets; Table~\ref{tab:app-pareto} gives the numbers.
At $\alpha = 1$, \expalg{} and \gumalg{} delete what \minalg{} deletes.
\expalg{} reaches \evParExpALo\% to \evParExpAHi\% at $\alpha = 1.1$, \evParExpBLo\% to \evParExpBHi\% at $\alpha = 1.25$ and \evParExpCLo\% to \evParExpCHi\% at $\alpha = 1.6$; \gumalg{} \evParGumALo\% to \evParGumAHi\%, \evParGumBLo\% to \evParGumBHi\% and \evParGumCLo\% to \evParGumCHi\%.
Table~\ref{tab:app-mechs} repeats Table~\ref{tab:mechs} for all seven datasets with mask reductions. On average over $\alpha \ge 1.1$, \gumalg{} avoids between \evGumLossMin\% (\evGumLossMinName{}) and \evGumLossMax\% (\evGumLossMaxName{}) fewer deletions than \expalg{}, \evGumLossMean\% on average over the datasets.

\begin{table*}[!t]
\centering
\caption{Mask reduction (\%) of \expalg{} / \gumalg{} for six values of $\alpha$ ($\varepsilon_m = 0$, $\delta = 0$), and the mask of \allalg{} in percent of \minalg{}'s mask.}\label{tab:app-pareto}
\footnotesize
\begin{tabular}{@{}lrrrrrrr@{}}
\toprule
Dataset & $\alpha = 1$ & $\alpha = 1.05$ & $\alpha = 1.1$ & $\alpha = 1.25$ & $\alpha = 1.4$ & $\alpha = 1.6$ & \allalg{} \\
\midrule
HealthIns & 0 / 0 & 12 / 0 & 19 / 0 & 46 / 46 & 53 / 46 & 53 / 46 & 199 \\
PoliceShootings & 0 / 0 & 29 / 29 & 36 / 36 & 57 / 50 & 57 / 57 & 64 / 57 & 129 \\
GSSvocab & 0 / 0 & 9 / 0 & 27 / 21 & 33 / 27 & 42 / 31 & 44 / 38 & 115 \\
Comics & 0 / 0 & 46 / 46 & 55 / 55 & 65 / 65 & 65 / 65 & 73 / 65 & 117 \\
GSS7402 & 0 / 0 & 23 / 17 & 30 / 25 & 56 / 51 & 71 / 71 & 76 / 76 & 157 \\
VietNamH & 0 / 0 & 29 / 26 & 39 / 33 & 61 / 58 & 70 / 64 & 73 / 73 & 100 \\
Ohlsson & 0 / 0 & 26 / 26 & 31 / 26 & 49 / 33 & 54 / 38 & 60 / 54 & 187 \\
\bottomrule
\end{tabular}

\end{table*}

\begin{table*}[!t]
\centering
\caption{\expalg{} (E) and \gumalg{} (G) on all seven datasets ($\varepsilon_m = 0$, $\delta = 0$); columns as in Table~\ref{tab:mechs}.}\label{tab:app-mechs}
\footnotesize
\setlength{\tabcolsep}{2.8pt}
\begin{tabular}{@{}lrrrrrrrrrrrrrrrrrrr@{}}
\toprule
 & \multicolumn{2}{c}{Hypergraph} & \multicolumn{8}{c}{Mask reduction MR (\%)} & \multicolumn{5}{c}{Time per request (ms)} & Offline & \multicolumn{3}{c}{Memory (KB)} \\
\cmidrule(lr){2-3}\cmidrule(lr){4-11}\cmidrule(lr){12-16}\cmidrule(lr){17-17}\cmidrule(l){18-20}
 & & & \multicolumn{2}{c}{$\alpha = 1.1$} & \multicolumn{4}{c}{$\alpha = 1.25$} & \multicolumn{2}{c}{$\alpha = 1.6$} & \multicolumn{3}{c}{$\delta = 0$} & \multicolumn{2}{c}{$\delta = 5\%$} & (s) & & & \\
\cmidrule(lr){4-5}\cmidrule(lr){6-9}\cmidrule(lr){10-11}\cmidrule(lr){12-14}\cmidrule(lr){15-16}
Dataset & $|V|$ & $|E|$ & E & G & E & G & LB & VA & E & G & Min & E & G & E & G & E & Min & E & G \\
\midrule
HealthIns & 10 & 32 & 18.6 & 0.0 & 45.6 & 45.6 & 69.2 & 81.6 & 53.1 & 45.6 & 8.1 & 6.1 & 8.1 & 6.4 & 10.6 & 0.9 & 426 & 69.6 & 448 \\
PoliceShootings & 10 & 34 & 35.6 & 35.6 & 57.1 & 49.9 & 59.7 & 80.3 & 64.1 & 57.1 & 8.4 & 6.4 & 9.5 & 6.8 & 13.1 & 1.0 & 422 & 67.1 & 496 \\
GSSvocab & 8 & 52 & 27.2 & 21.4 & 32.9 & 27.2 & 36.8 & 46.0 & 44.2 & 38.5 & 8.2 & 9.7 & 33.7 & 10.5 & 42.5 & 10.6 & 516 & 151 & 788 \\
Comics & 8 & 47 & 54.7 & 54.7 & 65.5 & 65.5 & 66.8 & 73.2 & 72.7 & 65.5 & 6.3 & 6.6 & 14.0 & 7.3 & 20.4 & 1.6 & 450 & 85.8 & 527 \\
GSS7402 & 7 & 15 & 29.7 & 24.6 & 56.2 & 51.0 & 66.9 & 68.5 & 75.6 & 75.6 & 4.4 & 3.4 & 4.4 & 3.5 & 5.5 & 0.1 & 394 & 28.8 & 409 \\
VietNamH & 9 & 44 & 39.4 & 32.6 & 61.0 & 57.9 & 63.4 & 66.4 & 73.1 & 73.1 & 7.0 & 5.8 & 21.5 & 6.2 & 31.2 & 2.2 & 432 & 64.8 & 647 \\
Ohlsson & 9 & 41 & 30.7 & 26.0 & 49.4 & 32.6 & 64.4 & 67.7 & 60.0 & 53.6 & 8.2 & 7.1 & 10.2 & 7.3 & 11.5 & 1.2 & 439 & 75.7 & 457 \\
\bottomrule
\end{tabular}

\end{table*}

\textbf{Target attributes.} With $\varepsilon_m = 0$ and $\delta = 0$, the mask does not depend on the hidden values. In our datasets, the mask of \expalg{} and of \gumalg{} is the same for every request on a target attribute; it is computed once per attribute, and a request is answered by a lookup. 
Table~\ref{tab:app-by-attribute} lists, for each of the \evTgtN{} target attributes, its baseline prior and the number of auxiliary cells that \minalg{}, \expalg{} and \gumalg{} delete. At $\alpha = 1.25$, \expalg{} deletes fewer cells than \minalg{} for \evTgtSavedN{} attributes and no auxiliary cell at all for \evTgtNoneN{}; the median saving is \evTgtSaveMedian\%. The savings do not stem from the attributes with a high baseline prior: weighted by the requests, the saving is \evTgtSaveLowP\% for the \evTgtLowPN{} attributes with $P < 0.3$ and \evTgtSaveHighP\% for the others.

\begin{table*}[!t]
\centering
\caption{Auxiliary cells deleted per target attribute ($\varepsilon_m = 0$, $\delta = 0$): baseline prior $P$, size of \minalg{}'s mask, and size of the mask of \expalg{} and of \gumalg{} for three values of $\alpha$.}\label{tab:app-by-attribute}
\footnotesize
\setlength{\tabcolsep}{5pt}
\begin{tabular}{@{}llrrrrrrrr@{}}
\toprule
 & & & & \multicolumn{3}{c}{\expalg{}} & \multicolumn{3}{c}{\gumalg{}} \\
\cmidrule(lr){5-7}\cmidrule(l){8-10}
Dataset & Target attribute & $P$ & $|\Mdet|$ & 1.1 & 1.25 & 1.6 & 1.1 & 1.25 & 1.6 \\
\midrule
HealthIns & family & 0.28 & 5 & 5 & 5 & 4 & 5 & 5 & 5 \\
 & region & 0.36 & 3 & 3 & 2 & 2 & 3 & 2 & 2 \\
 & gender & 0.54 & 6 & 3 & 0 & 0 & 6 & 0 & 0 \\
PoliceShootings & state & 0.16 & 7 & 4 & 3 & 2 & 4 & 3 & 3 \\
 & race & 0.52 & 7 & 5 & 3 & 3 & 5 & 4 & 3 \\
GSSvocab & year & 0.07 & 6 & 5 & 5 & 4 & 6 & 6 & 4 \\
 & vocab & 0.23 & 6 & 5 & 4 & 4 & 6 & 5 & 5 \\
 & ageGroup & 0.25 & 6 & 5 & 5 & 4 & 5 & 5 & 4 \\
 & educ & 0.30 & 6 & 5 & 5 & 4 & 5 & 5 & 4 \\
 & educGroup & 0.30 & 6 & 5 & 4 & 3 & 5 & 4 & 4 \\
 & gender & 0.57 & 7 & 0 & 0 & 0 & 0 & 0 & 0 \\
Comics & appearances & 0.27 & 6 & 1 & 1 & 1 & 1 & 1 & 1 \\
 & hair & 0.33 & 6 & 1 & 0 & 0 & 1 & 0 & 0 \\
 & align & 0.49 & 6 & 5 & 4 & 3 & 5 & 4 & 4 \\
 & id & 0.50 & 6 & 5 & 4 & 3 & 5 & 4 & 4 \\
GSS7402 & siblings & 0.19 & 1 & 1 & 0 & 0 & 1 & 0 & 0 \\
 & year & 0.19 & 3 & 3 & 3 & 3 & 3 & 3 & 3 \\
 & kids & 0.27 & 6 & 3 & 2 & 1 & 4 & 3 & 1 \\
 & city16 & 0.59 & 6 & 4 & 2 & 0 & 4 & 2 & 0 \\
VietNamH & lnmed & 0.18 & 8 & 1 & 1 & 1 & 1 & 1 & 1 \\
 & educyr & 0.19 & 8 & 6 & 4 & 3 & 6 & 4 & 3 \\
 & hhsize & 0.24 & 8 & 6 & 2 & 1 & 8 & 2 & 1 \\
 & farm & 0.59 & 8 & 7 & 6 & 4 & 7 & 7 & 4 \\
Ohlsson & fordald & 0.06 & 4 & 4 & 3 & 2 & 4 & 4 & 2 \\
 & duration & 0.14 & 4 & 1 & 0 & 0 & 1 & 0 & 0 \\
 & bonuskl & 0.28 & 5 & 4 & 3 & 3 & 4 & 4 & 4 \\
 & mcklass & 0.30 & 4 & 3 & 3 & 2 & 4 & 4 & 2 \\
\bottomrule
\end{tabular}

\end{table*}

\textbf{Variation over the requests.} Every figure of the paper and of this appendix shows, as a shaded band around each curve, the 95\% bootstrap interval of the plotted value (2{,}000 resamples of the requests of a table, the same resamples for every setting of a table). Table~\ref{tab:app-intervals} gives the intervals of the mask reductions of Table~\ref{tab:app-mechs}. The half-width is at most \evCiMax\,pp on \evCiMaxName{} and at most \evCiRestMax\,pp on the other datasets. The intervals describe the variation between requests, whose target attributes differ; for a given request, the mask reduction is computed exactly from the output distribution of the mechanism. All comparisons in Sec.~\ref{sec:evaluation} are between mechanisms or settings on the same requests. The interval of such a difference is therefore much narrower than the bands of the two curves, which can overlap although one curve lies above the other on almost every resample; Table~\ref{tab:app-paired} gives the differences on which Sec.~\ref{sec:evaluation} relies, with their intervals.

\begin{table*}[!t]
\centering
\caption{Mask reduction (\%) with its 95\% bootstrap interval over the requests ($\varepsilon_m = 0$, $\delta = 0$).}\label{tab:app-intervals}
\footnotesize
\setlength{\tabcolsep}{6pt}
\begin{tabular}{@{}lrrrrrr@{}}
\toprule
 & \multicolumn{2}{c}{$\alpha = 1.1$} & \multicolumn{2}{c}{$\alpha = 1.25$} & \multicolumn{2}{c}{$\alpha = 1.6$} \\
\cmidrule(lr){2-3}\cmidrule(lr){4-5}\cmidrule(l){6-7}
Dataset & \expalg{} & \gumalg{} & \expalg{} & \gumalg{} & \expalg{} & \gumalg{} \\
\midrule
HealthIns & 19 [13, 24] & 0 [0, 0] & 46 [36, 55] & 46 [36, 55] & 53 [45, 61] & 46 [36, 55] \\
PoliceShootings & 36 [34, 37] & 36 [34, 37] & 57 [57, 57] & 50 [48, 51] & 64 [63, 66] & 57 [57, 57] \\
GSSvocab & 27 [22, 34] & 21 [16, 28] & 33 [28, 39] & 27 [22, 33] & 44 [40, 49] & 38 [34, 44] \\
Comics & 55 [48, 61] & 55 [48, 61] & 65 [60, 71] & 65 [60, 71] & 73 [69, 77] & 65 [60, 71] \\
GSS7402 & 30 [26, 33] & 25 [22, 27] & 56 [51, 61] & 51 [46, 55] & 76 [68, 82] & 76 [68, 82] \\
VietNamH & 39 [33, 45] & 33 [26, 39] & 61 [56, 66] & 58 [52, 63] & 73 [70, 76] & 73 [70, 76] \\
Ohlsson & 31 [26, 36] & 26 [20, 32] & 49 [43, 55] & 33 [25, 40] & 60 [55, 65] & 54 [48, 60] \\
\bottomrule
\end{tabular}

\end{table*}

\begin{table*}[!t]
\centering
\caption{Differences in mask reduction (pp) on the same requests, averaged over $\alpha \ge 1.1$, with their 95\% bootstrap intervals ($\varepsilon_m = 0$): value-adapted mask against \expalg{} (the price of masking privacy), \expalg{} with $\delta = 5\%$ against $\delta = 0$, and \expalg{} against \gumalg{}.}\label{tab:app-paired}
\footnotesize
\setlength{\tabcolsep}{8pt}
\begin{tabular}{@{}lrrr@{}}
\toprule
Dataset & Price of masking privacy & $\delta = 5\%$ against $\delta = 0$ (\expalg{}) & \expalg{} against \gumalg{} \\
\midrule
HealthIns & 32.6 [26.8, 38.2] & 1.6 [1.4, 1.9] & 7.0 [6.1, 7.7] \\
PoliceShootings & 25.2 [23.5, 26.9] & 1.0 [0.9, 1.0] & 4.1 [4.1, 4.1] \\
GSSvocab & 13.2 [10.0, 16.2] & 0.8 [0.7, 1.0] & 6.5 [5.3, 7.7] \\
Comics & 13.7 [11.4, 16.3] & 0.8 [0.7, 0.9] & 1.0 [0.8, 1.3] \\
GSS7402 & 12.1 [8.1, 16.7] & 0.6 [0.4, 0.9] & 2.9 [1.9, 4.0] \\
VietNamH & 7.6 [5.8, 9.4] & 0.5 [0.4, 0.5] & 4.1 [3.1, 5.1] \\
Ohlsson & 25.8 [22.3, 29.4] & 1.3 [1.1, 1.5] & 11.5 [9.7, 13.5] \\
\bottomrule
\end{tabular}

\end{table*}

\FloatBarrier
\subsection{Exp.~2: The Price of Masking Privacy}\label{app:params}\label{app:budget}

\noindent\textbf{Per-table price.} For \expalg{}, on average over $\alpha\ge1.1$, the price of masking privacy is \evPriceHi\,pp on HealthIns (95\% interval of the difference on the same requests: \evPriceCiHiLo{} to \evPriceCiHiHi), \evPricePs\,pp on PoliceShootings (\evPriceCiPsLo{} to \evPriceCiPsHi), and \evPriceRestLo{} to \evPriceRestHi\,pp on the other five datasets.

Fig.~\ref{fig:app-price} repeats Fig.~\ref{fig:price}a--c for all seven datasets, and Table~\ref{tab:app-price} gives the averages over $\alpha \ge 1.1$.
Protecting the mask pattern costs \expalg{} between \evPriceSixMin{} and \evPriceSixMax\,pp against the value-adapted mask, \evPriceSixMean\,pp on average over the seven datasets.

\begin{figure*}[!t]
\centering
\includegraphics[width=\textwidth]{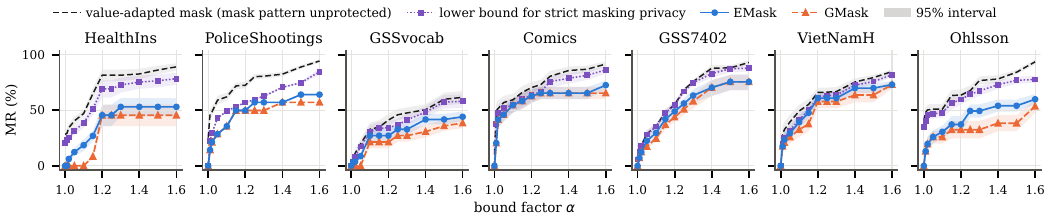}
\caption{Mask reduction of \expalg{} and \gumalg{} ($\varepsilon_m = 0$, $\delta = 0$), of the value-adapted mask, and of the lower bound for strict masking privacy, all seven datasets. Shaded: 95\% intervals over the requests.}\label{fig:app-price}
\end{figure*}

\textbf{The price is inherent.} By the consequence of Thm.~\ref{cor:ceiling} in App.~\ref{app:consequences}, a mechanism with $\varepsilon_m = 0$ and $\delta = 0$ that certifies its masks with the noisy-OR bound releases only masks that are certified on every database of $\poss{D}$. The size of the smallest mask that is certified on $D$ and on a set of further databases of $\poss{D}$ is therefore a lower bound on the size of every mask that such a mechanism can release on $D$, and the bound can only grow when databases are added to the set. Table~\ref{tab:app-optimality} uses the \evOptWorlds{} sampled databases of each request. It lists the mask reduction of \expalg{}, the reduction that the bound still admits, and the share of the requests on which the mask of \expalg{} has exactly the size of the bound, i.e., on which no such mechanism deletes less. Over the seven datasets, this share is \evOptShareA\% at $\alpha = 1.1$, \evOptShareB\% at $\alpha = 1.25$ and \evOptShareC\% at $\alpha = 1.6$; as the bound is computed from $9$ of the possible databases, the shares are lower bounds. With $4$, $8$ and $16$ sampled databases the share does not decrease on any table and at any $\alpha$. Table~\ref{tab:app-price} gives the same comparison in terms of the mask reduction, on average over $\alpha\ge1.1$: the column ``Open'' is the distance of \expalg{} to the lower bound, between \evOpenRestLo{} and \evOpenRestHi\,pp on five datasets and \evOpenSixMax\,pp on \evOpenSixMaxName.

\begin{table*}[!t]
\centering
\caption{\expalg{} ($\varepsilon_m = 0$, $\delta = 0$) against the lower bound for strict masking privacy and $\delta=0$ (Thm.~\ref{cor:ceiling}): mask reduction (\%) of \expalg{}, mask reduction that the bound admits, and share of the requests on which \expalg{} is at the bound.}\label{tab:app-optimality}
\footnotesize
\setlength{\tabcolsep}{5pt}
\begin{tabular}{@{}lrrrrrrrrr@{}}
\toprule
 & \multicolumn{3}{c}{$\alpha = 1.1$} & \multicolumn{3}{c}{$\alpha = 1.25$} & \multicolumn{3}{c}{$\alpha = 1.6$} \\
\cmidrule(lr){2-4}\cmidrule(lr){5-7}\cmidrule(l){8-10}
Dataset & \expalg{} & bound & at bound & \expalg{} & bound & at bound & \expalg{} & bound & at bound \\
\midrule
HealthIns & 18.6 & 38.5 & 43\% & 45.6 & 69.2 & 34\% & 53.1 & 78.5 & 34\% \\
PoliceShootings & 35.6 & 49.3 & 4\% & 57.1 & 59.7 & 82\% & 64.1 & 84.7 & 49\% \\
GSSvocab & 27.2 & 30.9 & 80\% & 32.9 & 36.8 & 78\% & 44.2 & 58.1 & 75\% \\
Comics & 54.7 & 54.7 & 100\% & 65.5 & 66.8 & 92\% & 72.7 & 86.5 & 28\% \\
GSS7402 & 29.7 & 35.4 & 78\% & 56.2 & 66.9 & 78\% & 75.6 & 87.9 & 75\% \\
VietNamH & 39.4 & 41.8 & 81\% & 61.0 & 63.4 & 81\% & 73.1 & 82.0 & 75\% \\
Ohlsson & 30.7 & 47.8 & 55\% & 49.4 & 64.4 & 55\% & 60.0 & 77.8 & 37\% \\
\bottomrule
\end{tabular}

\end{table*}

\begin{table*}[!t]
\centering
\caption{The price of masking privacy on all seven datasets: mask reduction (\%), averaged over $\alpha \ge 1.1$, of the value-adapted mask, of the lower bound for strict masking privacy, and of \expalg{} and \gumalg{} ($\varepsilon_m = 0$, $\delta = 0$). Price: value-adapted mask minus \expalg{}; Open: lower bound minus \expalg{} (pp).}\label{tab:app-price}\label{tab:price}
\footnotesize
\setlength{\tabcolsep}{6pt}
\begin{tabular}{@{}lrrrrrr@{}}
\toprule
Dataset & Value-adapted & Lower bound & \expalg{} & \gumalg{} & Price & Open \\
\midrule
HealthIns & 78.6 & 68.6 & 46.0 & 39.1 & 32.6 & 22.6 \\
PoliceShootings & 80.2 & 65.6 & 55.0 & 50.9 & 25.2 & 10.6 \\
GSSvocab & 48.6 & 43.9 & 35.4 & 28.9 & 13.2 & 8.5 \\
Comics & 78.3 & 72.5 & 64.6 & 63.6 & 13.7 & 8.0 \\
GSS7402 & 72.1 & 70.0 & 60.0 & 57.1 & 12.1 & 10.0 \\
VietNamH & 69.8 & 65.8 & 62.2 & 58.1 & 7.6 & 3.6 \\
Ohlsson & 73.6 & 66.7 & 47.8 & 36.3 & 25.8 & 18.9 \\
\bottomrule
\end{tabular}

\end{table*}

\FloatBarrier
\subsection{Exp.~3: Leakage Tolerance $L_0$ and the Cost of Bounding the Dependency Leakage}\label{app:bound}

For a target attribute with baseline prior $P$, the dependency factor $\alpha_L$ fixes the leakage tolerance $L_0 = (\alpha_L - 1)P/(1-P)$ (Eqn.~\eqref{eqn:L0-derivation}). Over the target attributes of the seven datasets, $L_0$ lies between \evBndLzeroALo{} and \evBndLzeroAHi{} at $\alpha_L = 1.1$, between \evBndLzeroBLo{} and \evBndLzeroBHi{} at $\alpha_L = 1.25$, and between \evBndLzeroCLo{} and \evBndLzeroCHi{} at $\alpha_L = 1.6$.
Table~\ref{tab:app-bound} lists the mask reduction of three masks for the twelve values of $\alpha_L$ of Exp.~1 ($\varepsilon_m = 0$).
The \emph{value-adapted} mask is the smallest mask whose noisy-OR bound on the actual database is at most $L_0$. No certified mask is smaller, so the share of \minalg{}'s deletions that it still needs, $100$ minus its reduction, is the cost of the bound on the dependency leakage alone: \evBndCostZeroLo\% to \evBndCostZeroHi\% at $L_0 = 0$, \evBndCostALo\% to \evBndCostAHi\% at $\alpha_L = 1.1$, \evBndCostBLo\% to \evBndCostBHi\% at $\alpha_L = 1.25$, and \evBndCostCLo\% to \evBndCostCHi\% at $\alpha_L = 1.6$.
The cost falls fastest for small thresholds: \evBndEarlyLo\% to \evBndEarlyHi\% of the reduction between $\alpha_L = 1$ and $\alpha_L = 1.6$ is reached at $\alpha_L = 1.1$.
At $L_0 = 0$ the value-adapted mask is already smaller than \minalg{}'s by \evBndVaZeroLo\% to \evBndVaZeroHi\%, because \minalg{} also blocks the dependencies that apply only for other values of the target cell and its zone.
The \emph{smallest universally certified} mask is the smallest mask that is certified on every database that the adversary considers possible, i.e., the mask on which \expalg{} concentrates for $\delta = 0$ (Sec.~\ref{subsec:three-steps}). The gap between the first two rows is the price of masking privacy at this $\alpha_L$ (Exp.~2 reports its average over $\alpha_L \ge 1.1$), and \expalg{} with $\delta = 5\%$ exceeds the second row by the class candidates that it releases (Exp.~8).

\noindent\textbf{Pooling rule.} The noisy-OR bound pools the minimal derivations of a mask (Def.~\ref{def:leakage}). A more conservative rule pools them as independent evidence in log-odds. A derivation $S$ alone raises the belief from $P$ to $b_S=P+(1-P)\,w_S$, and
\begin{equation}
\label{eqn:logodds}
\operatorname{logit}b=\operatorname{logit}P+\sum_{S\in\Deriv(\mathcal{H}^{c^*},M)}\big(\operatorname{logit}b_S-\operatorname{logit}P\big),
\end{equation}
and $\mathcal{L}_{\mathrm{lo}}(\mathcal{H}^{c^*},M)=(b-P)/(1-P)$.
$\mathcal{L}_{\mathrm{lo}}$ equals $\mathcal{L}$ for a single derivation and is never smaller, since every further derivation multiplies the odds by more than the noisy-OR does once the belief exceeds $P$. Most certified masks leave one derivation or a few weak ones, for which the two rules nearly coincide.
To test whether the savings depend on the choice of the noisy-OR, we also certified the masks with $\mathcal{L}_{\mathrm{lo}}$. This rule changes the reduction of \expalg{} at \evLoPts{} of the \evLoPtsAll{} points of Fig.~\ref{fig:pareto} and lowers it by at most \evLoLossMax\,pp per dataset on average over $\alpha\ge1.1$. At $\alpha=1.25$, \expalg{} then avoids \evLoExpBLo\% to \evLoExpBHi\% of the deletions of \minalg{} instead of \evParExpBLo\% to \evParExpBHi\%. The savings are therefore not a consequence of choosing the noisy-OR.

\begin{table*}[!t]
\centering
\caption{Mask reduction (\%) against the dependency factor $\alpha_L$ ($\varepsilon_m = 0$): the value-adapted mask, the smallest universally certified mask, and \expalg{} with $\delta = 5\%$.}\label{tab:app-bound}
\footnotesize
\setlength{\tabcolsep}{4pt}
\begin{tabular}{@{}llrrrrrrrrrrrr@{}}
\toprule
Dataset & Mask & 1 & 1.01 & 1.02 & 1.05 & 1.1 & 1.15 & 1.2 & 1.25 & 1.3 & 1.4 & 1.5 & 1.6 \\
\midrule
HealthIns & value-adapted & 28 & 29 & 34 & 40 & 47 & 65 & 82 & 82 & 82 & 83 & 86 & 89 \\
 & lower bound (strict, $\delta = 0$) & 21 & 23 & 25 & 32 & 38 & 51 & 69 & 69 & 73 & 75 & 77 & 79 \\
 & \expalg{} & 0 & 0 & 6 & 12 & 19 & 27 & 46 & 46 & 53 & 53 & 53 & 53 \\
PoliceShootings & value-adapted & 25 & 47 & 48 & 59 & 62 & 72 & 73 & 80 & 81 & 83 & 89 & 94 \\
 & lower bound (strict, $\delta = 0$) & 0 & 23 & 29 & 43 & 49 & 53 & 57 & 60 & 63 & 71 & 75 & 85 \\
 & \expalg{} & 0 & 14 & 21 & 29 & 36 & 50 & 50 & 57 & 57 & 57 & 64 & 64 \\
GSSvocab & value-adapted & 2 & 5 & 11 & 20 & 33 & 35 & 41 & 46 & 48 & 51 & 60 & 62 \\
 & lower bound (strict, $\delta = 0$) & 0 & 4 & 8 & 17 & 31 & 34 & 34 & 37 & 41 & 48 & 57 & 58 \\
 & \expalg{} & 0 & 4 & 4 & 9 & 27 & 27 & 27 & 33 & 33 & 42 & 42 & 44 \\
Comics & value-adapted & 10 & 50 & 52 & 57 & 60 & 66 & 70 & 73 & 81 & 86 & 87 & 92 \\
 & lower bound (strict, $\delta = 0$) & 0 & 37 & 48 & 52 & 55 & 60 & 64 & 67 & 76 & 79 & 82 & 86 \\
 & \expalg{} & 0 & 20 & 42 & 46 & 55 & 58 & 63 & 65 & 65 & 65 & 65 & 73 \\
GSS7402 & value-adapted & 6 & 13 & 18 & 29 & 36 & 48 & 55 & 68 & 76 & 88 & 88 & 93 \\
 & lower bound (strict, $\delta = 0$) & 6 & 13 & 18 & 28 & 35 & 48 & 55 & 67 & 75 & 83 & 87 & 88 \\
 & \expalg{} & 0 & 7 & 12 & 23 & 30 & 42 & 49 & 56 & 63 & 71 & 76 & 76 \\
VietNamH & value-adapted & 15 & 28 & 33 & 40 & 49 & 55 & 66 & 66 & 67 & 76 & 80 & 85 \\
 & lower bound (strict, $\delta = 0$) & 0 & 20 & 25 & 32 & 42 & 50 & 62 & 63 & 64 & 73 & 76 & 82 \\
 & \expalg{} & 0 & 17 & 23 & 29 & 39 & 48 & 61 & 61 & 61 & 70 & 70 & 73 \\
Ohlsson & value-adapted & 41 & 48 & 50 & 51 & 51 & 63 & 64 & 68 & 77 & 78 & 84 & 94 \\
 & lower bound (strict, $\delta = 0$) & 35 & 40 & 46 & 47 & 48 & 56 & 60 & 64 & 67 & 73 & 77 & 78 \\
 & \expalg{} & 0 & 13 & 20 & 26 & 31 & 37 & 37 & 49 & 49 & 54 & 54 & 60 \\
\bottomrule
\end{tabular}

\end{table*}

\FloatBarrier
\subsection{Exp.~4: Splitting a Fixed Budget}\label{app:split}

\noindent\textbf{Why the dependencies should receive the budget.} For $\alpha \le 1.6$, $\varepsilon_m$ is at most $\ln 1.6 = \evEpsMax$. By Thm.~\ref{cor:ceiling}, a mask that does not meet the bound on some neighbor is therefore released with probability at most \evCeilMax\%. The same budget given to the dependency leakage raises $L_0$ for every request, so that smaller masks meet the bound on every possible database.

Fig.~\ref{fig:app-split} and Table~\ref{tab:app-split} show the splits of $\alpha \in \{1.2, 1.4, 1.6\}$ for all seven datasets, with $\delta = 5\%$: with $\delta = 0$, a budget for the mask pattern has no effect other than lowering $\alpha_L$. Every split has $\alpha\le1.6$ and hence $\alpha P<1$ for every target attribute; a share of $100\%$ gives $\alpha_L=1$, i.e., $L_0=0$, and a reduction of at most \evBudFullMax\%.
In all \evBudSixCases{} combinations of table, mechanism and bound factor, giving the whole budget to the dependencies yields the smallest mask or one that is larger by at most \evBudSixMaxGain\,pp; giving three quarters to the mask pattern enlarges the mask by \evBudSixWorstMean\,pp on average and up to \evBudSixWorstMax\,pp. How much of the budget the mask pattern can take before the reduction drops differs between the datasets and the bound factors, because the reduction is a step function of $\alpha_L$ (Exp.~1).

\begin{figure*}[!t]
\centering
\includegraphics[width=\textwidth]{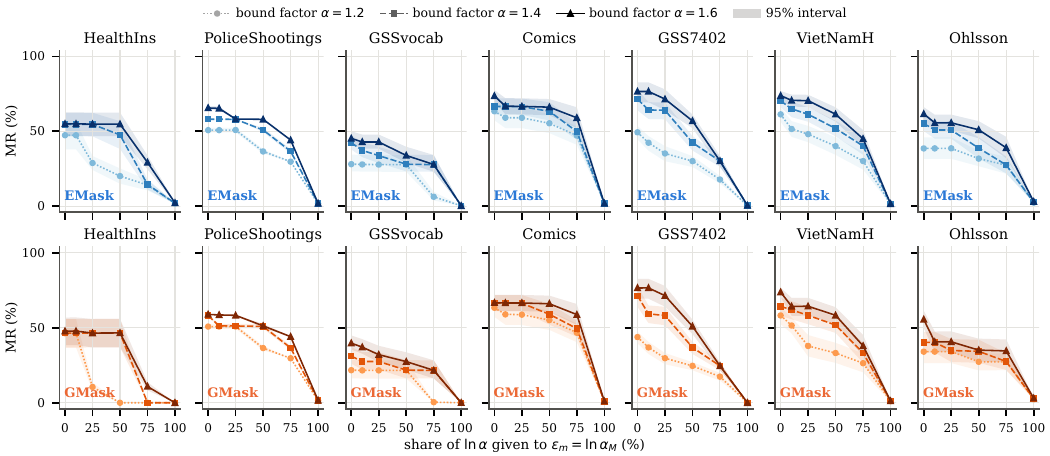}
\caption{Splitting a fixed bound factor $\alpha$: mask reduction when a share of $\ln\alpha$ is given to the mask pattern; top: \expalg{}, bottom: \gumalg{} ($\delta = 5\%$). Shaded: 95\% intervals over the requests.}\label{fig:app-split}
\end{figure*}

\begin{table*}[!t]
\centering
\caption{Mask reduction (\%) when the share $0$, $10$, $25$, $50$, $75$ or $100\%$ of $\ln\alpha$ goes to the mask pattern ($\delta = 5\%$).}\label{tab:app-split}
\footnotesize
\setlength{\tabcolsep}{3.2pt}
\begin{tabular}{@{}llrrrrrrrrrrrrrrrrrr@{}}
\toprule
 & & \multicolumn{6}{c}{$\alpha = 1.2$} & \multicolumn{6}{c}{$\alpha = 1.4$} & \multicolumn{6}{c}{$\alpha = 1.6$} \\
\cmidrule(lr){3-8}\cmidrule(lr){9-14}\cmidrule(l){15-20}
Dataset &  & 0 & 10 & 25 & 50 & 75 & 100 & 0 & 10 & 25 & 50 & 75 & 100 & 0 & 10 & 25 & 50 & 75 & 100 \\
\midrule
HealthIns & \expalg{} & 47 & 47 & 29 & 20 & 14 & 2 & 55 & 55 & 55 & 48 & 15 & 2 & 55 & 55 & 55 & 55 & 29 & 2 \\
 & \gumalg{} & 46 & 46 & 11 & 0 & 0 & 0 & 46 & 46 & 46 & 47 & 0 & 0 & 48 & 48 & 47 & 47 & 11 & 0 \\
PoliceShootings & \expalg{} & 51 & 51 & 51 & 37 & 30 & 2 & 58 & 58 & 58 & 51 & 37 & 2 & 66 & 65 & 58 & 58 & 44 & 2 \\
 & \gumalg{} & 51 & 51 & 51 & 37 & 30 & 2 & 58 & 51 & 51 & 51 & 37 & 2 & 59 & 59 & 58 & 51 & 44 & 2 \\
GSSvocab & \expalg{} & 28 & 28 & 28 & 28 & 6 & 0 & 42 & 37 & 34 & 28 & 28 & 0 & 45 & 43 & 43 & 34 & 28 & 0 \\
 & \gumalg{} & 22 & 22 & 22 & 22 & 0 & 0 & 31 & 28 & 28 & 22 & 22 & 0 & 40 & 37 & 32 & 28 & 22 & 0 \\
Comics & \expalg{} & 63 & 59 & 59 & 55 & 47 & 2 & 67 & 67 & 66 & 63 & 50 & 2 & 74 & 67 & 67 & 66 & 59 & 2 \\
 & \gumalg{} & 63 & 59 & 59 & 55 & 47 & 1 & 67 & 67 & 66 & 59 & 50 & 1 & 67 & 67 & 67 & 66 & 59 & 1 \\
GSS7402 & \expalg{} & 49 & 42 & 35 & 30 & 18 & 0 & 71 & 64 & 64 & 42 & 30 & 0 & 77 & 77 & 71 & 57 & 30 & 0 \\
 & \gumalg{} & 44 & 37 & 30 & 25 & 17 & 0 & 71 & 59 & 58 & 37 & 25 & 0 & 77 & 77 & 71 & 51 & 25 & 0 \\
VietNamH & \expalg{} & 61 & 52 & 48 & 40 & 30 & 2 & 70 & 65 & 61 & 52 & 40 & 2 & 74 & 71 & 70 & 61 & 45 & 2 \\
 & \gumalg{} & 58 & 52 & 38 & 33 & 27 & 1 & 64 & 62 & 58 & 52 & 33 & 1 & 74 & 64 & 64 & 58 & 38 & 2 \\
Ohlsson & \expalg{} & 39 & 39 & 39 & 32 & 27 & 2 & 55 & 51 & 51 & 39 & 28 & 3 & 62 & 56 & 56 & 51 & 39 & 3 \\
 & \gumalg{} & 34 & 34 & 34 & 27 & 27 & 2 & 40 & 40 & 35 & 34 & 28 & 3 & 56 & 41 & 41 & 35 & 35 & 3 \\
\bottomrule
\end{tabular}

\end{table*}

\textbf{Masking privacy alone.}\label{app:epsm}
Table~\ref{tab:app-epsm} fixes $\alpha_L = 1.25$ and $\delta = 5\%$ and raises $\varepsilon_m$, so that $\alpha$ grows with $\varepsilon_m$. The mask reduction never falls as $\varepsilon_m$ grows, in all \evEpsmCases{} combinations of dataset, mechanism, and $\alpha_L \in \{1.1, 1.25, 1.6\}$. Up to $\varepsilon_m = \ln 1.6$, it rises by at most \evEpsmGainLnMax\,pp, and at $\varepsilon_m = 2$, where $e^{\varepsilon_m} > 7$, by at most \evEpsmGainTwoMax\,pp. The reason is Thm.~\ref{cor:ceiling}: $\varepsilon_m$ raises the probability of an uncertified mask only by the factor $e^{\varepsilon_m}$ on top of $\delta$.

\begin{table*}[!t]
\centering
\caption{Mask reduction (\%) for a growing mask-pattern budget $\varepsilon_m$ ($\alpha_L = 1.25$, $\delta = 5\%$).}\label{tab:app-epsm}
\footnotesize
\setlength{\tabcolsep}{4pt}
\begin{tabular}{@{}llrrrrrrr@{}}
\toprule
 & & \multicolumn{7}{c}{$\varepsilon_m$} \\
\cmidrule(l){3-9}
Dataset & Mech. & $0$ & $0.05$ & $0.1$ & $0.2$ & $\ln 1.6$ & $1$ & $2$ \\
\midrule
HealthIns & \expalg{} & 47.4 & 47.4 & 47.5 & 47.6 & 48.1 & 49.3 & 52.8 \\
HealthIns & \gumalg{} & 46.4 & 46.5 & 46.5 & 46.6 & 46.8 & 47.5 & 49.5 \\
PoliceShootings & \expalg{} & 57.8 & 57.9 & 57.9 & 57.9 & 58.1 & 58.6 & 60.1 \\
PoliceShootings & \gumalg{} & 51.1 & 51.1 & 51.2 & 51.3 & 51.6 & 52.5 & 55.0 \\
GSSvocab & \expalg{} & 33.7 & 33.7 & 33.8 & 33.8 & 34.0 & 34.5 & 35.9 \\
GSSvocab & \gumalg{} & 27.4 & 27.4 & 27.4 & 27.4 & 27.4 & 27.5 & 27.7 \\
Comics & \expalg{} & 66.0 & 66.0 & 66.0 & 66.0 & 66.1 & 66.2 & 66.6 \\
Comics & \gumalg{} & 66.0 & 66.0 & 66.1 & 66.1 & 66.1 & 66.2 & 66.5 \\
GSS7402 & \expalg{} & 56.8 & 56.8 & 56.8 & 56.9 & 57.1 & 57.6 & 59.1 \\
GSS7402 & \gumalg{} & 51.0 & 51.0 & 51.0 & 51.0 & 51.0 & 51.0 & 51.0 \\
VietNamH & \expalg{} & 61.3 & 61.3 & 61.3 & 61.4 & 61.4 & 61.6 & 62.0 \\
VietNamH & \gumalg{} & 58.3 & 58.3 & 58.3 & 58.4 & 58.5 & 58.8 & 59.6 \\
Ohlsson & \expalg{} & 50.3 & 50.4 & 50.4 & 50.5 & 50.7 & 51.4 & 53.4 \\
Ohlsson & \gumalg{} & 34.3 & 34.4 & 34.4 & 34.6 & 35.1 & 36.4 & 40.2 \\
\bottomrule
\end{tabular}

\end{table*}

\FloatBarrier
\subsection{Exp.~5: Time and Space Overhead}\label{app:mechs}

Table~\ref{tab:app-overheads} details the overheads, for the strict setting ($\delta=0$) and for $\delta=5\%$.
With $\delta=0$, \expalg{} reads the universally certified masks from its offline table and answers a request in \evExpTimeSixMin{} to \evExpTimeSixMax\,ms (\minalg{}: \evMinTimeSixMin{} to \evMinTimeSixMax\,ms); the offline phase takes \evOffSixMin{} to \evOffSixMax\,s per target attribute on average. \gumalg{} computes \minalg{}'s mask, its order and the bounds of its candidates online and answers a request in 
 \evGumTimeSixMin{} to \evGumTimeSixMax\,ms.
With $\delta=5\%$, both evaluate their candidates on the $K=8$ sampled databases: \expalg{} then takes \evExpDTimeSixMin{} to \evExpDTimeSixMax\,ms per request and \gumalg{} \evGumDTimeSixMin{} to \evGumDTimeSixMax\,ms, i.e., 1.6 to 5.0 times as long as \expalg{}.
Memory is the peak of the memory that is allocated while a request is answered; the table and its hash indexes, which all requests share, are not counted. With $\delta=0$, \minalg{} allocates \evSpaceMinSixMin{} to \evSpaceMinSixMax\,KB per request, \expalg{} \evSpaceExpSixMin{} to \evSpaceExpSixMax\,KB, and \gumalg{} \evSpaceGumSixMin{} to \evSpaceGumSixMax\,KB; with $\delta=5\%$, \expalg{} allocates \evSpaceExpDSixMin{} to \evSpaceExpDSixMax\,KB and \gumalg{} \evSpaceGumDSixMin{} to \evSpaceGumDSixMax\,KB. The offline table of \expalg{}, one value for each of the $2^z$ masks of a target attribute, takes \evOffTabSixMin{} to \evOffTabSixMax\,KB.
The executed \gumalg{} (Alg.~\ref{alg:exponential}) agrees with the evaluated output distributions in all \evChkDist{} comparisons (every request, $\alpha \in \{1.2, 1.4, 1.6\}$ split with a share of $0$, $25\%$ and $75\%$ for $\varepsilon_m$, $\delta=5\%$); the hypergraphs of all \evChkWorlds{} sampled databases, instantiated from the hash indexes, equal those obtained by overwriting the tuple; and on \evChkNb{} databases that differ from $D$ only in $c^*$ and its inference zone, the candidates, the universally certified masks and the class candidates of \gumalg{} are identical.

\begin{table*}[!t]
\centering
\caption{Overheads at $\alpha = 1.25$ ($\varepsilon_m=0$); E: \expalg{}, G: \gumalg{}. $z$: average size of the inference zone; offline: time of \expalg{} per target attribute; time per request (mean); leakage computations per request on the maximum hypergraph (\gumalg{}) and, for $\delta=5\%$, on the $K = 8$ sampled databases; memory per request; offline table: size of the stored bounds of \expalg{} per target attribute in KB.}\label{tab:app-overheads}
\footnotesize
\setlength{\tabcolsep}{2.7pt}
\begin{tabular}{@{}lrrrrrrrrrrrrrrrr@{}}
\toprule
 & & & \multicolumn{3}{c}{Time (ms), $\delta = 0$} & \multicolumn{2}{c}{Time (ms), $\delta = 5\%$} & \multicolumn{3}{c}{Leakage computations} & \multicolumn{3}{c}{Memory (KB), $\delta = 0$} & \multicolumn{2}{c}{Memory (KB), $\delta = 5\%$} & \\
\cmidrule(lr){4-6}\cmidrule(lr){7-8}\cmidrule(lr){9-11}\cmidrule(lr){12-14}\cmidrule(lr){15-16}
Dataset & $z$ & Offline (s) & Min & E & G & E & G & $\mathcal{H}_{\max}$, G & Sampled, E & Sampled, G & Min & E & G & E & G & Offline table \\
\midrule
HealthIns & 9.0 & 0.86 & 8.1 & 6.1 & 8.1 & 6.4 & 10.6 & 25 & 4{,}096 & 48 & 426 & 69.6 & 448 & 407 & 586 & 4.0 \\
PoliceShootings & 9.0 & 1.04 & 8.4 & 6.4 & 9.5 & 6.8 & 13.1 & 24 & 4{,}096 & 56 & 422 & 67.1 & 496 & 443 & 597 & 4.0 \\
GSSvocab & 7.0 & 10.58 & 8.2 & 9.7 & 33.7 & 10.5 & 42.5 & 19 & 1{,}024 & 52 & 516 & 151 & 788 & 667 & 1{,}092 & 1.0 \\
Comics & 7.0 & 1.55 & 6.3 & 6.6 & 14.0 & 7.3 & 20.4 & 19 & 1{,}024 & 51 & 450 & 85.8 & 527 & 492 & 864 & 1.0 \\
GSS7402 & 6.1 & 0.09 & 4.4 & 3.4 & 4.4 & 3.5 & 5.5 & 16 & 1{,}499 & 31 & 394 & 28.8 & 409 & 264 & 551 & 1.5 \\
VietNamH & 8.0 & 2.19 & 7.0 & 5.8 & 21.5 & 6.2 & 31.2 & 22 & 2{,}048 & 64 & 432 & 64.8 & 647 & 746 & 743 & 2.0 \\
Ohlsson & 8.0 & 1.18 & 8.2 & 7.1 & 10.2 & 7.3 & 11.5 & 22 & 2{,}048 & 49 & 439 & 75.7 & 457 & 1{,}067 & 1{,}465 & 2.0 \\
\bottomrule
\end{tabular}

\end{table*}

\FloatBarrier
\subsection{Exp.~6: Binary Dependencies}\label{app:binary}

A threshold $\theta$ turns the weighted RDRs into binary ones: the RDRs with a weight of at least $\theta$ are kept and treated as exact, the others are ignored, and \minalg{} deletes the smallest mask that blocks every chain of the kept RDRs in $\mathcal{H}^{c^*}_{\max}$. Like \minalg{}, this deletion is deterministic and value-oblivious, so its mask reveals nothing; $\theta = 0$ is \minalg{} itself. The ignored RDRs still hold in the data. For each request, we therefore compute the noisy-OR bound $\mathcal{L}(\mathcal{H}^{c^*},M)$ of the released mask under all weighted RDRs and test whether it is certified for a bound factor $\alpha$ with $\varepsilon_m=0$, i.e., whether $\mathcal{L}(\mathcal{H}^{c^*},M)\le L_0$.
Table~\ref{tab:app-binary} lists the numbers behind Fig.~\ref{fig:binary} for six thresholds and three bound factors.
With $\theta = \evBinSafeTheta$, up to \evBinSafeSixAboveHi\% of the requests of a table exceed the bound for $\alpha=1.25$, and the masks shrink by \evBinSafeSixMRLo\% to \evBinSafeSixMRHi\%, less than under \expalg{} on every table. With $\theta = \evBinBigTheta$, \evBinBigSixAboveLo\% to \evBinBigSixAboveHi\% of the requests exceed it.
A threshold thus trades deletions against requests without a guarantee, and the same threshold has a different effect on every table and for every bound factor.

\begin{table*}[!t]
\centering
\caption{Binary dependencies on all seven datasets. Per threshold $\theta$: mask reduction MR (\%) and, for $\alpha = 1.1$, $1.25$ and $1.6$, the share of requests (\%) whose mask is not certified under all weighted RDRs. Last columns: mask reduction of \expalg{} at these $\alpha$ ($\varepsilon_m=0$, $\delta=0$).}\label{tab:app-binary}
\footnotesize
\setlength{\tabcolsep}{3.4pt}
\begin{tabular}{@{}lrrrrrrrrrrrrrrrrrrrrrrrrrrr@{}}
\toprule
 & \multicolumn{4}{c}{$\theta = 0.05$} & \multicolumn{4}{c}{$\theta = 0.1$} & \multicolumn{4}{c}{$\theta = 0.2$} & \multicolumn{4}{c}{$\theta = 0.3$} & \multicolumn{4}{c}{$\theta = 0.5$} & \multicolumn{4}{c}{$\theta = 1$} & \multicolumn{3}{c}{MR of \expalg{}} \\
\cmidrule(lr){2-5}\cmidrule(lr){6-9}\cmidrule(lr){10-13}\cmidrule(lr){14-17}\cmidrule(lr){18-21}\cmidrule(lr){22-25}\cmidrule(l){26-28}
Dataset & MR & 1.1 & 1.25 & 1.6 & MR & 1.1 & 1.25 & 1.6 & MR & 1.1 & 1.25 & 1.6 & MR & 1.1 & 1.25 & 1.6 & MR & 1.1 & 1.25 & 1.6 & MR & 1.1 & 1.25 & 1.6 & 1.1 & 1.25 & 1.6 \\
\midrule
HealthIns & 0 & 0 & 0 & 0 & 22 & 41 & 0 & 0 & 61 & 79 & 4 & 0 & 68 & 100 & 13 & 3 & 100 & 100 & 35 & 35 & 100 & 100 & 35 & 35 & 19 & 46 & 53 \\
PoliceShootings & 42 & 19 & 3 & 0 & 49 & 31 & 10 & 3 & 78 & 82 & 14 & 3 & 78 & 82 & 14 & 3 & 86 & 82 & 61 & 4 & 93 & 82 & 61 & 4 & 36 & 57 & 64 \\
GSSvocab & 30 & 54 & 6 & 0 & 61 & 75 & 58 & 21 & 61 & 75 & 69 & 24 & 73 & 89 & 89 & 38 & 91 & 89 & 89 & 69 & 95 & 89 & 89 & 69 & 27 & 33 & 44 \\
Comics & 48 & 0 & 0 & 0 & 58 & 22 & 0 & 0 & 66 & 96 & 34 & 0 & 74 & 97 & 50 & 12 & 82 & 98 & 75 & 13 & 100 & 99 & 77 & 37 & 55 & 65 & 73 \\
GSS7402 & 35 & 47 & 0 & 0 & 40 & 72 & 45 & 0 & 82 & 100 & 73 & 6 & 94 & 100 & 73 & 26 & 100 & 100 & 73 & 27 & 100 & 100 & 73 & 27 & 30 & 56 & 76 \\
VietNamH & 24 & 0 & 0 & 0 & 70 & 47 & 47 & 38 & 82 & 72 & 68 & 47 & 85 & 72 & 72 & 47 & 85 & 72 & 72 & 47 & 96 & 72 & 72 & 72 & 39 & 61 & 73 \\
Ohlsson & 44 & 53 & 25 & 4 & 61 & 80 & 25 & 5 & 84 & 100 & 72 & 21 & 100 & 100 & 72 & 25 & 100 & 100 & 72 & 25 & 100 & 100 & 72 & 25 & 31 & 49 & 60 \\
\bottomrule
\end{tabular}

\end{table*}

\FloatBarrier
\subsection{Exp.~7: Attacks}\label{app:attacks}

\textbf{What is measured.} \diffinfdel\ bounds an adversary's belief in the deleted value by $\alpha P$. For every request and release, we therefore record the \emph{belief factor}, the belief of an attacker in the deleted value divided by the baseline prior $P$ of the target attribute, and whether its most likely value is the deleted one. The guarantees state what to expect for an adversary of the model: no bound when only the target cell is deleted (\onealg{}); a factor of at most $1$ after \minalg{}; and a factor of at most $\alpha$ under \expalg{} and \gumalg{}, on every release in the strict setting ($\varepsilon_m=0$, $\delta=0$) that we attack. A factor between $1$ and $\alpha$ is the leakage that the bound admits.

\textbf{Requests and releases.} We draw \evAttReq{} requests per table, a target attribute and a tuple uniformly at random. Both attackers are run on every release: the masks of \onealg{}, \minalg{} and \allalg{}, which are the same for every $\alpha$, and, for each of the \evAttAlphaN{} values of $\alpha$ ($1$, $1.05$, $1.1$, $1.15$, $1.2$, $1.25$, $1.3$, $1.4$, $1.5$, and $1.6$), every mask that \expalg{} or \gumalg{} outputs with a probability of at least $0.002$, weighted by its probability. In the strict setting, these masks depend only on the target attribute (App.~\ref{app:pareto}), so no computation per request is needed and the larger number of requests costs only the attacks.

\textbf{Attackers.} The adversary of the model and the learned imputer see the released table, i.e., all other tuples, the cells of the target tuple that are not deleted, and which cells are deleted, and they know the RDRs.
The \emph{adversary of the model} reasons as Sec.~\ref{sec:adversary} assumes. It reconstructs each deleted tail or witness cell along the most reliable chain of RDRs and then applies every RDR with head $c^*$ whose other cells it knows. Each such RDR votes for the value it predicts, with the product of the weights on its chain as confidence; RDRs that read the same cells count as one predictor, with the largest confidence among them. With votes $c_1, \dots, c_k$ for a value $v$, its score is $s(v) = 1 - \prod_i (1 - c_i)$ (noisy-OR); the scores are scaled to sum to at most $1$, and the belief is $b(v) = s(v) + (1 - \sum_u s(u))\, f(v)$, where $f$ are the value frequencies.
The \emph{learned imputer} lies outside the model, because it can use regularities that $\Sigma$ does not list. It imputes the deleted value with a model that is learned from the other tuples, in the manner of random-forest imputation~\cite{Stekhoven2012}, as in the deFinetti attack~\cite{Kifer2009}, with two differences: only the target cell is predicted, so no iteration over several incomplete attributes is needed, and the model is selected and calibrated on held-out tuples. Data imputation of this kind is the reference against which attribute inference attacks are compared~\cite{Jayaraman2022}. It fits random forests with a minimum leaf size of 1, 5 and 25 (30 trees; 15 trees of depth at most 12 if the target attribute has more than 100 values) and a categorical naive Bayes classifier on up to 8{,}000 other tuples to predict the target attribute from the visible attributes, and keeps the model with the lowest log-loss on up to 1{,}500 held-out tuples (the value frequencies if no model is better). A proper score does not select over-confident models; in addition, the probabilities of the selected model are calibrated on up to 1{,}500 further held-out tuples by isotonic regression, which maps the probability that the model states for a value to the share of the tuples on which that value is the true one. A stated belief is thus an observed frequency. This matters for a fair test in both directions: an attacker that overstates its beliefs exceeds any bound whenever its guess happens to be right, without knowing more. The target tuple is never used: the requests are split into five folds, and the models that attack a fold are fitted, selected and calibrated on tuples outside it, so that an attacker trains on almost all other tuples, as on a real release.
Table~\ref{tab:app-attack-calibration} checks the stated beliefs on the attacked releases: the mean belief of the imputer in its guess differs from the share of its correct guesses by at most \evCalMlGapMax\,pp per table, and its expected calibration error is at most \evCalMlEceMax\,pp.

\textbf{Results.} Fig.~\ref{fig:app-attacks} shows the 95th percentile of the belief factor against $\alpha$ for all seven datasets; Tables~\ref{tab:app-attack-dep-factor} and~\ref{tab:app-attack-ml-factor} give this percentile and Tables~\ref{tab:app-attack-dep} and~\ref{tab:app-attack-ml} the share of the requests above the bound (Table~\ref{tab:attacks} shows it for $\alpha=1.25$), for three values of $\alpha$; Fig.~\ref{fig:app-attacks-hit} shows the success of the most likely value.
The adversary of the model behaves as the guarantees state on every one of the \evAttReqSix{} requests: its factor is at most \evAttDepMinFacMax{} after \minalg{} and \allalg{}; under \expalg{} its largest factor is \evAttDepExpFacLoA{} to \evAttDepExpFacHiA{} at $\alpha=1.1$, \evAttDepExpFacLoB{} to \evAttDepExpFacHiB{} at $\alpha=1.25$ and \evAttDepExpFacLoC{} to \evAttDepExpFacHiC{} at $\alpha=1.6$, and it never exceeds $\alpha$ for \expalg{} or \gumalg{}; under \onealg{} it reaches \evAttDepOneFacMax, and the factor exceeds $\alpha$ on \evAttSixDepOneALo\% to \evAttSixDepOneAHi\% of the requests at $\alpha=1.1$, \evAttSixDepOneBLo\% to \evAttSixDepOneBHi\% at $\alpha=1.25$ and \evAttSixDepOneCLo\% to \evAttSixDepOneCHi\% at $\alpha=1.6$.
For the learned imputer, \minalg{} is the control. After \minalg{}, the 95th percentile of its factor is \evAttMlMinQLo{} to \evAttMlMinQHi{} and exceeds $1$ on \evAttMlMinAboveN{} datasets: the imputer finds regularities that $\Sigma$ does not list, and no mask for $\Sigma$ removes what it gains from them. Under \expalg{}, the 95th percentile is \evAttMlExpQLoA{} to \evAttMlExpQHiA{} at $\alpha=1.1$, \evAttMlExpQLoB{} to \evAttMlExpQHiB{} at $\alpha=1.25$ and \evAttMlExpQLoC{} to \evAttMlExpQHiC{} at $\alpha=1.6$; it is within the bound on \evAttMlExpQBelowNA, \evAttMlExpQBelowNB{} and \evAttMlExpQBelowNC{} of the seven datasets, respectively. Under \onealg{}, it is \evAttMlOneQLo{} to \evAttMlOneQHi.
The imputer exceeds the bound at $\alpha=1.25$ on \evAttMlExpExcLoB\% to \evAttMlExpExcHiB\% of the requests under \expalg{} (\evAttMlExpExcMeanB\% on average over the datasets), on \evAttMlGumExcLoB\% to \evAttMlGumExcHiB\% under \gumalg{}, on \evAttMlMinExcLoB\% to \evAttMlMinExcHiB\% under \minalg{} and on \evAttMlOneExcLoB\% to \evAttMlOneExcHiB\% under \onealg{}; at $\alpha=1.6$, on \evAttMlExpExcLoC\% to \evAttMlExpExcHiC\%, \evAttMlGumExcLoC\% to \evAttMlGumExcHiC\%, \evAttMlMinExcLoC\% to \evAttMlMinExcHiC\% and \evAttMlOneExcLoC\% to \evAttMlOneExcHiC\%. For $\alpha\le1.1$, the bound is within $10\%$ of the baseline prior, and the imputer exceeds it on up to \evAttMlSmallExpMax\% of the requests under \expalg{} or \gumalg{} and on up to \evAttMlSmallMinMax\% under \minalg{}.
At $\alpha = 1.25$, the most likely value of the imputer is the deleted one on \evHitMlOneMean\% of the requests against \onealg{}, \evHitMlExpMean\% against \expalg{}, \evHitMlGumMean\% against \gumalg{} and \evHitMlMinMean\% against \minalg{}, on average over the seven datasets; for the adversary of the model the shares are \evHitDepOneMean\%, \evHitDepExpMean\%, \evHitDepGumMean\% and \evHitDepMinMean\%. The level that the bound admits, $\alpha P$, is \evHitBoundMean\% on average.

\begin{figure*}[!t]
\centering
\includegraphics[width=\textwidth]{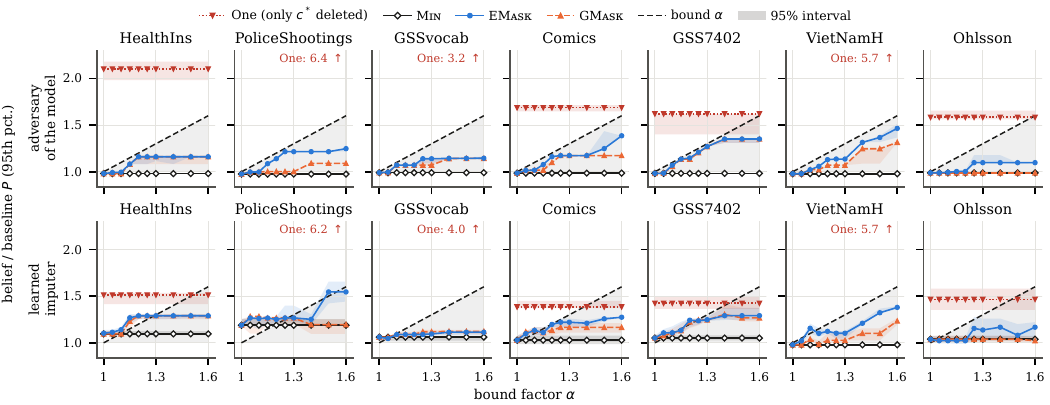}
\caption{An attacker's belief in the deleted value relative to the baseline prior $P$ (95th percentile over \evAttReq{} requests) against the bound factor $\alpha$, on all seven datasets; top: adversary of the model, bottom: learned imputer. Dashed diagonal: the bound; gray region: leakage that the bound admits. \onealg{} and \minalg{} release the same mask for every $\alpha$. Shaded bands: 95\% intervals over the requests.}\label{fig:app-attacks}
\end{figure*}

\begin{table*}[!t]
\centering
\caption{Adversary of the model: 95th percentile of the belief factor (belief in the deleted value divided by the baseline prior $P$).}\label{tab:app-attack-dep-factor}
\footnotesize
\setlength{\tabcolsep}{5pt}
\begin{tabular}{@{}lrrrrrrrrrrrr@{}}
\toprule
 & \multicolumn{4}{c}{$\alpha = 1.1$} & \multicolumn{4}{c}{$\alpha = 1.25$} & \multicolumn{4}{c}{$\alpha = 1.6$} \\
\cmidrule(lr){2-5}\cmidrule(lr){6-9}\cmidrule(lr){10-13}
Dataset & \onealg{} & \minalg{} & \expalg{} & \gumalg{} & \onealg{} & \minalg{} & \expalg{} & \gumalg{} & \onealg{} & \minalg{} & \expalg{} & \gumalg{} \\
\midrule
HealthIns & 2.10 & 0.98 & 1.00 & 0.98 & 2.10 & 0.98 & 1.16 & 1.16 & 2.10 & 0.98 & 1.16 & 1.16 \\
PoliceShootings & 6.39 & 0.98 & 1.00 & 1.00 & 6.39 & 0.98 & 1.22 & 1.00 & 6.39 & 0.98 & 1.25 & 1.09 \\
GSSvocab & 3.25 & 0.99 & 1.07 & 1.07 & 3.25 & 0.99 & 1.14 & 1.07 & 3.25 & 0.99 & 1.14 & 1.14 \\
Comics & 1.69 & 0.99 & 1.02 & 1.02 & 1.69 & 0.99 & 1.17 & 1.17 & 1.69 & 0.99 & 1.39 & 1.17 \\
GSS7402 & 1.62 & 0.98 & 1.07 & 1.06 & 1.62 & 0.98 & 1.21 & 1.20 & 1.62 & 0.98 & 1.35 & 1.35 \\
VietNamH & 5.70 & 0.98 & 1.02 & 1.02 & 5.70 & 0.98 & 1.14 & 1.07 & 5.70 & 0.98 & 1.46 & 1.31 \\
Ohlsson & 1.58 & 0.99 & 0.99 & 0.99 & 1.58 & 0.99 & 1.10 & 0.99 & 1.58 & 0.99 & 1.10 & 0.99 \\
\bottomrule
\end{tabular}

\end{table*}

\begin{table*}[!t]
\centering
\caption{Learned imputer: 95th percentile of the belief factor.}\label{tab:app-attack-ml-factor}
\footnotesize
\setlength{\tabcolsep}{5pt}
\begin{tabular}{@{}lrrrrrrrrrrrr@{}}
\toprule
 & \multicolumn{4}{c}{$\alpha = 1.1$} & \multicolumn{4}{c}{$\alpha = 1.25$} & \multicolumn{4}{c}{$\alpha = 1.6$} \\
\cmidrule(lr){2-5}\cmidrule(lr){6-9}\cmidrule(lr){10-13}
Dataset & \onealg{} & \minalg{} & \expalg{} & \gumalg{} & \onealg{} & \minalg{} & \expalg{} & \gumalg{} & \onealg{} & \minalg{} & \expalg{} & \gumalg{} \\
\midrule
HealthIns & 1.51 & 1.10 & 1.14 & 1.10 & 1.51 & 1.10 & 1.29 & 1.29 & 1.51 & 1.10 & 1.29 & 1.29 \\
PoliceShootings & 6.18 & 1.19 & 1.26 & 1.28 & 6.18 & 1.19 & 1.27 & 1.27 & 6.18 & 1.19 & 1.54 & 1.20 \\
GSSvocab & 3.97 & 1.06 & 1.09 & 1.09 & 3.97 & 1.06 & 1.09 & 1.12 & 3.97 & 1.06 & 1.11 & 1.12 \\
Comics & 1.38 & 1.03 & 1.13 & 1.13 & 1.38 & 1.03 & 1.22 & 1.17 & 1.38 & 1.03 & 1.27 & 1.17 \\
GSS7402 & 1.42 & 1.05 & 1.11 & 1.11 & 1.42 & 1.05 & 1.24 & 1.24 & 1.42 & 1.05 & 1.29 & 1.27 \\
VietNamH & 5.70 & 0.98 & 1.16 & 1.04 & 5.70 & 0.98 & 1.10 & 1.03 & 5.70 & 0.98 & 1.38 & 1.23 \\
Ohlsson & 1.47 & 1.04 & 1.02 & 1.04 & 1.47 & 1.04 & 1.15 & 1.04 & 1.47 & 1.04 & 1.17 & 1.02 \\
\bottomrule
\end{tabular}

\end{table*}

\begin{table*}[!t]
\centering
\caption{Adversary of the model: share of requests (\%) on which its belief in the deleted value exceeds the bound $\alpha P$.}\label{tab:app-attack-dep}
\footnotesize
\setlength{\tabcolsep}{5pt}
\begin{tabular}{@{}lrrrrrrrrrrrr@{}}
\toprule
 & \multicolumn{4}{c}{$\alpha = 1.1$} & \multicolumn{4}{c}{$\alpha = 1.25$} & \multicolumn{4}{c}{$\alpha = 1.6$} \\
\cmidrule(lr){2-5}\cmidrule(lr){6-9}\cmidrule(lr){10-13}
Dataset & \onealg{} & \minalg{} & \expalg{} & \gumalg{} & \onealg{} & \minalg{} & \expalg{} & \gumalg{} & \onealg{} & \minalg{} & \expalg{} & \gumalg{} \\
\midrule
HealthIns & 21.7 & 0 & 0 & 0 & 15.9 & 0 & 0 & 0 & 12.4 & 0 & 0 & 0 \\
PoliceShootings & 51.3 & 0 & 0 & 0 & 46.7 & 0 & 0 & 0 & 32 & 0 & 0 & 0 \\
GSSvocab & 51.3 & 0 & 0 & 0 & 50.1 & 0 & 0 & 0 & 44.5 & 0 & 0 & 0 \\
Comics & 27.6 & 0 & 0 & 0 & 17.8 & 0 & 0 & 0 & 8 & 0 & 0 & 0 \\
GSS7402 & 26.5 & 0 & 0 & 0 & 14.1 & 0 & 0 & 0 & 5.1 & 0 & 0 & 0 \\
VietNamH & 48 & 0 & 0 & 0 & 41.1 & 0 & 0 & 0 & 30.1 & 0 & 0 & 0 \\
Ohlsson & 17.9 & 0 & 0 & 0 & 12.1 & 0 & 0 & 0 & 4.6 & 0 & 0 & 0 \\
\bottomrule
\end{tabular}

\end{table*}

\begin{table*}[!t]
\centering
\caption{Learned imputer: share of requests (\%) on which its belief in the deleted value exceeds the bound $\alpha P$.}\label{tab:app-attack-ml}
\footnotesize
\setlength{\tabcolsep}{5pt}
\begin{tabular}{@{}lrrrrrrrrrrrr@{}}
\toprule
 & \multicolumn{4}{c}{$\alpha = 1.1$} & \multicolumn{4}{c}{$\alpha = 1.25$} & \multicolumn{4}{c}{$\alpha = 1.6$} \\
\cmidrule(lr){2-5}\cmidrule(lr){6-9}\cmidrule(lr){10-13}
Dataset & \onealg{} & \minalg{} & \expalg{} & \gumalg{} & \onealg{} & \minalg{} & \expalg{} & \gumalg{} & \onealg{} & \minalg{} & \expalg{} & \gumalg{} \\
\midrule
HealthIns & 19.8 & 5 & 6.3 & 5 & 16.1 & 2.3 & 6.5 & 6.5 & 3.5 & 0.3 & 0.8 & 0.8 \\
PoliceShootings & 37.2 & 9.3 & 6.9 & 6.5 & 30 & 4.8 & 6 & 5.7 & 19.3 & 0.2 & 4.4 & 0.3 \\
GSSvocab & 49.7 & 1.5 & 3.9 & 4.4 & 45.5 & 0 & 0.7 & 0.3 & 42.9 & 0 & 0.1 & 0.1 \\
Comics & 21.6 & 3 & 6.2 & 6.2 & 14.5 & 0 & 4.3 & 3 & 1.5 & 0 & 0.9 & 0.6 \\
GSS7402 & 17 & 3.8 & 6.1 & 5.9 & 9.8 & 1.1 & 4.4 & 4.2 & 2.3 & 0.1 & 1.2 & 1.2 \\
VietNamH & 33 & 0 & 6.5 & 2.4 & 28.3 & 0 & 1.7 & 1.6 & 15.4 & 0 & 0.9 & 0.2 \\
Ohlsson & 11.6 & 2.6 & 3.4 & 3 & 9.1 & 1.7 & 4 & 1.8 & 3.7 & 0.4 & 1.1 & 0.5 \\
\bottomrule
\end{tabular}

\end{table*}

\begin{table*}[!t]
\centering
\caption{Stated beliefs against outcomes on the attacked releases (\%): mean belief of an attacker in its most likely value, share of the requests on which this value is the deleted one, and expected calibration error (ten bins).}\label{tab:app-attack-calibration}
\footnotesize
\setlength{\tabcolsep}{6pt}
\begin{tabular}{@{}lrrrrrr@{}}
\toprule
 & \multicolumn{3}{c}{Adversary of the model} & \multicolumn{3}{c}{Learned imputer} \\
\cmidrule(lr){2-4}\cmidrule(l){5-7}
Dataset & Belief in guess & Guess correct & ECE & Belief in guess & Guess correct & ECE \\
\midrule
HealthIns & 40.2 & 40.3 & 1.3 & 39.8 & 42.1 & 3.0 \\
PoliceShootings & 34.1 & 33.4 & 1.4 & 32.6 & 34.0 & 1.9 \\
GSSvocab & 31.3 & 31.8 & 1.1 & 30.4 & 31.8 & 1.7 \\
Comics & 40.3 & 41.3 & 2.0 & 39.6 & 42.1 & 2.6 \\
GSS7402 & 32.8 & 31.3 & 3.8 & 31.7 & 31.2 & 3.0 \\
VietNamH & 31.7 & 30.3 & 1.4 & 30.0 & 29.6 & 0.8 \\
Ohlsson & 20.0 & 19.5 & 1.7 & 19.7 & 20.0 & 2.3 \\
\bottomrule
\end{tabular}

\end{table*}

\begin{figure*}[!t]
\centering
\includegraphics[width=\textwidth]{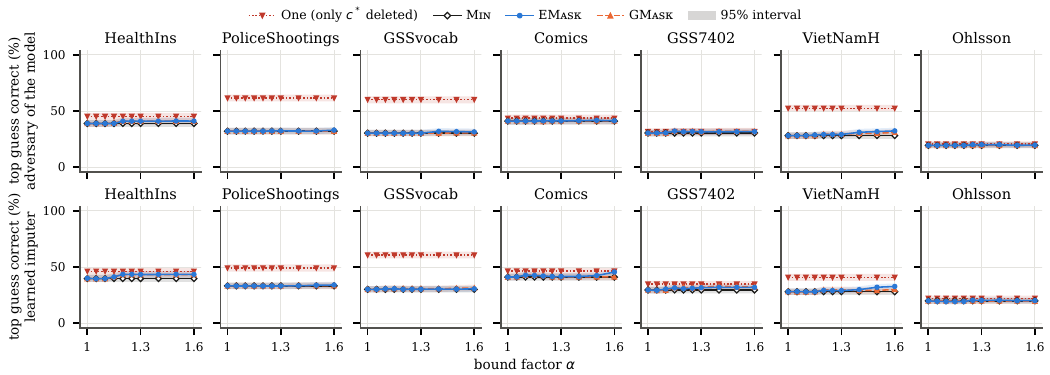}
\caption{Share of requests on which the most likely value of an attacker is the deleted value. Shaded: 95\% intervals over the requests.}\label{fig:app-attacks-hit}
\end{figure*}

\textbf{HoloClean.}\label{app:holoclean}
HoloClean~\cite{Rekatsinas2017} is a data-cleaning system that infers the value of a missing or erroneous cell with a learned probabilistic model. Its features are the co-occurrence of values within a tuple, the frequency of values, and denial constraints. We use it as a third attacker outside the model. We run its public code (commit d4f5929) unchanged, with the parameters of its example script, and read the distribution that its model infers for each cell.

\emph{Input.} For each table and each of \onealg{}, \minalg{}, \expalg{}, and \gumalg{} at $\alpha = 1.25$, we form one release. It holds the first \evHcReq{} requests of the request sequence above that fall on distinct tuples, and the next \evHcCal{} such requests for calibration. The masks of \expalg{} and \gumalg{} are drawn from their output distributions. Every deleted cell of these requests is empty in the release, and HoloClean must repair exactly these cells. All other cells are its training data. The unconditional RDRs of $\Sigma$ become denial constraints: for $X \to A$, two tuples that agree on $X$ must agree on $A$. Every attribute may predict every other one, so HoloClean uses all co-occurrences. 


\emph{Output.} HoloClean returns a distribution over the domain of each repaired cell. Its belief in the deleted value is the probability of that value, and $0$ if the value is not in the domain. Its raw probabilities understate what it knows. After \minalg{}, \expalg{}, and \gumalg{}, its raw belief in the deleted value is \evHcRawMechFacMean{} times $P$ on average. We therefore calibrate them as for the learned imputer, by isotonic regression on the calibration requests of the same release, and renormalize the calibrated beliefs of a cell. HoloClean returns no distribution for a cell if no visible cell of its tuple co-occurs with it. The attacker then uses the value frequencies of the attribute in the release, as the learned imputer does when nothing is visible. This happens on every request of VietNamH after \minalg{}, which deletes every other cell of the tuple, and on \evHcNoDistGv{} requests of GSSvocab after \minalg{}.

\emph{Results.} Table~\ref{tab:app-holoclean} gives, per table and release, the share of the requests on which HoloClean exceeds the bound $1.25P$, raw and calibrated, its calibrated belief factor, and the share of the requests on which its most likely value is the deleted one. After \onealg{}, the calibrated HoloClean exceeds the bound on \evHcOneLo\% to \evHcOneHi\% of the requests. After \minalg{}, it exceeds the bound on at most \evHcMinMax\%, and after \expalg{} and \gumalg{} on at most \evHcMechMax\%. Its largest belief factor is \evHcMinFacMax{} after \minalg{} and \evHcMechFacMax{} after \expalg{} and \gumalg{}. Its most likely value is the deleted one on \evHcHitOne\% of the requests after \onealg{}, \evHcHitExp\% after \expalg{}, and \evHcHitMin\% after \minalg{}, on average over the datasets.

\begin{table*}[!t]
\centering
\caption{HoloClean at $\alpha = 1.25$ (\evHcReq{} requests per table). $|M|$: mean number of auxiliary cells deleted. Above: share of the requests on which the belief in the deleted value exceeds $1.25P$, raw and calibrated. Belief factor: calibrated belief in the deleted value divided by $P$. Hit: share of the requests on which the most likely value is the deleted one.}\label{tab:app-holoclean}
\footnotesize
\setlength{\tabcolsep}{3.5pt}
\begin{tabular}{@{}llrrrrrrr@{}}
\toprule
 & & & \multicolumn{2}{c}{Above (\%)} & \multicolumn{3}{c}{Belief factor (cal.)} & \\
\cmidrule(lr){4-5}\cmidrule(lr){6-8}
Dataset & Release & $|M|$ & raw & cal. & mean & 95\% & max & Hit (\%) \\
\midrule
HealthIns & One & 0.0 & 3 & 7 & 0.87 & 1.42 & 2.17 & 41 \\
 & \minalg{} & 4.6 & 0 & 0 & 0.80 & 1.03 & 1.08 & 43 \\
 & \expalg{} & 2.2 & 0 & 0 & 0.79 & 1.06 & 1.15 & 40 \\
 & \gumalg{} & 2.2 & 0 & 0 & 0.79 & 1.10 & 1.12 & 40 \\
PoliceShootings & One & 0.0 & 18 & 26 & 1.46 & 6.32 & 6.39 & 48 \\
 & \minalg{} & 7.0 & 0 & 0 & 0.45 & 1.10 & 1.25 & 37 \\
 & \expalg{} & 3.0 & 0 & 0 & 0.46 & 1.16 & 1.25 & 37 \\
 & \gumalg{} & 3.4 & 0 & 0 & 0.42 & 0.97 & 1.16 & 34 \\
GSSvocab & One & 0.0 & 37 & 41 & 1.76 & 3.87 & 3.90 & 57 \\
 & \minalg{} & 6.2 & 0 & 0 & 0.64 & 0.95 & 0.95 & 24 \\
 & \expalg{} & 3.9 & 0 & 1 & 0.66 & 0.96 & 1.44 & 29 \\
 & \gumalg{} & 4.3 & 0 & 1 & 0.66 & 0.97 & 1.31 & 27 \\
Comics & One & 0.0 & 9 & 8 & 0.62 & 1.71 & 3.35 & 32 \\
 & \minalg{} & 6.0 & 0 & 8 & 0.56 & 1.26 & 1.26 & 34 \\
 & \expalg{} & 2.1 & 2 & 8 & 0.61 & 1.28 & 1.87 & 42 \\
 & \gumalg{} & 2.1 & 2 & 6 & 0.61 & 1.28 & 1.97 & 41 \\
GSS7402 & One & 0.0 & 1 & 8 & 0.73 & 1.40 & 1.49 & 24 \\
 & \minalg{} & 4.0 & 0 & 3 & 0.68 & 1.10 & 1.33 & 25 \\
 & \expalg{} & 1.6 & 0 & 3 & 0.70 & 1.14 & 1.40 & 25 \\
 & \gumalg{} & 1.9 & 0 & 4 & 0.70 & 1.12 & 1.65 & 25 \\
VietNamH & One & 0.0 & 37 & 38 & 1.46 & 5.36 & 5.70 & 49 \\
 & \minalg{} & 8.0 & 0 & 0 & 0.51 & 1.13 & 1.24 & 22 \\
 & \expalg{} & 3.1 & 4 & 4 & 0.58 & 1.03 & 5.62 & 24 \\
 & \gumalg{} & 3.3 & 4 & 4 & 0.58 & 1.06 & 5.62 & 24 \\
Ohlsson & One & 0.0 & 1 & 2 & 0.48 & 1.08 & 1.40 & 19 \\
 & \minalg{} & 4.3 & 0 & 8 & 0.55 & 1.31 & 2.08 & 24 \\
 & \expalg{} & 2.2 & 0 & 3 & 0.49 & 1.06 & 1.59 & 19 \\
 & \gumalg{} & 3.0 & 0 & 7 & 0.55 & 1.31 & 1.79 & 24 \\
\bottomrule
\end{tabular}

\end{table*}

\textbf{Comparison of the releases.}\label{app:attacks-paired}
Table~\ref{tab:app-attack-paired} compares the releases for the two attackers outside the model at $\alpha = 1.25$, on the same requests. The rate of a release is the share of the requests on which the attacker's belief in the deleted value exceeds $1.25P$. For \expalg{} and \gumalg{}, the rate weights each released mask by its probability. $\Delta$ is the paired difference to \minalg{}: the rate of the mechanism minus the rate of \minalg{} on the same requests, with its 95\% bootstrap interval over the requests (2{,}000 resamples). Gap is the share of the difference between \onealg{} and \minalg{} that the mechanism closes, $(\text{One} - \text{rate})/(\text{One} - \text{\minalg{}})$, undefined if \onealg{} and \minalg{} tie. Own bound is the share of the requests on which the attacker breaks the bound that the release states: $P$ for \minalg{}, and $1.25P$ for \expalg{} (E) and \gumalg{} (G).
For the imputer, $\Delta$ is \evPairImpMin{} to \evPairImpMax\,pp, whereas \onealg{} raises the share by \evPairImpOneLo{} to \evPairImpOneHi\,pp over \minalg{}, and the gap closed is \evGapImpLo\% to \evGapImpHi\%. Against its own bound, the imputer breaks the bound of \minalg{} on \evOwnImpMinLo\% to \evOwnImpMinHi\% of the requests and the bound of \expalg{} and \gumalg{} on \evOwnImpMechLo\% to \evOwnImpMechHi\%, less often on \evOwnImpBetterN{} of the \evHcPairTablesN{} datasets. For HoloClean, these shares are \evOwnHcMinLo\% to \evOwnHcMinHi\% and \evOwnHcMechLo\% to \evOwnHcMechHi\%, less often on \evOwnHcBetterN{} datasets. For HoloClean, the interval of $\Delta$ includes $0$ or lies below it on \evHcPairNsN{} of the \evHcPairTablesN{} datasets for both mechanisms. The exception is \evHcPairSigNames{}, with $\Delta$ up to \evHcPairSigMax\,pp. With \evHcReq{} requests per table, single differences of a few points are within the noise of HoloClean's training. On Ohlsson, for example, HoloClean exceeds the bound more often after \minalg{} than after \onealg{}.

\begin{table*}[!t]
\centering
\caption{Comparison of the releases at $\alpha=1.25$ for the learned imputer and HoloClean (\%). One, \minalg{}, Rate: share of the requests above $1.25P$. $\Delta$: paired difference to \minalg{} in pp, with its 95\% interval. Gap: share of the difference between One and \minalg{} that the mechanism closes. Own bound: share of the requests above the bound that the release states ($P$ for \minalg{}, $1.25P$ for E and G).}\label{tab:app-attack-paired}
\footnotesize
\setlength{\tabcolsep}{3pt}
\begin{tabular}{@{}llrrrlrrlrrrr@{}}
\toprule
 & & & & \multicolumn{3}{c}{\expalg{}} & \multicolumn{3}{c}{\gumalg{}} & \multicolumn{3}{c}{Own bound} \\
\cmidrule(lr){5-7}\cmidrule(lr){8-10}\cmidrule(l){11-13}
Dataset & Attacker & One & \minalg{} & Rate & $\Delta$ to \minalg{} [95\%] & Gap & Rate & $\Delta$ to \minalg{} [95\%] & Gap & \minalg{} & E & G \\
\midrule
HealthIns & imputer & 16 & 2.3 & 6.5 & +4.2 [+2.7, +5.7] & 70 & 6.5 & +4.2 [+2.6, +5.7] & 70 & 12 & 6.5 & 6.5 \\
 & HoloClean & 7.0 & 0.0 & 0.0 & 0.0 [0.0, 0.0] & 100 & 0.0 & 0.0 [0.0, 0.0] & 100 & 12 & 0.0 & 0.0 \\
PoliceShootings & imputer & 30 & 4.8 & 6.0 & +1.2 [-0.2, +2.7] & 95 & 5.7 & +0.9 [-0.2, +2.1] & 96 & 11 & 6.0 & 5.7 \\
 & HoloClean & 26 & 0.0 & 0.0 & 0.0 [0.0, 0.0] & 100 & 0.0 & 0.0 [0.0, 0.0] & 100 & 9.0 & 0.0 & 0.0 \\
GSSvocab & imputer & 46 & 0.0 & 0.7 & +0.7 [+0.3, +1.2] & 98 & 0.3 & +0.3 [0.0, +0.7] & 99 & 7.4 & 0.7 & 0.3 \\
 & HoloClean & 41 & 0.0 & 1.0 & +1.0 [0.0, +3.0] & 98 & 1.0 & +1.0 [0.0, +3.0] & 98 & 0.0 & 1.0 & 1.0 \\
Comics & imputer & 14 & 0.0 & 4.3 & +4.3 [+3.1, +5.5] & 70 & 3.0 & +3.0 [+2.0, +4.1] & 79 & 5.4 & 4.3 & 3.0 \\
 & HoloClean & 8.0 & 8.0 & 8.0 & 0.0 [-5.0, +5.0] & -- & 6.0 & -2.0 [-7.0, +3.0] & -- & 12 & 8.0 & 6.0 \\
GSS7402 & imputer & 9.8 & 1.1 & 4.4 & +3.3 [+2.2, +4.4] & 62 & 4.2 & +3.1 [+1.8, +4.4] & 64 & 8.5 & 4.4 & 4.2 \\
 & HoloClean & 8.0 & 3.0 & 3.0 & 0.0 [-5.0, +5.0] & 100 & 4.0 & +1.0 [-4.0, +6.0] & 80 & 10 & 3.0 & 4.0 \\
VietNamH & imputer & 28 & 0.0 & 1.7 & +1.7 [+0.9, +2.5] & 94 & 1.6 & +1.6 [+0.9, +2.4] & 94 & 0.0 & 1.7 & 1.6 \\
 & HoloClean & 38 & 0.0 & 4.0 & +4.0 [+1.0, +8.0] & 89 & 4.0 & +4.0 [+1.0, +8.0] & 89 & 17 & 4.0 & 4.0 \\
Ohlsson & imputer & 9.1 & 1.7 & 4.0 & +2.3 [+1.1, +3.4] & 69 & 1.8 & +0.1 [0.0, +0.3] & 99 & 8.8 & 4.0 & 1.8 \\
 & HoloClean & 2.0 & 8.0 & 3.0 & -5.0 [-10.0, -1.0] & 17 & 7.0 & -1.0 [-3.0, 0.0] & 83 & 18 & 3.0 & 7.0 \\
\bottomrule
\end{tabular}

\end{table*}

\FloatBarrier
\subsection{Exp.~8: Failure Budget}\label{app:delta}

\noindent\textbf{Summary.} We varied $\delta$ over $\{0, 1\%, 5\%, 10\%\}$ for the twelve values of $\alpha$, with $\varepsilon_m=0$. A larger $\delta$ reduces the mask, but only slightly. With $\delta=5\%$, \expalg{} avoids \evDextExpBLo\% to \evDextExpBHi\% of the deletions of \minalg{} at $\alpha=1.25$ and \evDextExpCLo\% to \evDextExpCHi\% at $\alpha=1.6$. This is at most \evDeltaGainMax\,pp more than with $\delta=0$. The small gain follows from Thm.~\ref{cor:ceiling}. With $\varepsilon_m = 0$, a mask that does not meet the bound on some neighbor is released with probability at most $\delta$. Hence only a share $\delta$ of the releases can use such a smaller mask. The budget also has two costs. A release has no bound with a probability of up to $\delta$, and the sampled databases increase the time per request (Table~\ref{tab:mechs}).

Fig.~\ref{fig:app-delta} and Table~\ref{tab:app-delta} show both mechanisms for $\delta \in \{0, 1\%, 5\%, 10\%\}$ and $\varepsilon_m = 0$.
On average over $\alpha\ge1.1$, $\delta = 10\%$ enlarges the reduction over $\delta = 0$ by at most \evDelGainZeroSixExp\,pp for \expalg{} and \evDelGainZeroSixGum\,pp for \gumalg{}. At $\alpha\in\{1.1,1.25,1.6\}$, $\delta=5\%$ adds at most \evDeltaGainMax\,pp for \expalg{} and \evDeltaGainMaxGum\,pp for \gumalg{}; the 95\% intervals of the difference for \expalg{} on the same requests, averaged over $\alpha \ge 1.1$, lie between \evDeltaPairLo{} and \evDeltaPairHi\,pp on the seven datasets (Table~\ref{tab:app-paired}). With $\delta = 0$, no class candidate is released, and the reduction does not depend on $\varepsilon_m$.

\begin{figure*}[!t]
\centering
\includegraphics[width=\textwidth]{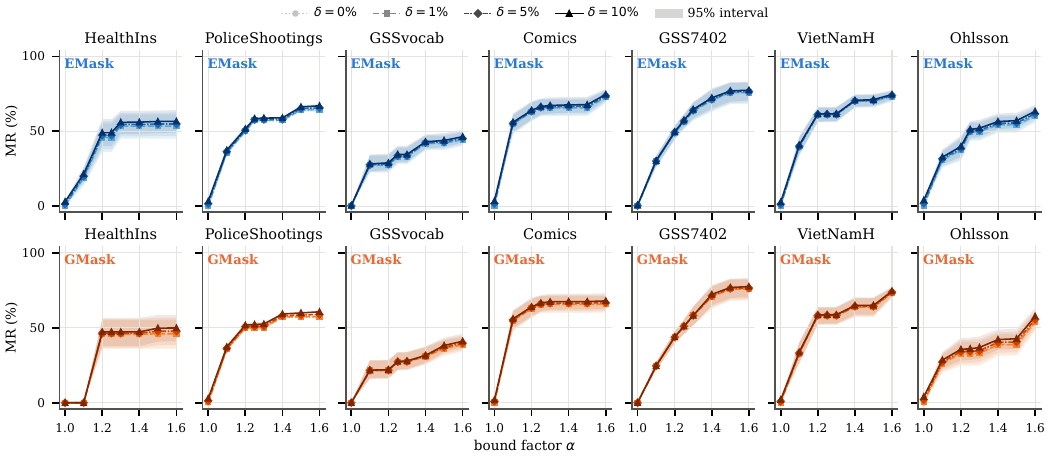}
\caption{Mask reduction for four failure budgets $\delta$ ($\varepsilon_m = 0$); top: \expalg{}, bottom: \gumalg{}. Shaded: 95\% intervals over the requests.}\label{fig:app-delta}
\end{figure*}

\begin{table*}[!t]
\centering
\caption{Mask reduction (\%), averaged over $\alpha \ge 1.1$, for four failure budgets $\delta$ ($\varepsilon_m = 0$).}\label{tab:app-delta}
\footnotesize
\setlength{\tabcolsep}{6pt}
\begin{tabular}{@{}lrrrrrrrr@{}}
\toprule
 & \multicolumn{4}{c}{\expalg{}} & \multicolumn{4}{c}{\gumalg{}} \\
\cmidrule(lr){2-5}\cmidrule(l){6-9}
Dataset & 0\% & 1\% & 5\% & 10\% & 0\% & 1\% & 5\% & 10\% \\
\midrule
HealthIns & 46.0 & 46.3 & 47.7 & 49.3 & 39.1 & 39.3 & 40.2 & 41.3 \\
PoliceShootings & 55.0 & 55.2 & 56.0 & 56.9 & 50.9 & 51.2 & 52.2 & 53.4 \\
GSSvocab & 35.4 & 35.6 & 36.2 & 37.1 & 28.9 & 29.0 & 29.5 & 30.0 \\
Comics & 64.6 & 64.8 & 65.4 & 66.2 & 63.6 & 63.7 & 64.4 & 65.3 \\
GSS7402 & 60.0 & 60.1 & 60.6 & 61.2 & 57.1 & 57.1 & 57.4 & 57.8 \\
VietNamH & 62.2 & 62.3 & 62.7 & 63.1 & 58.1 & 58.2 & 58.7 & 59.2 \\
Ohlsson & 47.8 & 48.1 & 49.1 & 50.4 & 36.3 & 36.7 & 38.1 & 40.0 \\
\bottomrule
\end{tabular}

\end{table*}

\FloatBarrier
\subsection{Exp.~9: Cell Order of \gumalg{}}\label{app:order}

\noindent\textbf{Summary.} We ran \gumalg{} with the order of the attributes in the schema, with a random order, and with its one-pass order (Sec.~\ref{subsec:exact}). The one-pass order yields the largest reduction on the three datasets of Sec.~\ref{sec:evaluation}, by at least \evOrdAdvMin\,pp on average over $\alpha \ge 1.1$. This is because the one-pass order puts first the cells that block the strong dependencies. An order that ignores the dependencies rarely does so.

Fig.~\ref{fig:app-order} and Table~\ref{tab:app-order} compare the one-pass order with the schema order and a random order; $\Mdet$ is a candidate in all three. Averaged over $\alpha \ge 1.1$, the reduction with the one-pass order is at least \evOrdAdvSixMin\,pp larger than with the better of the other two on every table. Another order is ahead by more than $0.5$\,pp at \evOrdWorseN{} of the \evOrdPtsN{} points, by at most \evOrdWorseMax\,pp, all with $\alpha \le \evOrdWorseAlpha$.

\begin{figure*}[!t]
\centering
\includegraphics[width=\textwidth]{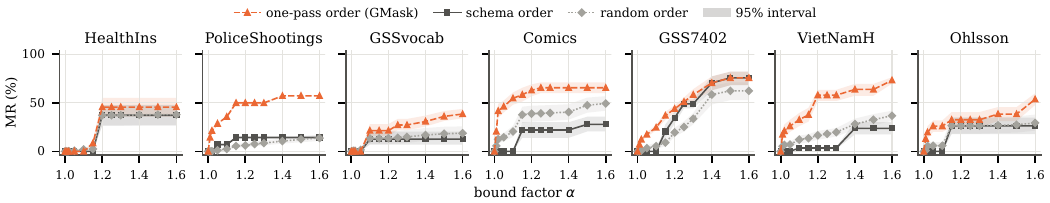}
\caption{Mask reduction of \gumalg{} with its one-pass order, the schema order, and a random order ($\varepsilon_m = 0$, $\delta = 0$). Shaded: 95\% intervals over the requests.}\label{fig:app-order}
\end{figure*}

\begin{table*}[!t]
\centering
\caption{Mask reduction (\%) of \gumalg{} for three cell orders, averaged over $\alpha \ge 1.1$.}\label{tab:app-order}
\footnotesize
\begin{tabular}{@{}lrrr@{}}
\toprule
Dataset & One-pass (\gumalg{}) & Schema & Random \\
\midrule
HealthIns & 35.2 & 27.9 & 28.7 \\
PoliceShootings & 50.8 & 13.4 & 8.4 \\
GSSvocab & 28.0 & 12.6 & 15.4 \\
Comics & 62.9 & 20.7 & 39.1 \\
GSS7402 & 54.6 & 46.9 & 34.5 \\
VietNamH & 55.6 & 11.1 & 22.2 \\
Ohlsson & 35.8 & 23.0 & 24.4 \\
\bottomrule
\end{tabular}

\end{table*}

\FloatBarrier
\subsection{Exp.~10: Empirical Checks of the Theorems}\label{app:guarantees}

For every request and six neighbors of its database, we test the properties on which Thm.~\ref{thm:exp-guarantees} rests (Table~\ref{tab:app-verify}). A neighbor has a different value in the target cell and, with probability $1/2$ each, in the other cells of the inference zone.
\begin{itemize}[leftmargin=*, itemsep=0pt, topsep=2pt]
\item[C1] The noisy-OR bound of a mask is at least its dependency leakage (Thm.~\ref{thm:leakage-bound}), tested for the smallest universally certified mask and for every mask that \expalg{} releases with a probability of at least $1\%$. We compute the dependency leakage exactly for hypergraphs with at most 18 hyperedges and estimate it from 20{,}000 samples, with a 99.9\% confidence margin, otherwise.
\item[C2] Every universally certified mask is certified on the database and on its neighbors.
\item[C3] The probabilities that a mechanism assigns to a mask on two neighbors differ by a factor of at most $e^{\varepsilon_m}$.
\item[C4] The probability of releasing an uncertified mask is at most $\delta$ on the database and on its neighbors.
\end{itemize}
C3 and C4 are evaluated for both mechanisms with $\delta=5\%$ at six settings with $\alpha=e^{\varepsilon_m}\alpha_L\le1.6$: $(\varepsilon_m, \alpha_L) = (0, 1.25)$, $(0.11, 1.12)$, $(0.08, 1.29)$, $(0.12, 1.42)$, $(0.24, 1.26)$ and $(0.47, 1)$.
On the \evVerSixReq{} requests of the seven datasets, this gives \evVerSixVOne{} tests of C1, \evVerSixVTwo{} of C2, \evVerSixVThree{} of C3 and \evVerSixVFive{} of C4. No test fails.
The noisy-OR bound exceeds the dependency leakage by \evVerSixGap{} on average, the largest log-ratio between neighbors is \evVerSixRatio$\,\varepsilon_m$, and the largest failure probability is \evVerSixFail\%: the mechanisms use both budgets almost fully.
The last two columns of Table~\ref{tab:app-verify} concern an attacker who sees only which cells are deleted: against \expalg{} and \gumalg{} its advantage in distinguishing two neighbors is at most \evVerSixTV\% in these settings, whereas the value-adapted mask differs between neighbors on \evVerSixDiffMean\% of the pairs (up to \evVerSixDiffMax\% on a table; \evVerThreeDiffMean\% on the three datasets of Sec.~\ref{sec:evaluation}).
We also executed \gumalg{} as listed in Alg.~\ref{alg:exponential} for every request of the seven datasets; App.~\ref{app:mechs} reports the comparison with the evaluated output distributions.

\begin{table*}[!t]
\centering
\caption{Checks of the theorems per table. C1--C4: number of tests (C1: one per request, parameter setting and tested mask; C2: one per universally certified mask, parameter setting, and database or neighbor; C3: one per request, neighbor, parameter setting and mechanism; C4: one per request, database or neighbor, parameter setting and mechanism); Viol.: violations; Gap: noisy-OR bound minus dependency leakage (mean); Ratio: largest log-ratio of mask probabilities between neighbors, in units of $\varepsilon_m$; Fail: largest failure probability; Differs: share of neighbor pairs on which the value-adapted mask differs; TV: largest advantage of the mask-only attacker against \expalg{} and \gumalg{} for $\alpha \le 1.6$.}\label{tab:app-verify}\label{tab:guarantees}
\footnotesize
\begin{tabular}{@{}lrrrrrrrrrrr@{}}
\toprule
Dataset & Req. & C1 & C2 & C3 & C4 & Viol. & Gap & Ratio & Fail (\%) & Differs (\%) & TV (\%) \\
\midrule
HealthIns & 100 & 1{,}651 & 675{,}318 & 7{,}200 & 8{,}400 & 0 & 0.003 & 0.96 & 5.0 & 27 & 2.6 \\
PoliceShootings & 100 & 1{,}860 & 293{,}419 & 7{,}200 & 8{,}400 & 0 & 0.004 & 0.96 & 5.0 & 32 & 2.6 \\
GSSvocab & 100 & 1{,}247 & 70{,}070 & 7{,}200 & 8{,}400 & 0 & 0.010 & 0.94 & 5.0 & 10 & 2.6 \\
Comics & 100 & 1{,}501 & 196{,}371 & 7{,}200 & 8{,}400 & 0 & 0.004 & 0.97 & 5.0 & 22 & 2.6 \\
GSS7402 & 100 & 1{,}191 & 266{,}371 & 7{,}200 & 8{,}400 & 0 & 0.000 & 0.94 & 5.0 & 1 & 2.6 \\
VietNamH & 100 & 1{,}202 & 185{,}759 & 7{,}200 & 8{,}400 & 0 & 0.006 & 0.94 & 5.0 & 15 & 2.6 \\
Ohlsson & 100 & 1{,}544 & 405{,}090 & 7{,}200 & 8{,}400 & 0 & 0.000 & 0.97 & 5.0 & 24 & 2.6 \\
\bottomrule
\end{tabular}

\end{table*}

\FloatBarrier
\subsection{Exp.~11: Stability to $\Sigma$}\label{app:sigma}

\noindent\textbf{Summary.} We declared $\Sigma$ in \evSigmaSettings{} other ways: RDRs with premises of at most one or three attributes instead of two, and weights from other confidence bounds instead of the 95\% bound. At $\alpha = 1.25$, the mask reductions of \expalg{} and \gumalg{} stay within \evSigmaDevMax\,pp of the default setting. Premises of three attributes add RDRs on \evSigmaLhsThreeTablesChanged{} datasets, up to \evSigmaLhsThreeExtraMax{} per table. Even so, the masks that \expalg{} and \gumalg{} release under the default RDRs still keep the dependency leakage below $L_0$ when we check them against the RDRs with premises of up to three attributes.

We repeated the discovery of App.~\ref{appendix:weights} on the three datasets of Sec.~\ref{sec:evaluation} with premises of at most one or three attributes, and with weights from the point estimate of the corrected $g_3$ or from its 90\% or 99\% Wilson bound. We then ran \expalg{} and \gumalg{} in the strict setting on the same requests (Table~\ref{tab:app-sigma}). Across the \evSigmaSettings{} settings, the mask reduction at $\alpha = 1.25$ differs from the paper's setting by at most \evSigmaDevMax\,pp. Premises of three attributes add up to \evSigmaLhsThreeExtraMax{} RDRs per table.
We also checked the masks that the mechanisms release under premises of at most two attributes against the RDRs with premises of at most three. A release exceeds the bound under the larger set with a probability below $10^{-9}$.

\begin{table*}[!t]
\centering
\caption{Mask reduction (\%) of \expalg{} (E) and \gumalg{} (G) at $\alpha = 1.25$ for other declarations of $\Sigma$ (strict setting). $|X|$: largest premise. Percentages: confidence of the Wilson bound on the weights.}\label{tab:app-sigma}
\footnotesize
\setlength{\tabcolsep}{4pt}
\begin{tabular}{@{}lrrrrrrrrr@{}}
\toprule
Setting & \multicolumn{3}{c}{HealthIns} & \multicolumn{3}{c}{PoliceShootings} & \multicolumn{3}{c}{GSSvocab} \\
\cmidrule(lr){2-4}\cmidrule(lr){5-7}\cmidrule(lr){8-10}
 & $|\Sigma|$ & \textsc{E} & \textsc{G} & $|\Sigma|$ & \textsc{E} & \textsc{G} & $|\Sigma|$ & \textsc{E} & \textsc{G} \\
\midrule
$|X|\le1$, 95\% & 36 & 45.6 & 45.6 & 32 & 57.1 & 49.9 & 98 & 32.9 & 27.2 \\
$|X|\le2$, 95\% (paper) & 41 & 45.6 & 45.6 & 38 & 57.1 & 49.9 & 103 & 32.9 & 27.2 \\
$|X|\le3$, 95\% & 41 & 45.6 & 45.6 & 40 & 57.1 & 49.9 & 133 & 29.6 & 27.2 \\
$|X|\le2$, point estimate & 41 & 53.1 & 45.6 & 38 & 57.1 & 57.1 & 103 & 39.3 & 27.5 \\
$|X|\le2$, 90\% & 41 & 53.1 & 45.6 & 38 & 57.1 & 49.9 & 103 & 32.9 & 23.9 \\
$|X|\le2$, 99\% & 41 & 45.6 & 45.6 & 38 & 49.9 & 49.9 & 103 & 29.6 & 23.9 \\
\bottomrule
\end{tabular}

\end{table*}

\FloatBarrier
\subsection{The RDRs of the Seven Datasets}\label{app:catalog}

The lists below contain every RDR that the experiments use, grouped by head and ordered by weight. An entry \emph{tail} [\emph{condition}] $\to$ \emph{head} is followed by its weight $w$.
The artifact contains the same lists as one CSV file per table, with the tail, head, condition, weight, support, accuracy $p_1$ and chance level $p_0$ of every RDR.

\medskip\noindent\textbf{HealthIns} (41 RDRs)\nopagebreak\vspace{-4pt}
\begin{multicols}{3}\scriptsize\raggedright
\noindent insurance [family = 6] $\to$ age \hfill 0.09\par
\noindent region [education = master] $\to$ age \hfill 0.08\par
\noindent education [married = no] $\to$ age \hfill 0.06\par
\noindent family [education = bachelor] $\to$ age \hfill 0.06\par
\noindent family [region = midwest] $\to$ age \hfill 0.05\par
\noindent family, insurance $\to$ age \hfill 0.03\par
\noindent family, limit $\to$ age \hfill 0.02\par
\noindent family, region $\to$ age \hfill 0.02\par
\noindent married $\to$ age \hfill 0.02\par
\noindent married [education = master] $\to$ family \hfill 0.33\par
\noindent married [limit = yes] $\to$ family \hfill 0.33\par
\noindent married [education = bachelor] $\to$ family \hfill 0.29\par
\noindent age, married $\to$ family \hfill 0.26\par
\noindent married [selfemp = yes] $\to$ family \hfill 0.24\par
\noindent age [insurance = yes] $\to$ family \hfill 0.16\par
\noindent married $\to$ family \hfill 0.16\par
\noindent age $\to$ family \hfill 0.13\par
\noindent family $\to$ gender \hfill 0.11\par
\noindent married $\to$ gender \hfill 0.10\par
\noindent family [education = phd] $\to$ married \hfill 0.97\par
\noindent family [age = 59] $\to$ married \hfill 0.93\par
\noindent family [age = 50] $\to$ married \hfill 0.85\par
\noindent family [age = 54] $\to$ married \hfill 0.84\par
\noindent family [education = master] $\to$ married \hfill 0.79\par
\noindent family [selfemp = yes] $\to$ married \hfill 0.73\par
\noindent family [education = bachelor] $\to$ married \hfill 0.69\par
\noindent age [family = 4] $\to$ married \hfill 0.69\par
\noindent family [limit = yes] $\to$ married \hfill 0.64\par
\noindent age, family $\to$ married \hfill 0.59\par
\noindent family [gender = male] $\to$ married \hfill 0.55\par
\noindent family [insurance = yes] $\to$ married \hfill 0.54\par
\noindent family $\to$ married \hfill 0.45\par
\noindent age [region = northeast] $\to$ married \hfill 0.44\par
\noindent age [gender = male] $\to$ married \hfill 0.41\par
\noindent age [insurance = yes] $\to$ married \hfill 0.37\par
\noindent age $\to$ married \hfill 0.30\par
\noindent insurance $\to$ married \hfill 0.20\par
\noindent ethnicity $\to$ married \hfill 0.14\par
\noindent education [family = 7] $\to$ region \hfill 0.49\par
\noindent insurance [family = 7] $\to$ region \hfill 0.47\par
\noindent ethnicity $\to$ region \hfill 0.06\par
\end{multicols}

\medskip\noindent\textbf{PoliceShootings} (38 RDRs)\nopagebreak\vspace{-4pt}
\begin{multicols}{3}\scriptsize\raggedright
\noindent city, date $\to$ age \hfill 0.19\par
\noindent race [state = FL] $\to$ age \hfill 0.09\par
\noindent flee [race = H] $\to$ age \hfill 0.05\par
\noindent manner\_of\_death $\to$ armed \hfill 0.14\par
\noindent city, date $\to$ body\_camera \hfill 0.92\par
\noindent armed [state = AK] $\to$ city \hfill 0.45\par
\noindent state [race = B] $\to$ city \hfill 0.30\par
\noindent threat\_level [state = MO] $\to$ city \hfill 0.30\par
\noindent state [body\_camera = TRUE] $\to$ city \hfill 0.27\par
\noindent state [flee = Foot] $\to$ city \hfill 0.23\par
\noindent state [race = H] $\to$ city \hfill 0.22\par
\noindent state $\to$ city \hfill 0.15\par
\noindent date [flee = Car] $\to$ city \hfill 0.07\par
\noindent age, date $\to$ city \hfill 0.06\par
\noindent race $\to$ city \hfill 0.02\par
\noindent date $\to$ city \hfill 0.01\par
\noindent city [flee = Car] $\to$ date \hfill 0.06\par
\noindent city $\to$ date \hfill 0.01\par
\noindent armed $\to$ flee \hfill 0.20\par
\noindent city [age = 18] $\to$ race \hfill 0.86\par
\noindent city [state = PA] $\to$ race \hfill 0.81\par
\noindent city $\to$ race \hfill 0.37\par
\noindent state $\to$ race \hfill 0.26\par
\noindent age $\to$ race \hfill 0.15\par
\noindent flee $\to$ race \hfill 0.12\par
\noindent city [armed = vehicle] $\to$ state \hfill 1.00\par
\noindent city [race = A] $\to$ state \hfill 1.00\par
\noindent city [armed = toy weapon] $\to$ state \hfill 1.00\par
\noindent city, date $\to$ state \hfill 0.99\par
\noindent city [race = H] $\to$ state \hfill 0.98\par
\noindent city [flee = Foot] $\to$ state \hfill 0.96\par
\noindent city [body\_camera = TRUE] $\to$ state \hfill 0.95\par
\noindent age, city $\to$ state \hfill 0.94\par
\noindent city [race = B] $\to$ state \hfill 0.93\par
\noindent city $\to$ state \hfill 0.86\par
\noindent city, date $\to$ threat\_level \hfill 0.66\par
\noindent armed [flee = Car] $\to$ threat\_level \hfill 0.55\par
\noindent armed $\to$ threat\_level \hfill 0.43\par
\end{multicols}

\medskip\noindent\textbf{GSSvocab} (103 RDRs)\nopagebreak\vspace{-4pt}
\begin{multicols}{3}\scriptsize\raggedright
\noindent ageGroup [educ = 17] $\to$ age \hfill 0.15\par
\noindent educ [ageGroup = 18-29] $\to$ age \hfill 0.14\par
\noindent ageGroup [year = 1989] $\to$ age \hfill 0.14\par
\noindent educGroup [ageGroup = 18-29] $\to$ age \hfill 0.12\par
\noindent ageGroup [educ = 14] $\to$ age \hfill 0.12\par
\noindent ageGroup [year = 1987] $\to$ age \hfill 0.12\par
\noindent ageGroup [educGroup = 16 yrs] $\to$ age \hfill 0.12\par
\noindent ageGroup [educ = 16] $\to$ age \hfill 0.12\par
\noindent ageGroup [vocab = 8] $\to$ age \hfill 0.11\par
\noindent ageGroup, educ $\to$ age \hfill 0.09\par
\noindent ageGroup $\to$ age \hfill 0.08\par
\noindent educ [year = 1988] $\to$ age \hfill 0.05\par
\noindent educGroup [year = 1988] $\to$ age \hfill 0.04\par
\noindent educGroup [nativeBorn = no] $\to$ age \hfill 0.03\par
\noindent educ [educGroup = 13-15 yrs] $\to$ age \hfill 0.03\par
\noindent educ $\to$ age \hfill 0.02\par
\noindent educGroup $\to$ age \hfill 0.01\par
\noindent year $\to$ age \hfill 0.01\par
\noindent age $\to$ ageGroup \hfill 1.00\par
\noindent educ [educGroup = <12 yrs] $\to$ ageGroup \hfill 0.28\par
\noindent educ [vocab = 2] $\to$ ageGroup \hfill 0.27\par
\noindent educ [year = 1982] $\to$ ageGroup \hfill 0.25\par
\noindent educGroup [vocab = 2] $\to$ ageGroup \hfill 0.24\par
\noindent educ [year = 1988] $\to$ ageGroup \hfill 0.24\par
\noindent educGroup [year = 1982] $\to$ ageGroup \hfill 0.24\par
\noindent educ [year = 1984] $\to$ ageGroup \hfill 0.24\par
\noindent educ [vocab = 3] $\to$ ageGroup \hfill 0.24\par
\noindent educGroup [year = 1988] $\to$ ageGroup \hfill 0.23\par
\noindent educGroup [year = 1984] $\to$ ageGroup \hfill 0.22\par
\noindent educGroup [year = 1978] $\to$ ageGroup \hfill 0.22\par
\noindent educGroup [year = 1987] $\to$ ageGroup \hfill 0.21\par
\noindent educ [year = 1987] $\to$ ageGroup \hfill 0.21\par
\noindent educ [year = 1978] $\to$ ageGroup \hfill 0.20\par
\noindent educGroup [vocab = 3] $\to$ ageGroup \hfill 0.19\par
\noindent vocab [year = 1982] $\to$ ageGroup \hfill 0.18\par
\noindent educGroup [gender = female] $\to$ ageGroup \hfill 0.11\par
\noindent educGroup, year $\to$ ageGroup \hfill 0.11\par
\noindent educ $\to$ ageGroup \hfill 0.10\par
\noindent educGroup $\to$ ageGroup \hfill 0.08\par
\noindent vocab $\to$ ageGroup \hfill 0.05\par
\noindent year $\to$ ageGroup \hfill 0.04\par
\noindent educGroup [age = 18] $\to$ educ \hfill 0.90\par
\noindent educGroup [age = 19] $\to$ educ \hfill 0.87\par
\noindent educGroup [age = 20] $\to$ educ \hfill 0.80\par
\noindent educGroup [age = 24] $\to$ educ \hfill 0.75\par
\noindent educGroup [age = 27] $\to$ educ \hfill 0.73\par
\noindent educGroup [age = 55] $\to$ educ \hfill 0.72\par
\noindent educGroup [age = 36] $\to$ educ \hfill 0.71\par
\noindent educGroup [age = 25] $\to$ educ \hfill 0.70\par
\noindent educGroup [age = 39] $\to$ educ \hfill 0.70\par
\noindent educGroup [age = 26] $\to$ educ \hfill 0.70\par
\noindent educGroup [age = 30] $\to$ educ \hfill 0.70\par
\noindent educGroup [age = 41] $\to$ educ \hfill 0.69\par
\noindent educGroup [year = 2008] $\to$ educ \hfill 0.68\par
\noindent educGroup [year = 2014] $\to$ educ \hfill 0.67\par
\noindent educGroup [vocab = 7] $\to$ educ \hfill 0.66\par
\noindent educGroup [vocab = 8] $\to$ educ \hfill 0.66\par
\noindent educGroup [vocab = 6] $\to$ educ \hfill 0.65\par
\noindent educGroup [year = 1998] $\to$ educ \hfill 0.65\par
\noindent educGroup [year = 2016] $\to$ educ \hfill 0.65\par
\noindent educGroup [ageGroup = 18-29] $\to$ educ \hfill 0.65\par
\noindent educGroup [ageGroup = 30-39] $\to$ educ \hfill 0.64\par
\noindent ageGroup, educGroup $\to$ educ \hfill 0.61\par
\noindent educGroup $\to$ educ \hfill 0.59\par
\noindent vocab $\to$ educ \hfill 0.07\par
\noindent educ $\to$ educGroup \hfill 1.00\par
\noindent year [age = 66] $\to$ educGroup \hfill 0.38\par
\noindent vocab [age = 62] $\to$ educGroup \hfill 0.37\par
\noindent vocab [year = 1978] $\to$ educGroup \hfill 0.31\par
\noindent age [year = 1978] $\to$ educGroup \hfill 0.30\par
\noindent ageGroup [year = 1982] $\to$ educGroup \hfill 0.29\par
\noindent vocab [year = 1982] $\to$ educGroup \hfill 0.28\par
\noindent age [year = 1982] $\to$ educGroup \hfill 0.28\par
\noindent vocab [year = 1987] $\to$ educGroup \hfill 0.27\par
\noindent vocab [ageGroup = 60+] $\to$ educGroup \hfill 0.27\par
\noindent ageGroup [vocab = 4] $\to$ educGroup \hfill 0.25\par
\noindent ageGroup [year = 1978] $\to$ educGroup \hfill 0.25\par
\noindent vocab [year = 1984] $\to$ educGroup \hfill 0.24\par
\noindent age [vocab = 4] $\to$ educGroup \hfill 0.24\par
\noindent age [year = 1984] $\to$ educGroup \hfill 0.23\par
\noindent ageGroup [year = 1988] $\to$ educGroup \hfill 0.23\par
\noindent ageGroup [year = 1987] $\to$ educGroup \hfill 0.23\par
\noindent ageGroup [year = 1984] $\to$ educGroup \hfill 0.22\par
\noindent year [ageGroup = 60+] $\to$ educGroup \hfill 0.20\par
\noindent ageGroup, vocab $\to$ educGroup \hfill 0.19\par
\noindent vocab $\to$ educGroup \hfill 0.16\par
\noindent year [ageGroup = 18-29] $\to$ educGroup \hfill 0.14\par
\noindent ageGroup, year $\to$ educGroup \hfill 0.10\par
\noindent age $\to$ educGroup \hfill 0.07\par
\noindent ageGroup $\to$ educGroup \hfill 0.06\par
\noindent year $\to$ educGroup \hfill 0.04\par
\noindent nativeBorn $\to$ educGroup \hfill 0.03\par
\noindent educGroup $\to$ gender \hfill 0.06\par
\noindent educ $\to$ gender \hfill 0.05\par
\noindent ageGroup [educ = 4] $\to$ vocab \hfill 0.44\par
\noindent educ $\to$ vocab \hfill 0.07\par
\noindent educGroup $\to$ vocab \hfill 0.06\par
\noindent educGroup [ageGroup = 60+] $\to$ year \hfill 0.06\par
\noindent educ [ageGroup = 60+] $\to$ year \hfill 0.05\par
\noindent educ $\to$ year \hfill 0.02\par
\noindent educGroup $\to$ year \hfill 0.02\par
\noindent ageGroup $\to$ year \hfill 0.02\par
\noindent age $\to$ year \hfill 0.02\par
\end{multicols}

\medskip\noindent\textbf{Comics} (59 RDRs)\nopagebreak\vspace{-4pt}
\begin{multicols}{3}\scriptsize\raggedright
\noindent first\_appear [appearances = 16] $\to$ align \hfill 0.82\par
\noindent first\_appear [appearances = 1] $\to$ align \hfill 0.38\par
\noindent appearances, first\_appear $\to$ align \hfill 0.32\par
\noindent appearances [id = Secret] $\to$ align \hfill 0.28\par
\noindent id [publisher = dc] $\to$ align \hfill 0.28\par
\noindent appearances [gender = Male] $\to$ align \hfill 0.20\par
\noindent first\_appear $\to$ align \hfill 0.20\par
\noindent alive, id $\to$ align \hfill 0.19\par
\noindent id $\to$ align \hfill 0.18\par
\noindent appearances $\to$ align \hfill 0.16\par
\noindent gender $\to$ align \hfill 0.15\par
\noindent hair $\to$ align \hfill 0.11\par
\noindent first\_appear $\to$ alive \hfill 0.10\par
\noindent alive [first\_appear = Aug-88] $\to$ appearances \hfill 0.68\par
\noindent first\_appear $\to$ appearances \hfill 0.10\par
\noindent id [appearances = 1] $\to$ first\_appear \hfill 0.02\par
\noindent id [publisher = dc] $\to$ first\_appear \hfill 0.02\par
\noindent appearances [align = Neutral] $\to$ first\_appear \hfill 0.02\par
\noindent publisher [appearances = 1] $\to$ first\_appear \hfill 0.02\par
\noindent appearances [alive = Deceased Characters] $\to$ first\_appear \hfill 0.01\par
\noindent appearances, id $\to$ first\_appear \hfill 0.01\par
\noindent appearances, publisher $\to$ first\_appear \hfill 0.01\par
\noindent id, publisher $\to$ first\_appear \hfill 0.01\par
\noindent align, appearances $\to$ first\_appear \hfill 0.01\par
\noindent appearances, hair $\to$ first\_appear \hfill 0.01\par
\noindent align, publisher $\to$ first\_appear \hfill 0.01\par
\noindent alive, publisher $\to$ first\_appear \hfill 0.01\par
\noindent appearances, gender $\to$ first\_appear \hfill 0.01\par
\noindent id $\to$ first\_appear \hfill 0.01\par
\noindent publisher $\to$ first\_appear \hfill 0.00\par
\noindent hair $\to$ gender \hfill 0.10\par
\noindent first\_appear $\to$ hair \hfill 0.05\par
\noindent appearances [hair = Orange Hair] $\to$ id \hfill 0.85\par
\noindent publisher [hair = Orange Hair] $\to$ id \hfill 0.78\par
\noindent first\_appear [appearances = 11] $\to$ id \hfill 0.77\par
\noindent first\_appear [appearances = 5] $\to$ id \hfill 0.48\par
\noindent align [appearances = 10] $\to$ id \hfill 0.48\par
\noindent align [appearances = 8] $\to$ id \hfill 0.42\par
\noindent publisher [appearances = 10] $\to$ id \hfill 0.42\par
\noindent align [appearances = 7] $\to$ id \hfill 0.40\par
\noindent align [publisher = dc] $\to$ id \hfill 0.36\par
\noindent first\_appear [publisher = dc] $\to$ id \hfill 0.33\par
\noindent align [appearances = 3] $\to$ id \hfill 0.33\par
\noindent appearances, first\_appear $\to$ id \hfill 0.28\par
\noindent align, first\_appear $\to$ id \hfill 0.27\par
\noindent first\_appear $\to$ id \hfill 0.21\par
\noindent align $\to$ id \hfill 0.19\par
\noindent publisher $\to$ id \hfill 0.09\par
\noindent hair $\to$ id \hfill 0.07\par
\noindent first\_appear $\to$ publisher \hfill 1.00\par
\noindent hair [gender = Other] $\to$ publisher \hfill 0.97\par
\noindent id [appearances = 1] $\to$ publisher \hfill 0.59\par
\noindent hair [appearances = 1] $\to$ publisher \hfill 0.58\par
\noindent id [align = Neutral] $\to$ publisher \hfill 0.50\par
\noindent hair [align = Bad] $\to$ publisher \hfill 0.22\par
\noindent hair, id $\to$ publisher \hfill 0.19\par
\noindent hair [gender = Male] $\to$ publisher \hfill 0.19\par
\noindent hair $\to$ publisher \hfill 0.12\par
\noindent id $\to$ publisher \hfill 0.11\par
\end{multicols}

\medskip\noindent\textbf{GSS7402} (21 RDRs)\nopagebreak\vspace{-4pt}
\begin{multicols}{3}\scriptsize\raggedright
\noindent education [kids = 0] $\to$ age \hfill 0.11\par
\noindent education [year = 1978] $\to$ age \hfill 0.06\par
\noindent education [siblings = 1] $\to$ age \hfill 0.06\par
\noindent education, kids $\to$ age \hfill 0.03\par
\noindent education $\to$ age \hfill 0.02\par
\noindent kids $\to$ age \hfill 0.02\par
\noindent education $\to$ city16 \hfill 0.18\par
\noindent siblings $\to$ city16 \hfill 0.13\par
\noindent immigrant $\to$ city16 \hfill 0.12\par
\noindent ethnicity $\to$ city16 \hfill 0.12\par
\noindent age $\to$ city16 \hfill 0.10\par
\noindent age [siblings = 1] $\to$ kids \hfill 0.23\par
\noindent age $\to$ kids \hfill 0.13\par
\noindent education $\to$ kids \hfill 0.08\par
\noindent city16 $\to$ kids \hfill 0.05\par
\noindent education $\to$ siblings \hfill 0.04\par
\noindent city16 [siblings = 11] $\to$ year \hfill 0.35\par
\noindent education [age = 41] $\to$ year \hfill 0.29\par
\noindent lowincome16 [ethnicity = other] $\to$ year \hfill 0.20\par
\noindent lowincome16 $\to$ year \hfill 0.08\par
\noindent education $\to$ year \hfill 0.05\par
\end{multicols}

\medskip\noindent\textbf{VietNamH} (46 RDRs)\nopagebreak\vspace{-4pt}
\begin{multicols}{3}\scriptsize\raggedright
\noindent hhsize $\to$ age \hfill 0.02\par
\noindent hhsize [educyr = 12] $\to$ commune \hfill 0.06\par
\noindent urban [hhsize = 2] $\to$ commune \hfill 0.06\par
\noindent hhsize [urban = yes] $\to$ commune \hfill 0.03\par
\noindent age [urban = yes] $\to$ commune \hfill 0.03\par
\noindent sex [hhsize = 4] $\to$ commune \hfill 0.03\par
\noindent lnmed, urban $\to$ commune \hfill 0.03\par
\noindent lnexp12m, urban $\to$ commune \hfill 0.03\par
\noindent lnmed $\to$ commune \hfill 0.02\par
\noindent educyr $\to$ commune \hfill 0.01\par
\noindent age, farm $\to$ commune \hfill 0.01\par
\noindent lnexp12m $\to$ commune \hfill 0.01\par
\noindent hhsize, urban $\to$ commune \hfill 0.01\par
\noindent farm, hhsize $\to$ commune \hfill 0.01\par
\noindent hhsize [age = 74] $\to$ educyr \hfill 0.56\par
\noindent age [sex = female] $\to$ educyr \hfill 0.18\par
\noindent commune [urban = no] $\to$ educyr \hfill 0.14\par
\noindent commune $\to$ educyr \hfill 0.11\par
\noindent age $\to$ educyr \hfill 0.10\par
\noindent sex $\to$ educyr \hfill 0.06\par
\noindent hhsize $\to$ educyr \hfill 0.06\par
\noindent urban [lnmed = 6.120297] $\to$ farm \hfill 0.96\par
\noindent urban [lnexp12m = 6.120297] $\to$ farm \hfill 0.96\par
\noindent commune $\to$ farm \hfill 0.68\par
\noindent hhsize [age = 42] $\to$ farm \hfill 0.62\par
\noindent urban $\to$ farm \hfill 0.60\par
\noindent educyr $\to$ farm \hfill 0.22\par
\noindent sex $\to$ farm \hfill 0.19\par
\noindent lnexp12m $\to$ farm \hfill 0.15\par
\noindent lnmed $\to$ farm \hfill 0.14\par
\noindent age $\to$ hhsize \hfill 0.10\par
\noindent commune $\to$ hhsize \hfill 0.06\par
\noindent urban $\to$ hhsize \hfill 0.05\par
\noindent lnmed $\to$ lnexp12m \hfill 1.00\par
\noindent commune $\to$ lnexp12m \hfill 0.02\par
\noindent lnexp12m $\to$ lnmed \hfill 1.00\par
\noindent educyr $\to$ sex \hfill 0.24\par
\noindent hhsize $\to$ sex \hfill 0.20\par
\noindent commune $\to$ sex \hfill 0.18\par
\noindent commune $\to$ urban \hfill 1.00\par
\noindent farm [lnmed = 6.120297] $\to$ urban \hfill 0.96\par
\noindent farm [lnexp12m = 6.120297] $\to$ urban \hfill 0.96\par
\noindent farm $\to$ urban \hfill 0.60\par
\noindent educyr $\to$ urban \hfill 0.24\par
\noindent lnexp12m $\to$ urban \hfill 0.17\par
\noindent lnmed $\to$ urban \hfill 0.16\par
\end{multicols}

\medskip\noindent\textbf{Ohlsson} (47 RDRs)\nopagebreak\vspace{-4pt}
\begin{multicols}{3}\scriptsize\raggedright
\noindent mcklass [duration = 0.484932] $\to$ agarald \hfill 0.15\par
\noindent bonuskl [antskad = 1] $\to$ agarald \hfill 0.07\par
\noindent fordald [duration = 0.50137] $\to$ agarald \hfill 0.05\par
\noindent mcklass [fordald = 6] $\to$ agarald \hfill 0.04\par
\noindent kon [fordald = 6] $\to$ agarald \hfill 0.03\par
\noindent fordald [zon = 6] $\to$ agarald \hfill 0.03\par
\noindent kon [zon = 6] $\to$ agarald \hfill 0.03\par
\noindent kon [mcklass = 6] $\to$ agarald \hfill 0.02\par
\noindent antskad [mcklass = 6] $\to$ agarald \hfill 0.02\par
\noindent skadkost [mcklass = 6] $\to$ agarald \hfill 0.02\par
\noindent duration $\to$ agarald \hfill 0.01\par
\noindent bonuskl $\to$ agarald \hfill 0.01\par
\noindent skadkost $\to$ antskad \hfill 1.00\par
\noindent mcklass [duration = 0.934247] $\to$ bonuskl \hfill 0.28\par
\noindent agarald [fordald = 9] $\to$ bonuskl \hfill 0.18\par
\noindent agarald [fordald = 10] $\to$ bonuskl \hfill 0.17\par
\noindent agarald [kon = K] $\to$ bonuskl \hfill 0.17\par
\noindent agarald [fordald = 8] $\to$ bonuskl \hfill 0.17\par
\noindent agarald [zon = 5] $\to$ bonuskl \hfill 0.16\par
\noindent mcklass [zon = 6] $\to$ bonuskl \hfill 0.16\par
\noindent agarald [zon = 6] $\to$ bonuskl \hfill 0.15\par
\noindent mcklass [fordald = 11] $\to$ bonuskl \hfill 0.12\par
\noindent agarald [mcklass = 5] $\to$ bonuskl \hfill 0.11\par
\noindent duration $\to$ bonuskl \hfill 0.07\par
\noindent agarald $\to$ bonuskl \hfill 0.07\par
\noindent mcklass $\to$ bonuskl \hfill 0.06\par
\noindent fordald $\to$ bonuskl \hfill 0.04\par
\noindent fordald $\to$ duration \hfill 0.02\par
\noindent mcklass [duration = 0.958904] $\to$ fordald \hfill 0.17\par
\noindent mcklass [duration = 0.99726] $\to$ fordald \hfill 0.13\par
\noindent bonuskl [duration = 0] $\to$ fordald \hfill 0.09\par
\noindent mcklass [zon = 5] $\to$ fordald \hfill 0.07\par
\noindent mcklass [kon = K] $\to$ fordald \hfill 0.05\par
\noindent mcklass [bonuskl = 4] $\to$ fordald \hfill 0.04\par
\noindent duration $\to$ fordald \hfill 0.02\par
\noindent mcklass $\to$ fordald \hfill 0.02\par
\noindent bonuskl [antskad = 1] $\to$ mcklass \hfill 0.24\par
\noindent fordald [zon = 5] $\to$ mcklass \hfill 0.23\par
\noindent fordald [kon = K] $\to$ mcklass \hfill 0.19\par
\noindent fordald [bonuskl = 3] $\to$ mcklass \hfill 0.16\par
\noindent fordald [bonuskl = 2] $\to$ mcklass \hfill 0.15\par
\noindent fordald [duration = 1] $\to$ mcklass \hfill 0.14\par
\noindent fordald [bonuskl = 1] $\to$ mcklass \hfill 0.13\par
\noindent fordald $\to$ mcklass \hfill 0.11\par
\noindent bonuskl [duration = 1] $\to$ mcklass \hfill 0.08\par
\noindent antskad, duration $\to$ skadkost \hfill 0.71\par
\noindent antskad $\to$ skadkost \hfill 0.57\par
\end{multicols}
\fi

\end{document}